\documentclass[11pt,reqno,letterpaper]{amsart}
\usepackage[margin=1in]{geometry}
\usepackage[T1]{fontenc}
\usepackage{amsmath,amssymb,amsthm,mathtools}
\numberwithin{equation}{section}
\allowdisplaybreaks[1]
\usepackage[defersetup=false]{microtype}
\usepackage{enumitem,xcolor,fancyhdr,needspace}
\usepackage{tikz}
\usetikzlibrary{arrows.meta}
\usepackage[numbers]{natbib}

\definecolor{ink}{HTML}{183D5C}
\usepackage[colorlinks=true,linkcolor=ink,citecolor=ink,urlcolor=ink,
bookmarksnumbered=true]{hyperref}

\usepackage[noabbrev,capitalize,nameinlink]{cleveref}
\crefname{equation}{}{}
\crefname{lemma}{Lemma}{Lemmas}
\crefname{observation}{Observation}{Observations}
\crefname{proposition}{Proposition}{Propositions}
\crefname{corollary}{Corollary}{Corollaries}
\crefname{conjecture}{Conjecture}{Conjectures}
\crefname{claim}{Claim}{Claims}

\newtheorem{theorem}{Theorem}[section]
\newtheorem{lemma}[theorem]{Lemma}
\newtheorem{observation}[theorem]{Observation}
\newtheorem{proposition}[theorem]{Proposition}
\newtheorem{corollary}[theorem]{Corollary}
\newtheorem{conjecture}[theorem]{Conjecture}
\newtheorem{claim}[theorem]{Claim}
\AddToHook{env/lemma/begin}{\crefalias{theorem}{lemma}}
\AddToHook{env/observation/begin}{\crefalias{theorem}{observation}}
\AddToHook{env/proposition/begin}{\crefalias{theorem}{proposition}}
\AddToHook{env/corollary/begin}{\crefalias{theorem}{corollary}}
\AddToHook{env/claim/begin}{\crefalias{theorem}{claim}}

\theoremstyle{remark}
\newtheorem*{remark}{Remark}

\newcommand{\E}{\mathbb{E}}
\newcommand{\PP}{\mathbb{P}}
\newcommand{\Var}{\operatorname{Var}}
\newcommand{\gap}{\operatorname{gap}}
\newcommand{\ind}{\mathbf{1}}
\newcommand{\mc}{\mathcal}
\newcommand{\eps}{\varepsilon}
\newcommand{\tmix}{T_{\mathrm{mix}}}
\newcommand{\trel}{T_{\mathrm{rel}}}
\newcommand{\mr}{\mathrm}

\title{The Glauber dynamics mixes rapidly on $(\Delta+2)$-colorings}

\author{Clayton Mizgerd}
\address{Department of Mathematics, Statistics, and Computer Science, University of Illinois Chicago, Chicago, IL, 60607 USA}
\email{cmizge2@uic.edu}

\begin{document}

\begin{abstract}
We prove Jerrum's conjecture for the single-site heat-bath Glauber dynamics on proper vertex colorings. For every finite simple graph on $n$ vertices of maximum degree at most $\Delta>0$ and every integer $q \ge \Delta + 2$, the relaxation time is at most $Cn\Delta^C$ for an absolute constant $C > 0$, yielding polynomial mixing with an absolute exponent.  Conversely, for all $q \ge \Delta + 2$ and $n \ge 8q^3/(q-\Delta)^2$, there exist bipartite graphs on $n$ vertices of maximum degree at most $\Delta$ whose relaxation and mixing times are at least $cnq/(q-\Delta)$. In particular, for every sufficiently large $n$, we obtain examples with $q = \Delta + 2$ for which both times are $\Omega(n^{4/3})$.

To prove the upper bound, we first establish a spectral gap for an auxiliary chain, the \emph{tree dynamics}.  This allows a quick finish to the proof in the $\Delta=O(1)$ regime.  For larger $\Delta$, we first prove a color-availability lower bound.  We bound the energy that can come from low-availability vertices via local recolorings.  Then, the contribution from the high-availability vertices can be controlled by comparison with the tree dynamics again.  The lower bound is from a bipartite construction.
\end{abstract}

\maketitle

\setcounter{tocdepth}{2}
\begingroup
\vspace{-2\baselineskip}
\makeatletter
\def\l@section{\@tocline{1}{1pt}{1pc}{}{\bfseries}}
\def\l@subsection{\@tocline{2}{0pt}{2.5pc}{3pc}{}}
\makeatother
\vbox{\footnotesize\tableofcontents\unskip}
\endgroup
\clearpage

\newcommand{\mb}{\mathbb}
\newcommand{\cm}[1]{{\color{red}{#1}}}

\section{Introduction}\label{sec:intro}

A long-standing problem in the fields of approximate counting and Markov chain Monte Carlo is counting the number of $q$-colorings of a graph $G = (V,E)$ of maximum degree $\Delta$.  One of the first results in a graph theory course is that $q = \Delta+1$ suffices for the existence of a coloring: indeed, the greedy algorithm suffices, and $\Delta+1$ cannot be improved.  Approximately counting or sampling colorings close to this threshold has been an outstanding open problem for three decades.

Throughout this paper, $G = (V,E)$ is an $n$-vertex graph where all degrees are at most $\Delta$, where $\Delta$ may be either constant or depend on $n$.  A (proper) $q$-coloring is a function $\sigma : V \to [q]$ for $q \in \mathbb{N}$ where there is no $vw \in E$ with $\sigma(v) = \sigma(w)$.  Let $\Omega$ denote the set of all proper $q$-colorings of $G$, and let $\mu$ be the uniform probability measure on $\Omega$.

We will attack the problem of sampling graph colorings using a Markov chain whose stationary distribution is uniform on $\Omega$.
For algorithmic purposes, the key statistic of a Markov chain is the \textit{mixing time} $\tmix(\eps)$.  This is defined to be the minimum number of steps from a worst-case initial coloring $\sigma_0$ such that the distribution of $\sigma_{\tmix(\eps)}$ is within $\eps$ total variation distance of the uniform distribution on $\Omega$.  Classical reductions show that $\tmix(\eps) = \operatorname{poly}(n,\log(1/\eps))$ allows the Markov chain to be used to create a fully-polynomial randomized approximation scheme ($\mathsf{FPRAS}$) for approximating $|\Omega|$.
We will use a simple Markov chain known as the single-site Glauber dynamics.  Given a $q$-coloring $\sigma_t$, one step of the single-site Glauber dynamics works as follows.

\begin{enumerate}
    \item Choose $v \in V$ uniformly at random.
    \item Let $A_v = [q] \setminus \sigma_t(N(v))$.  Choose $i \in A_v$ uniformly at random.
    \item Define $\sigma_{t+1}$ by
    \[ \sigma_{t+1}(u) = \begin{cases} i & u = v, \\ \sigma_t(u) & \text{otherwise.} \end{cases} \]
\end{enumerate}

This walk was conjectured by Jerrum to mix rapidly for $q$-colorings.

\begin{conjecture}[Jerrum 1995~\cite{jerrum}]\label{conj:jerrum}
    Let $q \geq \Delta+2$.  Then the single-site Glauber dynamics\footnote{There are two closely related variants of the Glauber dynamics: one which samples a uniform available color (as we have defined) and one which proposes a uniform color and may reject the change.  Jerrum actually studied the latter chain; however, his proof (and ours) are robust enough to hold for both.} on the set of $q$-colorings of graphs of max degree $\Delta$ has mixing time $T_\mr{mix}(\eps) = \operatorname{poly}(n,\log(1/\eps))$.
\end{conjecture}

Notice that $q \geq \Delta+2$ is necessary as the Glauber dynamics fail to mix on $(\Delta+1)$-colorings of $G = K_{\Delta+1}$; indeed, they are completely frozen.  When $q \geq \Delta+2$, every vertex always has at least two available colors.  This allows any coloring $\sigma$ to be transformed into any other coloring $\tau$ in at most $n+|E|$ steps: for each $v$, recolor all $\tau(v)$-colored neighbors to their other available color, then color $v$ to $\tau(v)$.
There has been much work on \cref{conj:jerrum}, which has led to exciting techniques with many applications in the broader field of algorithmic sampling.

In this paper, we resolve \cref{conj:jerrum} in full generality. In particular, the exponent in our polynomial mixing time bound is independent of the maximum degree. We also show that, somewhat surprisingly, the mixing time can be polynomially larger than $n\log n$, even on bipartite graphs.

\subsection{Prior work}\label{subsec:prior-work}

There have been two main lines of work on the conjecture.  The first line began with the seminal 1995 work of Jerrum~\cite{jerrum}, who proved rapid mixing for general graphs whenever $q \geq 2\Delta+1$ using a clever coupling.  The next breakthrough was due to Vigoda~\cite{vigoda}, who showed in 2000 that $q > 11\Delta/6$ suffices using comparison to an auxiliary Markov chain called the flip dynamics.  This record held until the 2019 result of Chen, Delcourt, Moitra, Perarnau, and Postle~\cite{cdmpp} showed that $q > (11/6-\varepsilon)\Delta$ suffices for $\varepsilon \approx 10^{-5}$ using a more careful linear programming analysis of the flip dynamics.  In 2025, Carlson and Vigoda~\cite{carlsonvigoda} further refined this analysis to $q > 1.809\Delta$.

This barrier held until a flurry of work in 2026.  Li and Oveis Gharan~\cite{lioveisgharan} achieved $q > 1.7408\Delta$ using a novel analysis using Bochner inequalities, inspired by the work of G\"obel, Jenssen, Michelen, Pappik, Perkins, and Schiller~\cite{gjmpps}.  This was further improved to $q > 1.368\Delta$ by Yang~\cite{yang} using Bochner inequalities again and introducing a hidden hard-core model.

A parallel thread of work considered structural restrictions on the graph, especially high-girth restrictions.  This line of work more closely followed the strategy originally developed by Jerrum~\cite{jerrum}, nearly all of them using his coupling as a starting point.  Dyer and Frieze~\cite{dyerfrieze} introduced the idea of \textit{local uniformity}, the notion that a random coloring restricted to $N(v)$ should display similar behavior to independently uniformly coloring $N(v)$.  Using this, they showed that $q \geq 1.764\Delta$ colors suffice for rapid mixing on graphs of degree $\Delta = \Omega(\log n)$ and girth $\Omega(\log \Delta)$.  Molloy~\cite{molloy} subsequently reduced this to $q \geq 1.490\Delta$ colors on the same class of graphs.  Hayes~\cite{hayes2003} relaxed the restrictions to $\Delta = \Omega(\log n)$ and either (a) $q \geq 1.764 \Delta$ and girth $\geq 5$ or (b) $q \geq 1.490\Delta$ and girth $\geq 6$ using a tighter recurrence to prove local uniformity, before Dyer, Frieze, Hayes, and Vigoda~\cite{dfhv} proved the same controls for constant $\Delta$.  These papers worked by proving progressively stronger local uniformity estimates and applying them to Jerrum's one-step coupling.

The first nearly-optimal color bound was given by Hayes and Vigoda~\cite{hayesvigoda}, using a non-Markovian coupling which was dramatically more complex.  They showed that for $\Delta=\Omega(\log n)$ and girth $\geq 11$, $q = (1+o_\Delta(1))\Delta$ colors suffice.  Chen, Liu, Mani, and Moitra~\cite{clmm} then showed that for all constant $\Delta$, there is a girth $g = g(\Delta)$ such that $q \geq \Delta+3$ suffices on graphs of max degree $\Delta$ and girth at least $g$.  This proof was quite different, using strong spatial mixing and the spectral independence framework introduced by Anari, Liu, and Oveis Gharan~\cite{alo}.  Then, Jain, Mizgerd, and Vigoda~\cite{jmv} proved that on the class of graphs with max degree $\Delta$ and girth $\geq 7$, $q = (1+o(1))\Delta$ colors suffice using an involved non-Markovian coupling and local uniformity.  Chen and Liu~\cite{chenliu} then proved the same result for girth $\geq 5$ using a Bochner inequality and Fourier analysis.

\subsection{Main results}\label{sec:results}

Our main result is a complete resolution of \cref{conj:jerrum}.  We will state our results in terms of \textit{relaxation time} $\trel$, which is the reciprocal of the absolute spectral gap.  Elementary arguments show that, for the uniform measure, $\tmix(\eps) \leq \trel \log(|\Omega|/\eps) \leq \trel n \log (q/\eps)$.

\begin{theorem}\label{thm:main}
There is an absolute constant $C > 0$ such that for every finite simple graph $G$ on $n \ge 1$ vertices of maximum degree at most $\Delta>0$, every integer $q \ge \Delta + 2$, and every $0 < \eta < 1/2$,
\[
  \trel \le Cn\Delta^C,\qquad
  \tmix(\eta) \le Cn\Delta ^C\bigl(n+\log(1/\eta)\bigr).
\]
\end{theorem}

\begin{remark}
    Independent and concurrent work of Boban, Chen, Feng, Guo, Liu, Liu, Yang, and Zhang~\cite{boban} achieved a nearly-optimal $q \geq (1+o(1))\Delta$ bound.  Our methods are quite different from Boban et al.  They use a very modern analysis using Bochner inequalities and spectral independence to establish approximate tensorization of entropy.

    Independent and concurrent work of Shi and Shao~\cite{shaoshi} also resolved \cref{conj:jerrum} and achieved a result similar to \cref{thm:lower}.
\end{remark}

Our methods are fairly classical.  We use techniques from both of the major lines of work outlined in \cref{subsec:prior-work}.  Perhaps the closest predecessor is the original work of Vigoda~\cite{vigoda} introducing the flip dynamics and comparing the two Markov chains.  We introduce the \textit{tree dynamics}, a similar walk whose steps consist of choosing a color pair $\alpha$ and resampling all $\alpha$-colored tree components of sufficiently small size.  Our tree dynamics is also closely related to the Wang--Swendsen--Koteck\'y dynamics~\cite{wsk}, which independently resamples every bichromatic component of a randomly chosen pair of colors.

The comparison theorem between the tree dynamics and the single-site Glauber dynamics is highly involved, and contains much of the complication of the paper.  As a warm-up, we will first prove the following theorem.

\begin{theorem}[Weakened version of \cref{thm:main}]\label{thm:quasipolynomial}
For every $n$-vertex graph of maximum degree at most $\Delta>0$ and every $q\ge\Delta+2$, the single-site Glauber dynamics has
\[
  \trel = n \, \Delta^{O(\log \Delta)} = O_\Delta(n), \qquad \tmix(\eps) = O_\Delta(n^2 + n\log(1/\eps)).
\]
\end{theorem}

We emphasize that this theorem is completely proved in \cref{sec:trees,sec:warmup}.  \cref{sec:avail,sec:which,sec:fluctuations} then upgrade \cref{thm:quasipolynomial} to \cref{thm:main} by doing the comparison argument of \cref{sec:warmup} in considerably more detail, tracking ``average-case'' flips instead of ``worst-case'' flips.

Our second result shows that when the maximum degree grows, the mixing time can be polynomially larger than $n\log n$.

\begin{theorem}\label{thm:lower}
Let $\Delta \ge 0$ and $q \ge \Delta + 2$ be integers. For every $n \ge 2\lceil 4q^3/(q-\Delta)^2\rceil$, there exists a simple bipartite graph on $n$ vertices of maximum degree at most $\Delta$ such that
\[
  \trel \ge c\frac{nq}{q-\Delta},\qquad \tmix(1/4) \ge c\frac{nq}{q-\Delta}
\]
for an absolute constant $c > 0$. In particular, for every sufficiently large $n$, taking $q = \lfloor (n/2)^{1/3}\rfloor$ and $\Delta = q - 2$ gives such a graph with both times $\Omega(n^{4/3})$.
\end{theorem}

\subsection{Overview of the proof}\label{sec:outline}

\paragraph{\bf Switching two-color trees.}
We begin by working with an auxiliary chain known as the tree dynamics.  This is related to Vigoda's flip dynamics, but different in meaningful ways.  A step is defined as follows.

\begin{enumerate}
    \item Choose a pair of colors $\alpha \in \binom{[q]}{2}$ and an integer threshold $K$ with $\mb{P}[K \geq k] = 1/k$.
    \item Let $S$ consist of all components in $G[\sigma^{-1}(\alpha)]$.  (Note that each component is definitionally bipartite.)  For each component $C \in S$, if $G[C]$ is a tree and $|C| \leq K$, then choose randomly one of the two proper $\alpha$-colorings of $C$.  Otherwise, leave $C$ untouched.
\end{enumerate}

We bound the spectral gap of the tree dynamics by proving a Poincar\'e inequality $\Var_\mu(f) \lesssim \mc{E}_\text{tree}(f,f)$.
For $\alpha \in \binom{[q]}{2}$, let $L_\alpha$ denote the continuous-time generator for flipping $\alpha$-colored trees and $L := \sum_\alpha L_\alpha$ the generator for the continuous-time tree dynamics.  We wish to show spectral gap at least $(q-\Delta)/2$, i.e.~$L^2 \succeq \frac{q-\Delta}{2}L$.  Begin by expanding
\[ L^2 = \sum_{\alpha} L_\alpha^2 + \sum_{|\alpha \cap \beta| = 1} L_\alpha L_\beta + \sum_{\alpha \cap \beta = \emptyset} L_\alpha L_\beta. \]

Notice the final sum is positive semidefinite: if $\alpha \cap \beta = \emptyset$, then resampling these two colors commute, and so the matrices are simultaneously diagonalizable.  Thus we discard the third sum.

For the crossterms, let $\Gamma$ be a triple and let $L_\Gamma = \sum_{\alpha \subset \Gamma} L_\alpha$ denote the generator for the tree dynamics only touching those three colors.  We can rewrite the sum in terms of $L_\Gamma^2$ as
\[ L^2 \succeq \sum_{\Gamma \in \binom{[q]}{3}} L_\Gamma^2 - (q-3) \sum_{\alpha \in \binom{[q]}{2}} L_\alpha^2. \]

\paragraph*{\bf Boolean Fourier analysis.}
Fix a color pair $\alpha$, and reveal $A := \sigma^{-1}(\alpha)$ and the values of $\sigma$ off $A$; call this function $f_\alpha$, which depends only on $\sigma \rvert_A$.  As noted, $A$ consists of disjoint bipartite components and thus $f_\alpha$ has a Boolean Fourier expansion
\[ f(\sigma) = \sum_S \hat f_\alpha(S) \chi_S(\sigma), \]
where the sum is over all $S$ a set of components of $A$.

We can then do a hands-on analysis of $L_\Gamma$, an operator on $3$-colorings on the induced subgraph $G[\sigma^{-1}(\Gamma)]$.  A straightforward computation shows that $L_\alpha$ is diagonal with respect to the $\alpha$-Fourier decomposition and $L_\alpha \chi_S = \chi_S/|T_S|$, where $T_S$ is the smallest tree in $S$ (and $L_\alpha \chi_S = 0$ if $S$ contains no trees).

By Parseval's identity, it suffices to lower bound $\sum_\Gamma \| L_\Gamma f \|^2 $ by the expectation of a weighted sum of squared Fourier coefficients, where each $\hat f_\alpha(S)^2$ receives weight at least
\[
\frac{q-3}{|T_S|^2}+\frac{q-\Delta}{2|T_S|}.
\]
We prove this fairly directly by induction on vertices, charging to each $L_\Gamma^2$ a portion of $\Delta$ proportional to the edges from $T_S$ to the color $\Gamma \setminus \alpha$ (\cref{lem:threecolor}).

\paragraph{\bf Comparing the two dynamics: first try.}
Our goal is to show that $\Var_\mu(f)\le q^{O(1)}\mc{E}(f,f)$, where $P$ is the transition matrix of the Glauber dynamics and
\[
  \mc{E}(f,f) := \sum_{v\in V(G)}\E_\mu\bigl[\Var_\mu(f\mid\text{colors off }v)\bigr]
  = n\langle f,(I-P)f\rangle_\mu.
\]
We use the continuous-time normalization in which each vertex updates at rate $1$, so that our comparison bounds are independent of $n$.

We have already shown $\Var_\mu(f) \leq \mc{E}_\text{tree}(f,f)$.  A direct application of canonical paths to compare $\mc{E}_\text{tree}(f,f)$ to $\mc{E}(f,f)$ pays a factor of $\Delta^{O(\log \Delta)}$.  We make this argument in full in \cref{sec:warmup} to prove \cref{thm:quasipolynomial}.  Note that this argument handles all $\Delta \leq \Delta_0$ for any constant $\Delta_0$; thus we can assume $\Delta$ is large for all remaining arguments.

\paragraph{\bf Color availability.}
Let $A_v=[q]\setminus\sigma(N(v))$ denote the set of available colors.  We show (\cref{thm:avail}) that under a uniform random coloring of $G-v$,
\begin{equation}\label{eq:intro-loc-unif}
    \E[|A_v|]\ge c\left(q-\deg v+\frac{\binom{\deg v}{2}-e(N(v))}{\Delta}\right).
\end{equation}

If $N(v)$ is a clique, then \eqref{eq:intro-loc-unif} becomes $\mb{E}[|A_v|] \geq c(q - \deg v)$, which is deterministically true with $c=1$.  If $N(v)$ is an independent set, then \eqref{eq:intro-loc-unif} becomes $\mb{E}[|A_v|] \geq \Omega(q)$.  A basic local uniformity result from the high-girth literature is that triangle-free graphs have $\mb{E}[|A_v|] \geq q/e$ for all $v$~\cite{hayes2013}.  \eqref{eq:intro-loc-unif} interpolates between these bounds.

We prove this by establishing a local recurrence (\cref{lem:avail-recursion}) and iterating it, yielding the concentration (\cref{lem:avail-nu-tail}, cf.~\cite[Theorem 13]{hayes2013}).  In addition to the uniform result (\cref{thm:avail}), we prove a weighted result on the Fourier weights $\hat f_\alpha(S)^2$ (\cref{cor:weighted-avail}) which we will need.

\paragraph{\bf Comparing the two dynamics: second try.}
To prove the Poincar\'e inequality directly, we begin by charging the variance of a function to high-availability vertices (i.e.~vertices with far from $\binom\Delta2$ edges in their neighborhoods).  This reduction is immediate for high-girth graphs, so the motivating example for this section is a graph with many cliques or near-cliques.  This is the most involved part of the argument.

Let $U = \{ v \in V : \text{RHS of \eqref{eq:intro-loc-unif}} \geq \eps\Delta \}$ be vertices of (expected) high availability for some fixed $\eps>0$.
Define, for weights $\omega(S,T)$ that we will not define here,
\[
  \bigl(Z(f),\, X(f),\, Y(f)\bigr)
  := \E_\mu\!\left[\sum_{\alpha,S,T} \omega(T,S)\,\hat f_\alpha(S)^2
    \left(|T|,\ |T \cap U|,\ \frac{e(T, U \setminus T)}{\Delta}\right)\right].
\]
The tree dynamics tells us $\Var_\mu(f) \leq q^{O(1)} Z(f)$ (\cref{obs:Zvar}).  $X$ then measures the variance due to high-availability vertices, and $Y$ measures the variance across edges into high-availability vertices.
Our goal in \cref{sec:which} is to show
\[
Z(f)\le C\left(X(f)+\frac{Y(f)}{\eps}\right)
+q^{O(1)}\mathcal E(f,f),
\]
bounding the total variance in terms of variance of high-availability vertices and variance of single flips (\cref{thm:reduction}).

First, we can charge all sufficiently small (constant-size) tree flips to local variance using canonical paths and congestion (\cref{lem:treecost} and \cref{prop:mass}).  Then, we wish to argue that the variance from a large tree flip can be charged to either (a) a small number of its vertices or (b) its high-availability vertices.

We do this by defining an erasure operation that takes an $\alpha$-colored vertex $v$ and recolors it outside of $\alpha$.  A function $f$ sensitive to flipping a tree $T \ni v$ must be sensitive under either flipping $v$ or flipping a component of $T-v$ (\cref{prop:erase}).  If it is sensitive to flipping $v$, then we can charge this to the local variance $\mc{E}(f,f)$.

Otherwise, $f$ is sensitive to flipping some component of $T-v$. The difficulty is that many different trees may give rise to the same component after erasure. Suppose for simplicity that the low-availability vertices are partitioned into cliques of size $0.99\Delta$. Each clique contains at most one red and one blue vertex. While these vertices may have very few available colors, we have many vertices to which we can move their colors.

Suppose a clique contains both colors. We move them to a random pair of vertices in the clique, first erasing any red or blue neighbors of their destinations outside the clique. There are $\Omega(\Delta^2)$ choices of destinations (\cref{claim:slots}), but fixing an edge from a surviving piece of $T$ to one of the original vertices leaves only $O(\Delta)$ choices for the other. Thus we pay $O(1/\Delta)$ per such edge. Since each low-availability vertex has only $0.01\Delta$ neighbors outside its clique, we can afford to charge all such edges between low-availability vertices back to $Z$ itself. The remaining edges are accounted for by $X(f)$ and $Y(f)$.

\paragraph{\bf Bounding the energy near vertices of high availability.}
Given our color availability results, bounding $X(f)$ in terms of $Y(f)$ is quite straightforward.  Indeed, fix a red-blue tree $T$ and a vertex $v\in T\cap U$.  Recolor $v$ with a uniformly random available third color.  Notice that $v$ is now on the boundary of each of the resulting trees.  Since $v$ has high availability, we pay $O(1/(\eps\Delta))$ for each such boundary edge (\cref{prop:erase}), giving \cref{prop:Xbound}:
\[
  X(f)\le \frac{C}{\eps}Y(f)+q^{O(1)}\mc{E}(f,f).
\]

We are thus left with bounding $Y(f)$, the contribution to variance due to high-availability vertices.  Recall that we have yet to specify our choice of weights $\omega(T,S)$.  These weights will depend on a constant $a$, and we will show \cref{thm:Ybound}:
\[
  Y(f)\le \frac{C}{a\eps}Z(f)+q^{O(1)}\mc{E}(f,f).
\]
Combining all of the proven bounds with a sufficiently large $a$ gives $Z(f) \leq \frac12Z(f) + q^{O(1)} \mc{E}(f,f)$, completing the proof (as $Z(f) \geq q^{-O(1)} \Var(f)$).

Fix a red-blue tree $T$.  For each of the $\Delta$ remaining colors $i$, let $\partial_i T$ be the set of boundary edges of $T$ whose exterior endpoint has color $i$.  Notice that
\[
  \frac{1}{\Delta}\sum_i |\partial_i T|\le |T|.
\]
Suppose for simplicity that $G$ is $\Delta$-regular, so the above inequality is nearly an equality.  How much do we expect $|\partial_i T|$ to fluctuate around $|T|$?

Fix two additional colors, say green and yellow, and consider a green vertex $v\in U$ adjacent to $T$.  If yellow is available at $v$, we can recolor $v$ yellow, moving $|N(v)\cap T|$ edges from $\partial_{\mathrm{green}} T$ to $\partial_{\mathrm{yellow}} T$.  Moreover, we can do this independently for all vertices on the boundary of $T$ which are isolated in the green-yellow subgraph.  Indeed, letting $W$ denote the set of such vertices in $U$, conditioned on $W$ and the colors outside $W$, we have
\[
  \Var\bigl(|\partial_{\mathrm{green}} T|\bigr)
  =\frac14\sum_{v\in W}|N(v)\cap T|^2
  \ge \frac14 e(T,W).
\]
Since each vertex in $U$ has $\Omega(\eps\Delta)$ available colors on average, averaging over the choice of green and yellow gives fluctuations of order at least
\[
  \eps\frac{|e(T, U\setminus T)|}{\Delta}
\]
in the second moment.  We will need such an estimate weighted by the squared Fourier coefficients of $f$.  As before, if these coefficients change significantly under the above recolorings, we can charge this change to the variance of single-site updates (\cref{sec:disp}).

To obtain an upper bound on these fluctuations, we return to the three-color inequality (\cref{lem:threecolor}).  Recall that this inequality holds for \emph{any} choice of marked vertices, provided we only flip trees containing no marked vertices.  We will exploit this additional flexibility by choosing the marks randomly.

Suppose $T$ has $|T|-k$ edges to green vertices and $|T|+k$ edges to yellow vertices.  Simply summing the three-color inequality over the choice of the third color loses all dependence on $k$.  Instead, we mark vertices at rates increasing with their degree in the three-color subgraph.  Notice that $T$ will then remain unmarked longer on average when our third color is green.  By giving time $t$ weight proportional to $t^{a-1}$, we can amplify this difference.

Roughly speaking, this gives an upper bound of $O(|T|/a)$ on the average squared fluctuations of $|\partial_i T|$ (\cref{lem:clock-boundary} and \cref{lem:upper-fluct}).  Comparing with the lower bound above gives \cref{thm:Ybound}, completing the proof.

\paragraph{\bf The lower bound.}
In \cref{sec:lower} we count bipartite graphs together with their proper colorings.  Opposite imbalances in red and blue on the two sides decrease the number of colorings but increase the number of compatible matchings.  We show that these effects nearly cancel, allowing the variance of the red count on one side to exceed its single-site Dirichlet form by a factor of order $q/(q-\Delta)$.

\subsection*{Acknowledgments and AI disclosure}
All proof ideas came from extensive discussion with GPT-6.3 Astra.  Codex was used to help with preparing the manuscript.  All mathematical content, the final text, and errors are the responsibility of the author.

The author is grateful to Vishesh Jain for helpful discussions in the preparation of this manuscript, and to Eric Vigoda for many helpful discussions regarding sampling graph colorings.  The author is partially supported by a Simons Dissertation Fellowship.

\section{The spectral gap of the tree dynamics}\label{sec:trees}

\subsection{The tree dynamics and its Fourier representation}\label{sec:tree-dynamics}

Let $G$ be a nonempty finite simple graph on $n$ vertices with maximum degree at most $\Delta$, let $q \ge \Delta + 2$, and let $\mu$ be the uniform distribution on proper $q$-colorings of $G$. For any unordered color pair $\alpha \in \binom{[q]}{2}$, condition $\sigma \sim \mu$ on the vertex set $\sigma^{-1}(\alpha)$ and on all colors $\sigma(v)$ for $v \notin \sigma^{-1}(\alpha)$. Each component $C$ of $G[\sigma^{-1}(\alpha)]$ has two proper orientations, encoded by conditionally independent uniform signs $\xi_C \in \{-1, 1\}$. Throughout, $C$ denotes an arbitrary component and $T$ denotes a tree component.

For a color pair $\alpha$ and threshold $s > 0$, let $P_{\alpha,s}$ independently resample the signs of all tree components of $\alpha$ of size at most $s$. In the positive-semidefinite convention, the generator of the tree dynamics is
\[
  L := \sum_{\alpha \in \binom{[q]}{2}} L_\alpha, \qquad L_\alpha := \int_0^\infty (I - P_{\alpha,s})\,\frac{ds}{s^2}.
\]
The integrand vanishes for $s < 1$, and rounding $s$ down to the nearest integer recovers the chain from the introduction.

\begin{theorem}\label{thm:trees}
For every $q \ge \Delta + 2$, the kernel of $L$ consists only of constant functions and
\[
  \gap(L) \ge \frac{q - \Delta}{2}.
\]
\end{theorem}

A central tool in our analysis is Boolean Fourier analysis. Conditioned on $\sigma^{-1}(\alpha)$ and the colors outside this set, a real-valued function $f$ restricts to the Boolean cube of component signs $\xi = (\xi_C)$. The characters $\chi_S$, indexed by subsets $S$ of two-color components, form an orthonormal basis for the uniform measure on this cube:
\[
  \chi_S(\xi) := \prod_{C \in S} \xi_C,\qquad
  f(\xi) = \sum_S \hat f_\alpha(S)\chi_S(\xi),\qquad
  \hat f_\alpha(S) := \E_\xi\bigl[f(\xi)\chi_S(\xi)\bigr].
\]
We call $S$ the \emph{support} of $\chi_S$ and say that $S$ \emph{selects} its components. Since $L_\alpha$ resamples only trees, $L_\alpha \chi_S = 0$ if $S$ contains no tree. We therefore retain only supports $S$ containing a tree, and let $T_S$ be a smallest tree in $S$, breaking ties by a fixed ordering of subsets of $V(G)$.

Resampling up to size $s$ erases a retained character $\chi_S$ precisely when $s \ge |T_S|$, so $L_\alpha$ acts on $\chi_S$ with multiplier $\int_{|T_S|}^\infty s^{-2}\,ds = 1/|T_S|$. Thus each $L_\alpha$ is self-adjoint and positive semidefinite, and the Dirichlet form of $L$ is
\begin{equation}\label{eq:treeform}
  \langle f, Lf\rangle = \E_\mu\left[\sum_{\alpha,S} \frac{\hat f_\alpha(S)^2}{|T_S|}\right],
\end{equation}
where $\E_\mu$ averages over $\sigma \sim \mu$, and for each $\sigma$ the sum runs over all $\alpha \in \binom{[q]}{2}$ and retained supports $S$ on the cube determined by $\sigma$ and $\alpha$.

\subsection{The three-color inequality and the spectral gap}\label{sec:tree-gap}

To control the cross terms in $\|Lf\|^2$, we use a three-color estimate proved in \cref{sec:graded,sec:zero-mass,sec:induction}. Let $H$ be a finite three-colorable loopless multigraph, where edges are counted with multiplicity and two parallel edges form a cycle, and let $\mu_H$ be uniform on proper three-colorings of $H$.

Mark an arbitrary subset of vertices of $H$, and call a two-color tree component \emph{unmarked} if it contains no marked vertex. Resampling only unmarked trees leaves $\mu_H$ stationary; we retain only supports $S$ containing an unmarked tree and take $T_S$ to be a smallest unmarked tree in $S$ under the same tie rule. Write $L^H := \sum_\alpha L_\alpha^H$ for this generator.

For vertex sets $X,Y$, let $e(X,Y)$ count the edges from $X$ to $Y$, counting each edge inside $X\cap Y$ twice. We identify graphs with their vertex sets. For vertex sets $T,W$, write $\partial_W T$ for the set of edges from $T$ to $W\setminus T$, so $|\partial_W T|=e(T,W\setminus T)$. In particular, $\partial_H T$ is the edge boundary of $T$ in $H$. For a coloring $\sigma$ and a color $i$, write $\partial_i T:=\partial_{\sigma^{-1}(i)} T$.

\begin{remark}
One may picture each marked vertex as carrying a self-loop counted only when testing whether a component is a tree, creating a cycle of length one. This explains the extra mark in the degree-two case of \cref{sec:induction}.
\end{remark}

\begin{lemma}\label{lem:threecolor}
For every such multigraph $H$, every choice of marked vertices, and every real-valued function $f$ on the proper three-colorings of $H$,
\[
  \|L^H f\|^2 \ge \E_{\mu_H}\left[\sum_{\alpha,S}
  \frac{|T_S| + 2 - |\partial_H T_S|}{2 |T_S|^2}\,\hat f_\alpha(S)^2\right].
\]
\end{lemma}

\begin{proof}[Proof of \cref{thm:trees}]
If $q \leq 2$ then the statement is trivial.

For each color triple $\Gamma \in \binom{[q]}{3}$, set $L_\Gamma := \sum_{\alpha \subset \Gamma} L_\alpha$. Then
\begin{align*}
\langle Lf, Lf \rangle & = \sum_{\alpha \in \binom{[q]}{2}} \|L_\alpha f\|^2 + \sum_{\Gamma \in \binom{[q]}{3}} \sum_{\alpha \ne \beta \subset \Gamma} \langle L_\alpha f, L_\beta f \rangle + \sum_{\alpha \cap \beta = \emptyset} \langle L_\alpha L_\beta f, f \rangle \\
& \geq \sum_{\Gamma \in \binom{[q]}{3}} \left( \| L_\Gamma f\|^2 - \frac{q-3}{q-2} \sum_{\alpha \subset \Gamma} \|L_\alpha f\|^2 \right) + 0.
\end{align*}
The first two terms of each are exactly equal, by observing that each diagonal term $\|L_\alpha f\|^2$ occurs in $q-2$ triples.  The last term is nonnegative as $L_\alpha$ and $L_\beta$ commute and are each positive semidefinite, so $L_\alpha L_\beta$ is positive semidefinite.

Fix a triple $\Gamma$.  Condition on the vertex set $\sigma^{-1}(\Gamma)$ and on the values $\sigma$ outside this set. The induced subgraph $H$ carries a uniform proper three-coloring with unmarked tree generator $L_\Gamma$, so we may apply \cref{lem:threecolor} and \eqref{eq:treeform} to get
\begin{align*}
    \langle Lf, Lf \rangle & \geq \mb{E}_\mu \left[ \sum_{\Gamma \in \binom{[q]}{3}} \sum_{\alpha\subset\Gamma} \sum_S \left( \frac{|T_S| + 2 - |\partial_H T_S|}{2 |T_S|^2} - \frac{q-3}{(q-2)|T_S|^2} \right) \hat f_\alpha(S)^2 \right] \\
    & = \mb{E}_\mu \left[ \sum_{\alpha \in \binom{[q]}{2}} \sum_S \left( -\frac{q-3}{|T_S|^2} + \sum_{i \notin \alpha} \frac{|T_S| + 2 - |\partial_i T_S|}{2|T_S|^2} \right) \hat f_\alpha(S)^2 \right] \\
    & = \mb{E}_\mu \left[ \sum_{\alpha \in \binom{[q]}{2}} \sum_S \left( -\frac{q-3}{|T_S|^2} + \frac{(q-2)(|T_S|+2) - |\partial_G T_S|}{2|T_S|^2} \right) \hat f_\alpha(S)^2 \right] \\
    & = \mb{E}_\mu \left[ \sum_{\alpha \in \binom{[q]}{2}} \sum_S \left( \frac{q |T_S| - e(T_S,G)}{2|T_S|} \right) \frac{ \hat f_\alpha(S)^2 }{|T_S|} \right].
\end{align*}

Here $\partial_H T_S=\partial_i T_S$ when $\Gamma=\alpha\cup\{i\}$, since $T_S$ is a two-color component. Thus $\sum_{i\notin\alpha}|\partial_i T_S|=|\partial_G T_S|$. Since $T_S$ is a tree, $e(T_S,G)=|\partial_G T_S|+e(T_S,T_S)=|\partial_G T_S|+2(|T_S|-1)$.

Now, notice that the parenthetical coefficient is $\mb{E}_{v \in T_S}[q - \deg v]/2 \geq (q-\Delta)/2$.  Thus, using the other direction of \eqref{eq:treeform},
\[ \langle Lf,Lf \rangle \geq \frac{q-\Delta}{2} \mb{E}\left[ \sum_{\alpha,S} \frac{\hat f_\alpha(S)^2}{|T_S|} \right] = \frac{q-\Delta}{2} \langle Lf, f \rangle. \]

Since the dynamics are ergodic, there is at most $1$ zero eigenvalue.
Thus $L$ has spectral gap at least $(q-\Delta)/2$ as desired.
\end{proof}

\subsection{A weighted three-color inequality}\label{sec:graded}

We prove \cref{lem:threecolor} in a weighted form allowing arbitrary positive vertex masses $m_v > 0$. For an unmarked tree $T$, set
\[
  m_T := \sum_{v \in T} m_v,\qquad
  b_v := \frac{3 - \deg_H(v)}{2}, \qquad
  b_T := \sum_{v \in T} b_v = \frac{|T| + 2 - |\partial_H T|}{2}.
\]
Notice $b_v$ is the local analogue of $(q-\Delta)/2$, as we are using $3$-colorings.

Replacing size by mass in \cref{sec:tree-dynamics}, let $P_{\alpha,m,s}$ independently resample the orientations of all unmarked tree components $T$ of $\alpha$ with $m_T \le s$, and define
\begin{align*}
  L_{\alpha,m} &:= \int_0^\infty (I - P_{\alpha,m,s})\,\frac{ds}{s^2},
  & L_m &:= \sum_\alpha L_{\alpha,m},\\
  B_{\alpha,m} &:= \left.\frac{d}{dt} L_{\alpha,m-tb}\right|_{t=0^+},
  & B_m &:= \sum_\alpha B_{\alpha,m}.
\end{align*}
Unit masses $m_v \equiv 1$ recover $L_\alpha^H$ and $L^H$.

\begin{observation}\label{obs:multipliers}
On a retained character $\chi_S$, let $T_S$ minimize $m_T$ among unmarked trees in $S$, breaking ties by maximizing $b_T$. Then $L_{\alpha,m}$ and $B_{\alpha,m}$ act on $\chi_S$ with multipliers $1/m_{T_S}$ and $b_{T_S}/m_{T_S}^2$, respectively, and both vanish on all other characters.
\end{observation}

\begin{proof}
Since $P_{\alpha,m,s}$ erases $\chi_S$ precisely when $s \ge m_{T_S}$, $L_{\alpha,m}$ has multiplier $\int_{m_{T_S}}^\infty s^{-2}\,ds = 1/m_{T_S}$. For small $t > 0$, the least shifted mass in $S$ is $m_{T_S} - t b_{T_S}$, whose reciprocal has right derivative $b_{T_S}/m_{T_S}^2$ at $t = 0^+$.
\end{proof}

\begin{proposition}\label{prop:weightedthree}
For every finite $3$-colorable loopless multigraph $H$, every choice of marked vertices, every assignment of positive vertex masses $m$, and every real-valued function $f$ on the proper three-colorings of $H$,
\[
  \|L_m f\|^2 \ge \langle f, B_m f \rangle.
\]
\end{proposition}

For unit masses, breaking ties by maximizing $b_T$ only increases the right-hand side of \cref{prop:weightedthree}, so \cref{prop:weightedthree} implies \cref{lem:threecolor} for any prescribed tie rule.

\subsection{Reduction to a zero-mass vertex}\label{sec:zero-mass}

To prepare for induction, we shift the masses until an unmarked vertex $v$ has mass zero. We can then replace $f$ by a function $h$ that ignores the color at $v$, at a cost controlled by the following lemma. We extend $L_{\alpha,m}$ and $B_{\alpha,m}$ to nonnegative masses using \cref{obs:multipliers}, setting both multipliers to zero when $m_{T_S}=0$.

Given positive masses $m$, suppose some unmarked vertex $u$ has $b_u>0$. Set
\begin{equation}\label{eq:mass-shift}
  t := \min_{u\text{ unmarked},\, b_u > 0} \frac{m_u}{b_u},\qquad
  m'_u := m_u - t b_u \quad \text{for each unmarked } u,
\end{equation}
leaving marked masses unchanged. Then $m'_u \ge 0$ for every vertex $u$.

\begin{lemma}\label{lem:zero-mass}
Suppose the minimum in \eqref{eq:mass-shift} is attained at a unique vertex $v$. Let $A_v$ be the set of colors available at $v$ given the colors off $v$. Let $f$ be any real-valued function on the proper three-colorings of $H$. Then there exists a function $h$ of the colors off $v$ such that $r:=L_m f - L_{m'} h$ has conditional mean zero given those colors and
\[
  \langle f, B_m f\rangle
  \le \langle h, B_{m'} h\rangle + \E_{\mu_H}\!\left[\frac{2b_v}{|A_v|}\,r^2\right].
\]
\end{lemma}

\begin{proof}
We keep $g := L_m f$ fixed and compare two decompositions of $g$ into three summands, one per color pair. Start with $g_\alpha=L_{\alpha,m}f$, so $g=\sum_\alpha g_\alpha$. For each retained support $S$ on each $\alpha$-cube, choose unmarked trees $T,T'$ in $S$ of least original and shifted mass, respectively, breaking ties as in \cref{obs:multipliers}. Since $m'_{T'}\le m'_T$ and $m_T\le m_{T'}$,
\[
  t b_T\le m_T-m'_{T'}\le t b_{T'}.
\]
Hence for all real $x,y$,
\[
  t(b_{T'} y^2-b_T x^2)\ge (m_T-m'_{T'})(y^2-x^2)
  =(m_T+m'_{T'})(y-x)^2+2(m_T x-m'_{T'} y)(y-x).
\]

We will construct a function $h$ and a second decomposition $g=\sum_\alpha g'_\alpha$ using only retained characters, with
\[
  m_T\widehat{g_\alpha}(S)=\hat f_\alpha(S),\qquad
  m'_{T'}\widehat{g'_\alpha}(S)=\hat h_\alpha(S).
\]
The first equality holds by \cref{obs:multipliers}. Apply the inequality above to $x=\widehat{g_\alpha}(S)$ and $y=\widehat{g'_\alpha}(S)$, sum over $\alpha,S$ and average over the coloring. By Parseval the cross term becomes
\[
  2\Big\langle f-h,\sum_\alpha(g'_\alpha-g_\alpha)\Big\rangle=0.
\]
Dropping the nonnegative square and dividing by $t$ gives
\[
  \langle f,B_m f\rangle=\E_{\mu_H}\sum_{\alpha,S} b_T\widehat{g_\alpha}(S)^2
  \le \E_{\mu_H}\sum_{\alpha,S} b_{T'}\widehat{g'_\alpha}(S)^2.
\]

\paragraph{\bf Constructing the second decomposition.}
The zero-mass characters ($m'_{T'}=0$) are exactly those selecting the singleton at $v$.

Let $P$ be conditional expectation given the colors off $v$. We choose $h$ so that $h=Ph$ and $PL_{m'} h=Pg$. This is possible since any function of the colors off $v$ with zero $L_{m'}$-energy also has zero $L_m$-energy and is therefore orthogonal to $g=L_m f$.

Start with $g'_\alpha=L_{\alpha,m'}h$. The remainder $r:=g-L_{m'} h$ satisfies $Pr=0$. Fix the colors off $v$. At color $i\in A_v$, add $(r(i)-r(j))/|A_v|$ to $g'_{\{i,j\}}$ for each other available color $j$. These corrections sum to $r(i)$ and are odd in the singleton sign at $v$. Thus they affect only zero-mass characters, where $m'_{T'}=\hat h_\alpha(S)=0$.

On the zero-mass characters $b_{T'}=b_v$. Since
\[
  \sum_{i,j\in A_v}\left(\frac{r(i)-r(j)}{|A_v|}\right)^2
  =\frac{2}{|A_v|}\sum_{i\in A_v} r(i)^2,
\]
Parseval's identity gives $\E_{\mu_H}[(2b_v/|A_v|)r^2]$ for the contribution of the zero-mass characters to the second decomposition. The positive-mass characters contribute $\langle h,B_{m'} h\rangle$, proving \cref{lem:zero-mass}.
\end{proof}

\subsection{Proof of the weighted three-color inequality}\label{sec:induction}

\begin{proof}[Proof of \cref{prop:weightedthree}]
We proceed by induction on $|V(H)|$. If $b_u \le 0$ for every unmarked vertex $u$, then $B_m \le 0$ and the inequality is immediate. This includes the empty graph.

Otherwise, define $t,m'$ by \eqref{eq:mass-shift}. For generic masses, a unique vertex $v$ has $m'_v=0$, and distinct subsets of the remaining unmarked vertices have distinct shifted masses. To recover arbitrary masses, perturb $m_u$ to $m_u-\eps b_u$, apply a generic $o(\eps)$ perturbation, and let $\eps\downarrow 0$. This selects the largest $b_T$ among original ties, as required by \cref{obs:multipliers}.

Apply \cref{lem:zero-mass}. It remains to bound the right-hand side of \cref{lem:zero-mass} by $\|L_m f\|^2$. Since $b_v>0$, we have $\deg_H(v)\le 2$. We delete $v$ and, in the degree-two case, also consider the graph obtained by identifying its neighbors. View $h$ as a function on proper three-colorings of $H_0:=H-v$. Write $L^{(0)},B^{(0)}$ for the operators on $H_0$ with the positive shifted masses $m'_u$.

If $v$ is isolated or a leaf, every coloring of $H_0$ has the same number $|A_v| = 2b_v$ of extensions. An isolated $v$ has no effect since $h$ ignores its singleton sign. For a leaf $v$ and a fixed pair $\alpha$, if the neighbor's color lies outside $\alpha$, then $v$ is again a singleton. Otherwise one extension gives $v$ a color outside $\alpha$ and the other attaches $v$ as a zero-mass leaf, preserving unmarked trees and masses while changing $b_T$ by $-1/2$ and $+1/2$ respectively (since $b_v = 1$). Thus $L_{m'} h = L^{(0)}h$ is constant over extensions and the two $B$-forms agree on average. Because $|A_v| = 2b_v$ and $r$ has mean zero over extensions, induction on $H_0$ bounds the right-hand side of \cref{lem:zero-mass} by $\|L_{m'} h\|^2 + \|r\|^2 = \|L_m f\|^2$.

Suppose $\deg_H(v) = 2$ with neighbors $u, w$ (possibly $u = w$). A coloring $\sigma$ of $H_0$ has one extension if $\sigma(u) \ne \sigma(w)$ and two if $\sigma(u) = \sigma(w)$. Let $\tau$ be the operator that swaps the two extensions when both exist and fixes unique extensions. Then $\tau r = -r$, and since $r$ vanishes on unique extensions and $2b_v/|A_v| = 1/2$ on non-unique extensions, the error term in \cref{lem:zero-mass} is $\frac12\|r\|^2$. Completing the square gives
\[
  \|L_m f\|^2 - \frac12\|r\|^2
  = \langle L_{m'} h, \tau L_{m'} h\rangle + \frac12\|L_m f - \tau L_{m'} h\|^2,
\]
so it suffices to prove
\[
  \langle L_{m'} h, \tau L_{m'} h\rangle \ge \langle h, B_{m'} h\rangle.
\]

We apply induction both to the coloring space $\Omega_0$ of $H_0$ and to $\Omega_1 := \{\sigma \in \Omega_0 : \sigma(u) = \sigma(w)\}$. When nonempty, $\Omega_1$ is the coloring space of a smaller multigraph $H_1$: for $u \ne w$, identify $u$ and $w$ in $H_0$ (adding their masses, preserving any mark, and keeping parallel edges); for $u = w$, take $H_1 = H_0$ with $u$ additionally marked to record the loop left by suppressing $v$. (Omit all $H_1$ terms if $\Omega_1 = \emptyset$.)

For the rest of this subsection, work with counting measure, using subscripts $0, 1$ on $\Omega_0, \Omega_1$. Let $L^{(1)}, B^{(1)}$ be the operators on $H_1$ acting on $h|_{\Omega_1}$, and for each pair $\alpha$ set $d_\alpha(\sigma) := (L_\alpha^{(1)}h)(\sigma) - (L_\alpha^{(0)}h)(\sigma)$ for $\sigma \in \Omega_1$. We claim that
\begin{equation}\label{eq:swap}
  \langle L_{m'} h, \tau L_{m'} h\rangle
  = \|L^{(0)}h\|_0^2 + \|L^{(1)}h\|_1^2 - \sum_\alpha \|d_\alpha\|_1^2.
\end{equation}
Fix $\sigma \in \Omega_0$ and write $p := (L^{(0)}h)(\sigma)$. If $\sigma(u) \ne \sigma(w)$, then for every pair $\alpha$, either the color of $v$ lies outside $\alpha$ or $v$ is a zero-mass leaf, so $L_{m'} h = p$ on the unique extension. Suppose instead $\sigma(u) = \sigma(w) = i$ and call the other colors $j, k$. The pair $\{j, k\}$ contributes identically on both graphs and extensions since $h$ ignores the singleton at $v$. Coloring $v$ with $j$ connects $u$ and $w$ through $v$ in $\{i, j\}$ and leaves $\{i, k\}$ unchanged; on $L_{\{i,j\},m'}h$, connecting through a zero-mass vertex has the same effect as identifying $u$ and $w$ (components merge with added masses and matched signs, or form a cycle recorded by the extra mark if $u = w$). Writing $d_{ij} := d_{\{i,j\}}(\sigma)$ and $d_{ik} := d_{\{i,k\}}(\sigma)$, we obtain
\[
  \begin{array}{cc|cc}
    (L^{(0)}h)(\sigma) & (L^{(1)}h)(\sigma) & (L_{m'} h)(\sigma,j) & (L_{m'} h)(\sigma,k) \\ \hline
    p & p + d_{ij} + d_{ik} & p + d_{ij} & p + d_{ik}
  \end{array}.
\]
The two extensions contribute $2(p + d_{ij})(p + d_{ik}) = p^2 + (p + d_{ij} + d_{ik})^2 - d_{ij}^2 - d_{ik}^2$, and summing over $\sigma$ yields \eqref{eq:swap}. All cross terms match, leaving one error term per color pair. The following claim bounds each error by the gain in the corresponding $B$-forms.

\begin{claim}\label{lem:pair-merge}
For each color pair $\alpha$,
\[
  \langle h, B_\alpha^{(0)}h\rangle_0 + \langle h, B_\alpha^{(1)}h\rangle_1
  - \langle h, B_{\alpha,m'}h\rangle \ge \|d_\alpha\|_1^2.
\]
\end{claim}

\begin{proof}
Fix a conditional cube for $\alpha$ in $H_0$. If neither $u$ nor $w$ uses $\alpha$, the singleton at $v$ has no effect. If only one does, $v$ is a forced leaf; deleting $v$ increases that neighbor's vertex coefficient by $1/2$, cancelling the loss of $b_v = 1/2$ in $b_T$. In both cases the forms agree and $d_\alpha = 0$.

Suppose both $u$ and $w$ use $\alpha$. Giving $v$ a color outside $\alpha$ yields the original cube in $H_0$, while giving it a color in $\alpha$ yields the equal-color subcube in $H_1$ (if nonempty). Masses agree in both comparisons, and only two changes occur in $b_T$:
\begin{itemize}
  \item deleting $v$ increases $b_T$ by $1/2$ for each edge between $T$ and $v$;
  \item identifying $u, w$ instead of joining them through $v$ decreases $b_T$ by $1$ for the merged tree (two fewer vertices and the same number of boundary edges).
\end{itemize}
For $\ell \in \{0,1\}$, call a character's multiplier under $L_\alpha^{(\ell)}$ its \emph{rate} in $H_\ell$. This is the largest reciprocal mass among unmarked trees it selects, or $0$ if none. By genericity, any positive rate comes from a unique unmarked tree.

If $u$ and $w$ lie in the same $\alpha$-component, the equal-color subset is either empty (leaving only the nonnegative deletion gain) or the entire cube. In the latter case, identification excludes this component from the unmarked trees; whenever it determines a character's rate $r_0$ in $H_0$, deletion increases its $b_T$ by $1$ and the character's new rate $r_1$ satisfies $0 \le r_1 \le r_0$, so the gain $r_0^2$ bounds $(r_0 - r_1)^2$. All other rates stay fixed, and Parseval's identity gives the bound.

\paragraph{\bf Merging two components.}
Suppose now that $u$ and $w$ lie in distinct components with reciprocal masses $a$ and $b$ (taking rate $0$ for marked or cyclic components). The merged component is an unmarked tree precisely when both were, with rate $c := ab/(a + b)$ (or $0$ if $a = b = 0$). Orient the component signs $\xi, \eta$ so that $\xi = \eta$ means $\sigma(u) = \sigma(w)$. Fixing a character of rate $r$ in the remaining signs and suppressing it, restricting $h$ to the smaller cube maps
\[
  h_0 + h_1 \xi + h_2 \eta + h_{12} \xi\eta
  \quad \longmapsto \quad
  (h_0 + h_{12}) + (h_1 + h_2)\xi.
\]
Apply Parseval's identity on each cube and divide by the size of the equal-color subcube. Since the $H_0$-cube is twice as large, the gain of $1/2$ in $b_T$ counts twice, so whenever a neighbor's component determines the rate, deletion contributes that squared rate times the squared coefficient.

For the even terms, $h_0$ keeps rate $r$, while $h_{12}$ drops from $\max(r, a, b)$ to $r$; if it drops, the squared change is at most $\max(a, b)^2$, matching the deletion gain. For the odd terms, set $p_1 := \ind_{\{a > r\}} a |h_1|$ and $p_2 := \ind_{\{b > r\}} b |h_2|$. Deletion gains $p_1^2 + p_2^2$, which must cover the squared difference of the two actions and the loss from identification, namely $d_1^2 + d_2^2$, where
\begin{align*}
  d_1 &:= \bigl(\max(r, a) - \max(r, c)\bigr) h_1 + \bigl(\max(r, b) - \max(r, c)\bigr) h_2,\\
  d_2 &:= \ind_{\{c > r\}} c (h_1 + h_2).
\end{align*}
If $a + b = 0$, both vanish. Otherwise, we have the coordinatewise bound
\[
  \begin{pmatrix} |d_1| \\ |d_2| \end{pmatrix}
  \le \frac{1}{a + b}
  \begin{pmatrix} a & b \\ b & a \end{pmatrix}
  \begin{pmatrix} p_1 \\ p_2 \end{pmatrix},
\]
since the coefficient of $h_1$ in $d_1$ vanishes for $a \le r$ and is at most $a - c = a^2/(a + b)$ otherwise (and similarly for $h_2$), while $c > r$ implies $a, b > r$. Because this $2 \times 2$ matrix is a convex combination of the identity and the coordinate swap, $d_1^2 + d_2^2 \le p_1^2 + p_2^2$. Summing over remaining characters and cubes proves the claim.
\end{proof}

We apply the inductive hypothesis to $H_0$ and $H_1$ in \eqref{eq:swap} and then sum \cref{lem:pair-merge} over $\alpha$ to obtain
\begin{align*}
  \langle L_{m'} h,\tau L_{m'} h\rangle
  &\ge \langle h,B^{(0)}h\rangle_0+\langle h,B^{(1)}h\rangle_1-\sum_\alpha\|d_\alpha\|_1^2\\
  &\ge \langle h,B_{m'} h\rangle.
\end{align*}
This completes the induction. Taking unit masses now gives \cref{lem:threecolor}.
\end{proof}

\section{Warm-up: Rapid mixing for constant \texorpdfstring{$\Delta$}{Δ}}\label{sec:warmup}

\begin{proof}[Proof of \cref{thm:quasipolynomial}]
    By \cref{thm:trees}, we have
    \[ \Var(f) \leq \mc{E}_\text{tree}(f,f) = \mb{E}\left[ \sum_\alpha \sum_S \frac{\hat f_\alpha(S)^2}{|T_S|} \right]. \]

    Fix $\alpha$.  Then
    \[ \mb{E}\left[ \sum_{S : |T_S| \geq q(q-1)} \frac{\hat f_\alpha(S)^2}{|T_S|} \right] \leq \frac{1}{q(q-1)} \mb{E}\left[ \sum_S \hat f_\alpha(S)^2 \right] \leq \frac{\Var f}{q(q-1)}. \]

    Summing over all $\alpha$, we get total contribution at most $\Var f/2$ from ``large'' supports $|T_S| \geq q(q-1)$.  Thus
    \begin{equation} \label{eq:small-trees} \frac12 \Var(f) \leq \mb{E}\left[ \sum_\alpha \sum_{S : |T_S| < q(q-1)} \frac{\hat f_\alpha(S)^2}{|T_S|} \right] \\ \leq \mb{E}\left[ \sum_\alpha \sum_{S : |T_S| < q(q-1)} {\hat f_\alpha(S)^2} \right]. \end{equation}

    For a tree component $T$ of $G[\sigma^{-1}(\alpha)]$, let $\sigma^T$ denote the coloring obtained by interchanging the two colors of $\alpha$ on $T$.  Then by Parseval,
    \[ \frac12 \Var(f) \leq \frac14\mb{E}\left[ \sum_\alpha \sum_{T : |T|<q(q-1)} \bigl( f(\sigma) - f(\sigma^T) \bigr)^2 \right] = \mc{E}_\text{small trees}(f,f), \]    
    where $\mc{E}_\text{small trees}$ denotes the Dirichlet form of the dynamics where each tree of size $< q(q-1)$ resamples its coloring at rate $1$.

    We use the following canonical paths bound both here and in \cref{lem:treecost}.  Let $J$ be any set of triples $(\sigma,\alpha,T)$ where $\sigma\in\Omega$, $\alpha$ is a color pair, and $T$ is a tree component of $G[\sigma^{-1}(\alpha)]$.  For each triple, choose a path of legal single-site recolorings from $\sigma$ to $\sigma^T$.  If each path has length at most $L$ and each directed transition occurs at most $B$ times across all paths, then
    \begin{equation}\label{eq:congestion}
        \frac{1}{4|\Omega|}\sum_{(\sigma,\alpha,T)\in J}\bigl(f(\sigma)-f(\sigma^T)\bigr)^2
        \leq \frac{LB}{4|\Omega|}\sum_{\eta\to\eta'}\bigl(f(\eta)-f(\eta')\bigr)^2
        \leq \frac{qLB}{2}\mc{E}(f,f).
    \end{equation}
    Indeed, telescoping along each path and applying Cauchy--Schwarz costs a factor of $L$.  Summing over $J$ counts each directed transition $\eta\to\eta'$ at most $B$ times.  The second inequality follows since $\mu$ is uniform and each such transition has rate $nP(\eta,\eta')\geq 1/q$.

    Here we take $J$ to consist of all such triples with $|T|<q(q-1)$, so the left side of \eqref{eq:congestion} is $\mc{E}_\text{small trees}(f,f)$.  We switch a singleton directly.  Otherwise, choose a centroid $v$ of $T$, so that each component of $T-v$ has size at most $|T|/2$.  Recolor $v$ with a color outside $\alpha$.  This is possible since at least two colors are available and a neighbor of $v$ uses the other color in $\alpha$.  Recursively switch the components of $T-v$ one at a time, then give $v$ its target color.  Fix all choices deterministically.  The path has length at most $2|T|$.

    Fix a transition $(\eta,\eta')$ at $u$ and fix $\alpha$.  We bound the number of tuples $(\sigma,T)$, first counting possible $T$.  Let $T_0$ be the component of $u$ in $G[\eta^{-1}(\alpha) \cup \{u\}]$.  The first possibility is $T = T_0$.  Otherwise, there is some previously flipped centroid $v_1 \in N(T_0)$ in the neighborhood of this component, which has size at most $\Delta |T_0| < q^3$.  Let $T_1$ be the component of $u$ in $G[\eta^{-1}(\alpha) \cup \{u, v_1\}]$; note that $|T_1| \geq 2|T_0|$ by construction.  We can continue this process, generating candidates $T_\ell$ with $|T_\ell| \geq 2^\ell |T_0|$; as $|T| \leq q(q-1)$, we know $\ell = O(\log q)$ steps suffice.  Thus there are $q^{O(\log q)}$ possible choices of $T$, and each such choice has at most $2$ possible choices $\sigma$ (by the two $\alpha$-colorings of $T$).
    
    Thus at most $q^{O(\log q)}$ triples $(\sigma,\alpha,T)$ use any transition.  Since each path has length at most $2q^2$, we may take $L=2q^2$ and $B=q^{O(\log q)}$.  Applying \eqref{eq:congestion} gives
    \[
        \frac12\Var(f)\leq \mc{E}_\text{small trees}(f,f)
        \leq q^{O(\log q)}\mc{E}(f,f).
    \]
    Since $\mc{E}(f,f)=n\langle f,(I-P)f\rangle_\mu$, we get inverse spectral gap $n \, q^{O(\log q)}$.  If $q/\Delta \geq 3$, then e.g.~\cite{hayes2006} gives rapid mixing; otherwise $q = O(\Delta)$ and so we get \cref{thm:quasipolynomial}.
\end{proof}


\section{Color availability and the reserve color}\label{sec:avail}

Until the proof of \cref{thm:main} in \cref{sec:final}, assume $q \ge 3$ and work with the degree bound $\Delta = q - 2$.

\subsection{Tracked vertices and the reserve color}\label{sec:reserve}

Fix a color pair $\alpha$ and label its colors red and blue in a fixed order. Call a vertex \emph{active} if it carries red or blue, and call the other $\Delta$ colors \emph{ordinary}. The \emph{tracked set} $A \subseteq V(G)$ consists of all vertices in nontrivial active components together with all isolated blue vertices; we call the isolated red vertices \emph{latent}.

Conditioned on $A$, every isolated vertex of $G[A]$ is blue and the nontrivial components of $G[A]$ carry independent uniform orientations. Independently of these orientations, $G - A$ carries a uniform proper list coloring: every list contains the $\Delta$ ordinary colors, and the \emph{reserve color} $*$ (representing red) is allowed precisely at vertices with no neighbor in $A$. Indeed, a latent vertex can have neither a tracked neighbor nor another latent neighbor, and these are the only constraints on red outside $A$. Every vertex $v \in V(G - A)$ either loses a neighbor to $A$ or retains $*$, so its list has size at least $\deg_{G-A}(v) + 1$.

\subsection{Availability and inverse availability}\label{sec:avail-statement}

How many colors remain available at $v$ under a uniform proper coloring of $G - v$? If $N(v)$ is a clique, its vertices must use distinct colors. If $N(v)$ is independent, its vertices choose colors independently given the colors outside $N[v]$, and repetitions free additional choices for $v$. We quantify this gain in terms of the missing edges in $N(v)$.

To generalize \cref{sec:reserve}, label the $\Delta$ \emph{ordinary} colors $1,\ldots,\Delta$ and allow the \emph{reserve color} $*$ at certain vertices. Let $H$ be an induced subgraph of $G$, and give each $u \in V(H)$ a color list $\mc{L}_u$ satisfying
\[
  [\Delta] \subseteq \mc{L}_u \subseteq [\Delta] \cup \{*\},
  \qquad |\mc{L}_u| \ge \deg_H(u) + 1.
\]
Every induced subgraph $F$ of $H$ inherits these lists. Write $\Omega_F$ for the proper list colorings of $F$, and $\E_F, \PP_F$ for uniform expectation and probability on $\Omega_F$. For $\sigma \in \Omega_F$ and $u \in V(H)$, let $A_u(\sigma)$ be the set of colors in $\mc{L}_u$ unused by the colored neighbors of $u$. If $u \in V(F)$, then $\sigma(u) \in A_u(\sigma)$. We write $A_u$ when the coloring is clear.

Let $M_v(H)$ count the missing edges in $H[N_H(v)]$ and define
\[
  a_v(H) := q - \deg_H(v) + \frac{M_v(H)}{\Delta},
  \qquad a_v := a_v(G).
\]
This is a deterministic quantity which approximates $|A_v|$.
By the list conditions, $|A_v| \ge \max\{1, \Delta - \deg_H(v)\} \ge (q - \deg_H(v))/3$, while $M_v(H)/\Delta$ measures the gain available from repetitions in $N_H(v)$. At degree $\Delta$, $a_v(H)$ ranges from $2$ for a clique neighborhood to $(\Delta + 3)/2$ for an independent one.

Each coloring $\sigma \in \Omega_{H-v}$ has $|A_v(\sigma)|$ extensions to $H$, so it carries probability $\frac{1}{|\Omega_{H-v}|}$ under the uniform law on $\Omega_{H-v}$ and $\frac{|A_v(\sigma)|}{|\Omega_H|}$ if we draw uniformly from $\Omega_H$ and forget the color at $v$. In particular,
\[
  \E_H\!\left[\frac{1}{|A_v|}\right]
  = \frac{|\Omega_{H-v}|}{|\Omega_H|}
  = \frac{1}{\E_{H-v}[|A_v|]}.
\]
Thus a lower bound on mean availability after deletion yields an upper bound on mean inverse availability in $H$.

\begin{theorem}\label{thm:avail}
Let $H$ be an induced subgraph of $G$ with lists as above, and let $v \in V(H)$. There is an absolute constant $C>0$ such that under the uniform distribution on $\Omega_{H-v}$,
\[
  \PP_{H-v}\bigl(|A_v| \le t a_v(H)\bigr) \le C\sqrt{t}
  \qquad (0 < t < 1).
\]
In particular, $\E_{H-v}[|A_v|] \ge c a_v(H)$ for an absolute constant $c>0$.
\end{theorem}

When we compare the two dynamics, we weight each coloring by the square of a Fourier coefficient of the test function. Even if few colorings have low availability, they could carry most of this weight. For test functions invariant under switching isolated active vertices, \cref{cor:weighted-avail} shows that the single-site Dirichlet form controls the total error in the weighted inverse availability estimates.

\subsection{The local recurrence}\label{sec:avail-recursion}

Fix $v \in V(H)$ and let $\nu$ be a probability distribution on $\Omega_{H-v}$. We will take $\nu$ uniform for \cref{thm:avail} and proportional to the square of a function for \cref{cor:weighted-avail}. As the recurrence moves from edge to edge, the distribution stays fixed but the vertex around which we recolor changes. For each $u \in V(G)$, put
\[
  \eta_u := \sum_{\sigma \in \Omega_{H-v}} \sum_{\tau \sim_u^{(2)} \sigma} |\nu(\sigma) - \nu(\tau)|,
\]
where $\tau \sim_u^{(2)} \sigma$ means that the two list colorings differ on at most two vertices, each within distance two of $u$ in $G$. Under the uniform law all $\eta_u$ vanish. More generally, if we give the ordered pairs in this sum weights in $[0,M]$, replacing $\nu(\sigma)$ by $\nu(\tau)$ in the weighted sum costs at most $M\eta_u$.

\paragraph{\bf Fresh neighbors.}
Pad each vertex of $G$ to degree $\Delta$ by attaching uncolored leaves. Throughout this section, $N(\cdot)$ denotes neighborhoods in this enlarged graph and $\sigma(C)$ denotes the colors on $C \cap V(H-v)$. For a directed edge $xy$, define the \emph{fresh} neighbors of $y$ by
\[
  L_{xy} := N(y) \setminus N[x].
\]
On edges of $G$, we have the symmetry $|L_{xy}| = \Delta - 1 - |N(x) \cap N(y)| = |L_{yx}|$.

We use two elementary counts for $u \in V(H)$. First, at least $\Delta - |A_u|$ distinct ordinary colors occur in $N(u)$; keeping one occurrence of each leaves at most $|A_u|$ sites (including uncolored sites), so at most $2|A_u|$ positions in $N(u)$ are uncolored, carry $*$, or share a repeated color. Second, since $|\mc{L}_u| \ge \deg_H(u) + 1$, the number of colored neighbors of $u$ minus the number of distinct colors they use is at most $|A_u| - 1$.

\paragraph{\bf The score.}
We carry a set $C \subseteq N(x) \setminus \{y\}$ along with each directed edge $xy$ of $G$ with $y \in V(H-v)$. At the starting edge $vy$ we take $C = N(v) \setminus \{y\}$. Write $L := L_{xy}$. The number of ordinary colors missing from $C$ is
\[
  b := |[\Delta] \setminus \sigma(C)|.
\]

If we resample $y$ uniformly from $A_y$, the choices that repeat a color on $C$ or use the reserve color are
\[
  S := A_y \cap \bigl(\sigma(C) \cup \{*\}\bigr).
\]
The probability of such a choice is $r := |S|/|A_y|$. We are interested in the case when $b$ and $r$ are both small. Almost every ordinary color then occurs on $C$, yet only a small fraction of $A_y$ lies in $S$. A fresh neighbor $z \in L$ can switch to a different ordinary color appearing on $C$ without creating a repetition in $N(y)$ only by choosing from $S$.

At scale $s$ we use a gradual cutoff in $b$ so that a single recoloring changes the cutoff by very little. Put $\delta := 2^{-12}$ and $\chi(t) := \min\{1, (2-t)_+\}$. For $0 < s \le \delta$, set
\[
  \psi := \ind_{\{2 \le |A_y| \le s^2|L|,\ |S| \le s^3|L|,\ r \le \delta\}}
  \,\chi\!\left(\frac{b}{256 s|L|}\right),
  \qquad
  \Phi_s(x, y, C) := \psi(\delta - r),
\]
taking $\psi = \Phi_s = 0$ if $L = \varnothing$. The cutoff equals $1$ for $b \le 256 s|L|$ and $0$ for $b \ge 512 s|L|$, changing by at most $1/(256 s|L|) = O(s)$ under a single recoloring whenever $s^2|L| \ge 2$. The extra factor of $s$ in $|S| \le s^3|L|$ allows the next fresh neighborhood to shrink by a factor of order $s$, while the linear dependence on $r$ is needed in the two-step transition.

\paragraph{\bf Choosing the next edge and set.}
From $(x,y,C)$ we move to $yz$ for a fresh neighbor $z \in L$, going one step farther if $z$ has too few fresh neighbors. Stop if $L = \varnothing$. Otherwise, partition $L$ according to whether $|L_{yz}| \ge 8s|L|$. Keep the larger part (breaking ties deterministically) and draw $z$ uniformly from it.
\begin{itemize}
  \item If $|L_{yz}| \ge 8s|L|$, take $(x',y',C') := (y,z,N(y) \setminus \{z\})$.
  \item If $|L_{yz}| < 8s|L|$, draw $w$ uniformly from $L_{yz}$ and take $(x',y',C') := (z,w,N(y) \cap N(z))$.
\end{itemize}
In both cases $C' \subseteq N(x') \setminus \{y'\}$, since in the second case $w \notin N[y]$. Keeping only the common neighbors in the second case ensures that every color on $C'$ is absent from $A_y$. We will use this when we resample $w$.

Stop if a draw is impossible or $y' \notin V(H-v)$, and take the next score to be zero on stopping. The draws are independent of $\sigma$. We evaluate both scores on the same coloring.

\begin{lemma}\label{lem:avail-recursion}
There exist an absolute constant $C_0$ and a fixed nonnegative polynomial $p$ such that for every such triple $(x,y,C)$ and every $0 < s \le \delta$,
\[
  \E_\nu\bigl[\Phi_s(x,y,C)\bigr]
  \le \E\bigl[\Phi_{s/2}(x',y',C')\bigr] + C_0 s + p(q)\eta_y,
\]
where the expectation on the right is over both $\sigma \sim \nu$ and the choice of the next triple.
\end{lemma}

\begin{proof}
Fix a triple $(x,y,C)$ and a scale $0 < s \le \delta$. Write $L = L_{xy}$ and use primes for quantities at $(x',y',C')$ at scale $s/2$, taking $\psi' = r' = 0$ on stopping. To compare $\psi(\delta-r)$ with $\psi'(\delta-r')$, we first bound the expected fraction of $A_z$ outside $S$, weighted by $\psi$, for a typical fresh neighbor $z$. We then use this estimate in each of the two cases for the next edge.

Assume $|L| \ge 2/s^2$, since otherwise $\psi = 0$. All recolorings below change at most two sites within distance two of $y$. In backward counts we suppress additive $q^{O(1)}\eta_y$ errors: every ordered pair carries polynomially bounded weight and $1/s \le \sqrt{\Delta}$, so these errors keep the form $q^{O(1)}\eta_y$ even after Markov's inequality.

\paragraph{\bf Recoloring a fresh neighbor.}
Call $z \in L$ \emph{exceptional} unless it is colored and carries an ordinary color that occurs on $C$ and is unique in $N(y)$. At most $2|A_y| + b$ positions in $L$ are exceptional, which is $O(s|L|)$ whenever $\psi > 0$ (as $b < 512 s|L|$) and also after changing at most two sites (as $|A_y|$ and $b$ each change by at most $2$). Since each $z$ has probability at most $2/|L|$, we have $\E[\psi\ind_{\{z\text{ exceptional}\}}] = O(s)$. The same count bounds the expected weight of moves from $\{\psi > 0\}$ making $z$ exceptional whenever the incoming weight at each target is $O(1)$ for fixed graph choices: after reversing, we sum over the $O(s|L|)$ exceptional $z$ in the target, and any further draw given $z$ has total probability at most $1$.

For nonexceptional $z$, set $i := \sigma(z)$ and $t := |A_z \setminus S|$. We want to bound $t/|A_z|$, the probability that resampling $z$ misses $S$. The current color $i$ lies in $A_z \setminus S$ since $i \notin A_y$. Recoloring $z$ alone leaves $\sigma(C)$ unchanged because $z \notin C$. Every other color in $A_z \setminus S$ makes $z$ exceptional, since a different ordinary color appearing on $C$ and avoiding repetition in $N(y)$ would lie in $S$. Resampling $z$ therefore controls $(t - 1)/|A_z|$, but this vanishes when $t = 1$ even though $1/|A_z|$ can be large.

To cover $i$ as well, draw $w$ uniformly from $L_{yz}$ whenever this set is nonempty. In the one-step case this draw is used only in the proof. Call $w$ \emph{good} if it is colored and its color $j := \sigma(w)$ is ordinary, unique in $N(z)$, and outside $S$. Call all other choices (including uncolored sites) \emph{bad}.

\begin{claim}\label{claim:avail-count}
Counting only nonexceptional $z$, and omitting the second term whenever $L_{yz} = \varnothing$ or $w$ is uncolored, we have
\[
  \E\!\left[\psi\left(\frac{t - 1}{|A_z|} + \ind_{\{w\text{ good}\}}
    \left(\frac{|A_w|}{|A_z|} + \ind_{\{i\text{ unique in } N(w)\}}\right)\right)\right]
  \le O(s) + q^{O(1)}\eta_y.
\]
\end{claim}

\begin{proof}
The first term follows by resampling $z$ uniformly, since the resampling matrix has column sums $1$. For good $w$ with color $j = \sigma(w)$, recolor $z$ to $j$ and update $w$ in either of two ways:
\begin{itemize}
  \item if $i$ is unique in $N(w)$, give $w$ color $i$ with weight $1$;
  \item for each $k \in A_w \setminus \{j\}$, give $w$ color $k$ with weight $1/|A_z|$.
\end{itemize}
Both moves are proper since $w$ was the unique neighbor of $z$ carrying $j$. To see that both make $z$ exceptional, suppose first that $j \in \sigma(C)$. Since $j$ is ordinary and $j \notin S$, it already occurs in $N(y)$, and that occurrence persists because $w \notin N[y]$. If instead $j \notin \sigma(C)$, then neither $z$ nor $w$ lies in $C$, so $j$ remains absent from $C$.

For fixed $z, w$, the swap has at most one source per target. In the second family, the new color $j$ at $z$ reveals the old color of $w$ and thus the original set $A_z$. This leaves at most $|A_z|$ choices for $i$, each of weight $1/|A_z|$. The total incoming weight is at most $2$, while the outgoing weight is
\[
  \ind_{\{i\text{ unique in } N(w)\}} + \frac{|A_w| - 1}{|A_z|}
  \ge \frac12\left(\frac{|A_w|}{|A_z|} + \ind_{\{i\text{ unique in } N(w)\}}\right),
\]
since $|A_w| \ge 2$ whenever $i$ repeats in $N(w)$, and otherwise the swap gives $1$. Reversing the count yields \cref{claim:avail-count}.
\end{proof}

\paragraph{\bf Counting good choices.}
In the two-step case, we also track how often $w$ carries $*$ or a color from $N(y) \cap N(z)$. Put
\[
  I_w := \ind_{\{\sigma(w) \in \sigma(N(y) \cap N(z)) \cup \{*\}\}},
  \qquad
  c_w := \frac12\bigl(\ind_{\{w\text{ bad}\}} + I_w\bigr),
\]
with $I_w = 0$ if $w$ is uncolored. Whenever $I_w = 1$, $w$ is automatically bad, so $c_w$ charges $1$ when $I_w = 1$, $1/2$ for any other bad $w$, and $0$ for good $w$.

\begin{claim}\label{claim:avail-loss}
For every coloring and every nonexceptional $z$,
\[
  \sum_{w \in L_{yz}} c_w \le \min\bigl\{|L_{yz}| - (1-r)|A_y|,\, |S|\bigr\} + t \le r|L_{yz}| + t.
\]
\end{claim}

\begin{proof}
Let $h$ count the ordinary colors outside $S$ that occur in $N(z)$ and only in $L_{yz}$. Each saves at least one unit from the trivial charge $|L_{yz}|$. A single occurrence is good, and $k \ge 2$ occurrences have $I_w = 0$ and total charge $k/2 \le k - 1$. Thus $\sum_{w \in L_{yz}} c_w \le |L_{yz}| - h$, and it suffices to prove
\[
  h \ge \max\{|A_y|, |L_{yz}|\} - |S| - t.
\]

First, take the $(1-r)|A_y|$ ordinary colors in $A_y \setminus S$ and discard $\sigma(y)$ (if present) and any color in $A_z$. There are at most $t - 1$ of the latter (since $i \in A_z \setminus S$ and $i \notin A_y$). Every remaining color occurs in $N(z)$ and avoids $N[y]$, so $h \ge |A_y| - |S| - t$.

Second, retain one occurrence of each ordinary color in $N(z)$, preferring sites outside $L_{yz}$. This discards at most $|A_z|$ sites, so at least $|L_{yz}| - |A_z|$ colors occur only in $L_{yz}$. Of these, at most $|S \setminus A_z| = |S| - |A_z| + t$ belong to $S$. Hence $h \ge |L_{yz}| - |S| - t$.

Together these bounds on $h$ give the first inequality in \cref{claim:avail-loss}, since $|S| = r|A_y|$. For the second, use the first argument of the minimum when $|L_{yz}| \le |A_y|$ and the second otherwise.
\end{proof}

\paragraph{\bf Accounting for the current color.}
We can now upgrade $(t-1)/|A_z|$ to $t/|A_z|$ in \cref{claim:avail-count}. For $t \ge 2$, simply use $t \le 2(t-1)$. For $t = 1$ and $\psi > 0$, at most $|A_z| - 1 \le |S|$ distinct colors repeat in $N(z)$ by the second count in \cref{sec:avail-recursion}, so every non-repeating color among the $h$ colors counted in the proof of \cref{claim:avail-loss} gives a good $w$. Hence there are at least
\[
  h - (|A_z| - 1) \ge (1 - 2r)\max\{|A_y|, |L_{yz}|\} - 1 \ge \frac{\max\{|A_y|, |L_{yz}|\}}{3}
\]
good choices of $w$ (as $|A_y| \ge 2$ and $r \le \delta$). In particular, $L_{yz} \ne \varnothing$ and at least one-third of the choices contribute at least $1/|A_z|$ to \cref{claim:avail-count}, giving
\[
  \E\!\left[\psi \ind_{\{z\text{ nonexceptional}\}}\,\frac{t}{|A_z|}\right]
  \le O(s) + q^{O(1)}\eta_y.
\]

Let $E$ be the event that $\psi > 0$, $z$ is nonexceptional, and $t \le |A_z|/2$. Our bound on exceptional $z$ and Markov's inequality on the preceding bound give $\E[\psi\ind_{E^c}] = O(s)$ (suppressing $q^{O(1)}\eta_y$). On $E$, at least half of $A_z$ lies in $S$ and $t \ge 1$, so
\begin{equation}\label{eq:avail-gain}
  2 \le |A_z| \le 2|S| \le 2s^3|L|,
  \qquad
  |L_{yz}| \ge (1-r)|A_y| - t \ge \frac{|A_y|}{2} \ge |A_z|,
\end{equation}
where the second chain follows from \cref{claim:avail-loss}, $t \le |A_z|/2 \le |S| = r|A_y|$, and $r \le \delta$. Improving $s^2|L|$ to $2s^3|L|$ is what lets us halve the scale.

\paragraph{\bf One-step case ($|L_{yz}| \ge 8s|L|$).}
Here we move to $yz$ with $C' = N(y) \setminus \{z\}$. On $E$, \eqref{eq:avail-gain} gives
\[
  2 \le |A_z| \le \left(\frac{s}{2}\right)^2 |L_{yz}|,
  \qquad
  b' \le |A_y| + 1 \le 2s^2|L| \le 128 s |L_{yz}|.
\]
With probability $r'$, resampling $z$ uniformly gives it $*$ or a color already present on $C'$. Any target reached from $E$ has $|A_y| \le s^2|L| + 1$, leaving $O(s^2|L|)$ reverse choices for $z$ (each with probability at most $2/|L|$). Thus $\E[\ind_E r'] = O(s^2)$ and $\PP(E \cap \{r' > s/2\}) = O(s)$. On the rest of $E$, $|S'| \le (s/2)^3 |L_{yz}|$ and the new cutoff is $1$, so the new score is at least $\delta - s/2$. Since the old score is at most $\delta\psi$ and $\E[\psi\ind_{E^c}] = O(s)$, this proves \cref{lem:avail-recursion} in the one-step case.

\paragraph{\bf Two-step case ($|L_{yz}| < 8s|L|$).}
Here we step to $zw$ with $C' = N(y) \cap N(z)$. Let $J$ be the event that $w$ is colored, $|L_{zw}| \ge |L|/8$, and $2 \le |A_w| \le 4s^3|L|$. On $E \cap J$, the set $C'$ omits only $L_{yz}$ and $y$ from $N(z)$, so
\[
  b' \le |A_z| + |L_{yz}| + 1 \le 9s|L| \le 128s|L_{zw}|.
\]
Also, $|A_w| \le (s/2)^2|L_{zw}|$ and, whenever $r' \le \delta$, we have $|S'| \le 4\delta s^3|L| \le (s/2)^3|L_{zw}|$. Since $\delta - r' \le 0$ for $r' > \delta$,
\begin{equation}\label{eq:avail-two}
  \E\bigl[\psi'(\delta - r')\bigr]
  \ge \E\bigl[\psi \ind_E \ind_J (\delta - r')\bigr],
\end{equation}
taking the right-hand integrand to be $0$ on an impossible draw.

\emph{Good choices failing $J$.} We first check that $\E[\psi \ind_E \ind_{\{w\text{ good}\}} \ind_{J^c}] = O(s)$. By \cref{claim:avail-count}, we may discard good choices with $i$ unique in $N(w)$ or $|A_w| \ge 2|A_z|$ at cost $O(s)$. Otherwise $i$ repeats in $N(w)$, so $2 \le |A_w| < 2|A_z| \le 4s^3|L|$, leaving $|L_{zw}| < |L|/8$ as the only failure mode. Let $R \subseteq L$ be the retained part from which $z$ is drawn ($|R| \ge |L|/2$). Intersecting $N(y)$ and $N(w)$ inside $N(z)$ yields
\[
  |N(y) \cap N(w)| \ge \Delta - |L_{yz}| - |L_{zw}| - 2 \ge \Delta - \frac{|L|}{4}
\]
(using $|L| \ge 2/s^2$), so $w$ touches at least $|L|/4$ vertices of $R$. Since each vertex of $R$ sends fewer than $8s|L|$ edges outside $N[y]$, at most $(8s|L|^2)/(|L|/4) = 32 s|L|$ vertices $w$ can have $|L_{zw}| < |L|/8$. For fixed coloring and such $w$, at most $2|A_w| = O(|A_y|)$ choices of $z$ carry a repeated color in $N(w)$ (as $|A_w| < 2|A_z| \le |A_y|$ by \eqref{eq:avail-gain}). Since $|L_{yz}| \ge |A_y|/2$, each pair $(z, w)$ has probability at most $4/(|L|\,|A_y|)$, giving a total of $O(s)$.

\emph{Replacing $r'$ by $I_w$.} For fixed graph choices with $w$ colored, let $T_w$ resample $w$ uniformly. Then $T_w I_w = r'$ while $J$ and $A_y$ stay fixed (as $w \notin N[y]$). If $I_w = 1$, the old color of $w$ is either $*$ or an ordinary color already used in $N(y)$. The reserve color belongs to $\sigma(C) \cup \{*\}$ regardless of the color of $w$, and an ordinary color used in $N(y)$ lies outside $A_y$. Thus even if $w \in C$, resampling $w$ can only enlarge $S$. The indicator in $\psi$ cannot increase and $b$ changes by at most $1$, giving $I_w (T_w \psi) \le I_w \psi + 1/(256 s|L|) \le I_w \psi + O(s)$. Since $w$ is within distance two of $y$, reversing $T_w$ under $\nu$ costs at most $\eta_y$, and symmetry of $T_w$ under counting measure yields
\[
  \E[\psi \ind_J r'] \le \E[I_w \ind_J T_w \psi] + O(\eta_y)
  \le \E[\psi \ind_J I_w] + O(s) + O(\eta_y).
\]
Inserting $\ind_E$ on both sides costs $O(s)$ via $\E[\psi \ind_{E^c}] = O(s)$, replacing $r'$ by $I_w$ in \eqref{eq:avail-two} at cost $O(s)$.

\emph{Finishing the comparison.} For every $w$,
\[
  \ind_J (\delta - I_w) \ge \delta - c_w - \delta \ind_{\{w\text{ good}\}} \ind_{J^c},
\]
since $c_w = 1$ when $I_w = 1$ and $c_w = 1/2 \ge \delta$ for any other bad $w$. Conditional on the coloring and $z$ on $E$, \cref{claim:avail-loss} and \eqref{eq:avail-gain} give $\E_w[c_w] \le r + t/|L_{yz}| \le r + t/|A_z|$. Here $r$ carries coefficient $1$, so subtracting from $\delta$ recovers $\delta - r$. Substituting into \eqref{eq:avail-two} and suppressing local errors gives
\[
  \E\bigl[\psi'(\delta - r')\bigr]
  \ge \E\bigl[\psi \ind_E (\delta - r - t/|A_z|)\bigr] - O(s)
  \ge \E\bigl[\psi(\delta - r)\bigr] - O(s),
\]
using our upgraded bound on $\E[\psi \ind_{\{z\text{ nonexceptional}\}}\, t/|A_z|]$ and $\E[\psi \ind_{E^c}] = O(s)$. Restoring the $q^{O(1)}\eta_y$ error proves \cref{lem:avail-recursion}.
\end{proof}

\subsection{Iterating the recurrence and summing the errors}\label{sec:avail-errors}

We now iterate \cref{lem:avail-recursion} starting at the deleted vertex $v$. Keeping track of how often we visit each vertex will let us sum the errors when we apply the bound to different choices of $v$ in \cref{sec:avail-inverse}.

\begin{lemma}\label{lem:avail-nu-tail}
There is a symmetric nonnegative matrix $\kappa$ on $V(G)$, depending only on $G$ and $q$, such that for every $H$ and $v$ as in \cref{thm:avail} and every probability distribution $\nu$ on $\Omega_{H-v}$,
\[
  \PP_\nu(|A_v| \le t a_v(H)) \le O(\sqrt{t}) + q^{O(1)} \sum_{u \in V(G)} \kappa_{vu}\eta_u
  \qquad (0<t<1),
\]
where $\eta_u$ is defined in \cref{sec:avail-recursion}. The diagonal entries of $\kappa$ are at least $1$, and its row and column sums are at most $1+(1+2\lceil\log_2 q\rceil)\Delta$.
\end{lemma}

\begin{proof}
Fix a starting edge $vy$ with $y \in V(H-v)$ and a scale $0 < s \le \delta$. Start from $(v,y,N(v) \setminus \{y\})$ and use scale $2^{-j}s$ after $j$ moves. Conditional on the graph draws so far, the current triple is fixed and the coloring still has law $\nu$. We may therefore apply \cref{lem:avail-recursion} at that triple and then average over the draws. The expected scores telescope, with all terms taken to be zero after stopping.

Since $|L_{xy}| \le \Delta$ for every edge $xy$, the score vanishes once $4^{-j}s^2 \Delta < 2$. Thus $\lceil \log_2 q \rceil$ moves suffice. The terms $C_0 s/2^j$ sum to at most $2C_0 s$, and each error $p(q)\eta_u$ is weighted by the expected number of visits to an edge with head $u$. We bound these weights by counting walks.

\paragraph{\bf Weights of walks.}
Record the intermediate vertex $z$ whenever a recurrence step moves two edges. Each error then occurs at the end of a walk $(x_0, \ldots, x_k)$ in $G$ of length $k \le m_* := 1 + 2\lceil\log_2 q\rceil$ from $x_0 = v$, with every consecutive triple an induced path of length two. For $v, u \in V(G)$, define
\[
  \kappa_{vu} := \ind_{\{v = u\}} + \sum_{k=1}^{m_*}
  \sum_{v = x_0, \ldots, x_k = u} \prod_{j=1}^k \frac{1}{\max\{1, |L_{x_{j-1}x_j}|\}},
\]
summing over all such walks in $G$ without restricting $x_1,\ldots,x_k$ to $H-v$. Since $|L_{xy}| = |L_{yx}|$ on edges of $G$, reversal preserves each weight, so $\kappa$ is symmetric and depends only on $G$ and $q$. For fixed length $k$, there are at most $\Delta$ first steps and at most $|L_{xy}|$ continuations from each edge $xy$, so every row and column sum of $\kappa$ is at most $1 + m_* \Delta$.

For a walk ending at an error term, put $m_j := \max\{1, |L_{x_{j-1}x_j}|\}$. At each move the current edge and scale determine whether we advance one edge or two. Thus the walk determines both the sequence of draws and all the sets carried along the way. The first edge $vy$ is fixed, and given the walk up to $x_j$, the next vertex is drawn from at least half the fresh neighbors, giving probability at most $2/m_j$. The walk probability is therefore at most
\[
  \prod_{j=1}^{k-1} \frac{2}{m_j}
  \le 2^{k-1}\Delta \prod_{j=1}^k \frac{1}{m_j},
\]
where $\Delta$ accounts for the last edge. Since $2^{m_*}\Delta = q^{O(1)}$, summing over the walks gives
\begin{equation}\label{eq:avail-scale}
  \E_\nu\bigl[\Phi_s(v,y,N(v) \setminus \{y\})\bigr] \le 2C_0 s + q^{O(1)} \sum_{u \in V(G)} \kappa_{vu}\eta_u.
\end{equation}

\paragraph{\bf The lower tail at the deleted vertex.}
Take $t := s^2/8$ with $0 < s \le \delta/2$ (larger $t$ are covered by enlarging the constant). If $a_v(H) \le 2(q - \deg_H(v))$, then $|A_v| \ge a_v(H)/6 > t a_v(H)$ and the event is empty.

Otherwise, the missing degrees in $N_H(v)$ sum to $2M_v(H) > \Delta a_v(H)$. Let $Y \subseteq N_H(v)$ be the vertices missing at least $a_v(H)/2$ adjacencies in $N_H(v)$. Since vertices outside $Y$ contribute at most $\Delta a_v(H)/2$, we have $|Y| \ge a_v(H)/2$. Draw $y$ uniformly from $Y$, independently of $\sigma$. By symmetry, $|L_{vy}| = |L_{yv}| \ge a_v(H)/2$.

For this starting edge $vy$, write $C := N(v) \setminus \{y\}$. Because $v$ is deleted, $|A_y| \ge 2$. Also, $(1-r)|A_y| \le b \le |A_v| + 1$. On $\mc{B} := \{|A_v| \le s^2 a_v(H)/8\}$, we therefore have $b \le 2|A_v| \le s^2|L_{vy}|/2$. If also $r \le s$, then $|A_y| \le 2b \le s^2|L_{vy}|$ and $|S| = r|A_y| \le s^3|L_{vy}|$, forcing $\psi = 1$ and $\Phi_s(v, y, C) \ge \delta/2$. Hence
\begin{equation}\label{eq:avail-start}
  \PP_\nu(\mc{B})
  \le \frac{2}{\delta}\,\E_{\nu,y}\bigl[\Phi_s(v,y,C)\bigr]
  + \frac{1}{s}\,\E_{\nu,y}\bigl[\ind_{\mc{B}}\,r\bigr].
\end{equation}
To bound the last term, resample $y$ uniformly: with probability $r$, its new color is $*$ or repeats in $N(v)$. Counting backwards, if $\mc{B}$ is nonempty then $s^2 a_v(H)/8 \ge 1$, so every target reached from $\mc{B}$ has $|A_v| \le s^2 a_v(H)/8 + 1 \le s^2 a_v(H)/4$ and hence at most $2|A_v| \le s^2 a_v(H)/2$ possible positions for $y$. For fixed $y$, the resampling matrix is symmetric with column sums $1$, and swapping $\nu(\sigma)$ for $\nu(\tau)$ costs at most $\eta_v$. Thus
\[
  \E_{\nu,y}\bigl[\ind_{\mc{B}}\,r\bigr]
  \le \frac{s^2 a_v(H)}{2|Y|} + \eta_v
  \le s^2 + \eta_v.
\]
For nonempty $\mc{B}$, $1/s \le \sqrt{a_v(H)/8} = O(\sqrt{q})$. Substituting this and \eqref{eq:avail-scale} into \eqref{eq:avail-start} proves \cref{lem:avail-nu-tail} (since $s = \sqrt{8t}$ and $\kappa_{vv} \ge 1$).
\end{proof}

\begin{proof}[Proof of \cref{thm:avail}]
For uniform $\nu$, every $\eta_u$ vanishes, so \cref{lem:avail-nu-tail} gives \cref{thm:avail}. Fix $t>0$ small enough that $C\sqrt{t}\le 1/2$. Then $\E_{H-v}[|A_v|]\ge t a_v(H)/2$.
\end{proof}

\subsection{Weighted inverse availability}\label{sec:avail-inverse}

Return to the tracked set $A$ of \cref{sec:reserve} for a fixed color pair $\alpha$. A proper $q$-coloring of $G$ is specified by $A$, the signs $\xi$ of the nontrivial components of $G[A]$, and a list coloring $\sigma$ of $H=G-A$. Given $A$, the signs and the list coloring are independent and uniform.

Let $g$ be a real-valued function on proper $q$-colorings. Suppose switching any isolated active vertex leaves $g$ unchanged. If $S$ selects such a vertex, the switch negates $\chi_S$, so $\hat g_\alpha(S)=0$. Thus the expansion from \cref{sec:tree-dynamics} reduces to
\[
  g(A,\xi,\sigma)=\sum_S \hat g_\alpha(S)\chi_S(\xi),
\]
where $S$ runs over all subsets of the nontrivial components of $G[A]$, including the empty set. We use the same sign convention for every $\sigma$. For fixed $A$ and $S$, we regard $\hat g_\alpha(S)$ as a function of the list coloring $\sigma$.

\begin{corollary}\label{cor:weighted-avail}
Fix a color pair $\alpha$ and let $g$ be invariant under switching isolated active vertices. There are nonnegative errors $d_v(A,S)$ such that for every tracked set $A$, every support $S$ and every independent set $Q$ of at most two vertices of $H=G-A$,
\begin{equation}\label{eq:avail}
  \E_H\!\left[\hat g_\alpha(S)^2 \prod_{v \in Q} \frac{1}{|A_v|}\right]
  \le C\left(\prod_{v \in Q} \frac{1}{a_v(H)}\right) \E_H[\hat g_\alpha(S)^2]
  + \sum_{v \in Q} d_v(A,S).
\end{equation}
These errors satisfy
\begin{equation}\label{eq:avail-energy}
  \E_\mu\!\left[\sum_S \sum_{v\notin A} d_v(A,S)\right]
  \le q^{O(1)}\mc{E}(g,g).
\end{equation}
All constants are absolute.
\end{corollary}

The error $d_v(A,S)$ is independent of the other vertex in $Q$. Thus if each vertex occurs in at most $m$ of the sets $Q$ used for a given $A,S$, the total error after summing over $S$ and averaging over $A$ is at most $m q^{O(1)}\mc{E}(g,g)$.

\begin{proof}
We first weight the lower-tail bound of \cref{lem:avail-nu-tail} by the square of a function on list colorings. Extending these colorings gives the inverse factors in \cref{cor:weighted-avail}~\eqref{eq:avail}. We then sum over the Fourier coefficients to obtain \cref{cor:weighted-avail}~\eqref{eq:avail-energy}.

\paragraph{\bf Weighting the lower tail.}
Let $H$ be any induced subgraph of $G$ with lists as in \cref{thm:avail} and let $v\in V(H)$. For nonzero $h\colon\Omega_{H-v}\to\mathbb{R}$ take $\nu(\sigma)=h(\sigma)^2/\sum_\tau h(\tau)^2$. With $\kappa$ from \cref{lem:avail-nu-tail}, write
\[
  B := \E_{H-v}\!\left[\sum_u\kappa_{vu}\sum_{\tau\sim_u^{(2)}\sigma}
    \bigl(h(\sigma)-h(\tau)\bigr)^2\right].
\]
Factoring $h(\sigma)^2-h(\tau)^2$ and applying Cauchy--Schwarz gives
\[
  \E_{H-v}[h^2]\sum_u\kappa_{vu}\eta_u
  \le B^{1/2}
     \left(\E_{H-v}\!\left[\sum_u\kappa_{vu}\sum_{\tau\sim_u^{(2)}\sigma}
       \bigl(h(\sigma)+h(\tau)\bigr)^2\right]\right)^{1/2}
  \le q^{O(1)}\bigl(B\,\E_{H-v}[h^2]\bigr)^{1/2}.
\]
The last bound uses symmetry of $\sim_u^{(2)}$, the row-sum bound on $\kappa$, and the fact that for fixed $u,\sigma$ there are at most $q^{O(1)}$ choices of $\tau\sim_u^{(2)}\sigma$.

Fix $t>0$ so that the $O(\sqrt t)$ term in \cref{lem:avail-nu-tail} is at most $1/4$. If $\PP_\nu(|A_v|>t a_v(H))\ge 1/2$, then $\E_{H-v}[|A_v|h^2]\ge (t a_v(H)/2)\E_{H-v}[h^2]$. Otherwise the error in \cref{lem:avail-nu-tail} is at least $1/4$, so the preceding bound gives $\E_{H-v}[h^2]\le q^{O(1)}B$. Since $a_v(H)=O(q)$, for every $h$ (including $h=0$) we have
\begin{equation}\label{eq:deleted}
  \E_{H-v}[|A_v|h^2]\ge c a_v(H)\,\E_{H-v}[h^2]-q^{O(1)}B.
\end{equation}

\paragraph{\bf Extending the colorings.}
Let $b$ be a real function on $\Omega_H$ and $Q$ an independent set of at most two vertices of $H$. The case $Q=\emptyset$ is immediate, so fix $v\in Q$. Give each site in $Q$ an independent uniform ordering of its list. Extend a coloring of $H-Q$ by giving each site in $Q$ its first available color. Since $Q$ is independent, each of the $\prod_{u\in Q}|A_u|$ extensions is equally likely.

Fix the orderings. Apply \eqref{eq:deleted} at $v$ in $H-(Q\setminus\{v\})$, taking $h$ on $\Omega_{H-Q}$ to be $b$ evaluated at the extension. This leaves $a_v(H)$ unchanged since $v$ has no neighbors in $Q$. Multiply by $|\Omega_{H-Q}|/|\Omega_H|$ and average over the orderings. The factor $|A_v|$ cancels one reciprocal, giving
\[
  c a_v(H)\,\E_H\!\left[b^2\prod_{u\in Q}|A_u|^{-1}\right]
  \le \E_H\!\left[b^2\prod_{u\in Q\setminus\{v\}}|A_u|^{-1}\right]
     + q^{O(1)}\mc{R}_{v,H}(b),
\]
where
\[
  \mc{R}_{v,H}(b):=\E_H\!\left[\sum_u\kappa_{vu}
     \sum_{\tau\sim_u\sigma}\bigl(b(\sigma)-b(\tau)\bigr)^2\right].
\]
Here we write $\tau\sim_u\sigma$ if the two colorings differ on at most four sites, all within distance three of $u$ in $G$. Indeed, suppose $\tau\sim_u^{(2)}\sigma$ on $H-Q$ and extend both colorings using the same orderings. A site in $Q$ can change only if adjacent to a changed site, so the extension adds at most two sites and increases the radius by at most one. For fixed orderings, restricting both extensions to $H-Q$ recovers the original pair, so each extended pair is counted at most once for each $u$.

For $H=G-A$ and $b=\hat g_\alpha(S)$, divide by $c a_v(H)$ and iterate at most twice to get \cref{cor:weighted-avail}~\eqref{eq:avail} with
\[
  d_v(A,S):=q^K\mc{R}_{v,H}(\hat g_\alpha(S))
\]
for a sufficiently large absolute constant $K$. Since $\kappa_{vv}\ge 1$, this error also bounds the expected sum of squared changes of $\hat g_\alpha(S)$ under all recolorings of $v$ alone.

\paragraph{\bf Returning to the full coloring space.}
The lists may allow a swap even when neither site can change alone. To compare with single-site updates we first sum over $S$. Two list colorings $\sigma,\tau$ of $G-A$ may give different sets of isolated active vertices, but the nontrivial components are the same. Applying Parseval's identity on their common cube of signs gives
\[
  \sum_S\bigl(\hat g_\alpha(S)(\sigma)-\hat g_\alpha(S)(\tau)\bigr)^2
  =\E_\xi\bigl[\bigl(g(A,\xi,\sigma)-g(A,\xi,\tau)\bigr)^2\bigr].
\]
The two full colorings differ at exactly the sites where $\sigma$ and $\tau$ differ. Summing over $v\notin A$ gives each center $u$ weight at most $\sum_v\kappa_{vu}\le q^{O(1)}$. Now average over $A$ and allow the target coloring to have any tracked set. It follows that the left side of \cref{cor:weighted-avail}~\eqref{eq:avail-energy} is bounded by $q^{O(1)}$ times the left side of \eqref{eq:local-paths} below, where $\sim_u$ now relates proper $q$-colorings of $G$. It remains to prove
\begin{equation}\label{eq:local-paths}
  \E_{\eta\sim\mu}\!\left[\sum_u\sum_{\tau\sim_u\eta}
    \bigl(g(\eta)-g(\tau)\bigr)^2\right]
  \le q^{O(1)}\mc{E}(g,g).
\end{equation}

For $\tau\sim_u\eta$ let $W$ be the at most four sites where the colorings differ. Process $W$ in a fixed order. Before giving $x$ its target color $\tau(x)$, move each neighbor blocking that color to another available color. Such a color exists since $q\ge\Delta+2$, and properness of $\tau$ puts every blocker among the unprocessed sites of $W$. Fixing all choices gives a path of $O(1)$ steps.

Given a transition at $x\in W$, there are $O(q^3)$ choices for $u$ within distance three of $x$, then $q^{O(1)}$ choices for $W$ within distance three of $u$. The initial and final colors on $W$ recover $\eta,\tau$ since the transition fixes all other colors. Thus only $q^{O(1)}$ triples $(u,\eta,\tau)$ use this transition. Telescoping along each path and applying Cauchy--Schwarz proves \eqref{eq:local-paths}, since $\mu$ is uniform and each legal transition has rate at least $1/q$. This gives \cref{cor:weighted-avail}~\eqref{eq:avail-energy}.
\end{proof}

\section{Reduction to vertices of high availability}\label{sec:which}

Fix an integer $a \ge 4$ to be determined later. For each support $S$, list the trees it selects in increasing order of size as $T_1,\ldots,T_m$, breaking ties as in \cref{sec:tree-dynamics}. Give each $T_j$ an independent exponential lifetime $\tau_j$ of rate $6|T_j|-3$. Put $M_0 := 0$ and $M_j := \max_{1 \le i \le j}\tau_i$. Define the weight per vertex of $T_j$ by
\[
  \omega(T_j,S) := \frac{\E\!\left[M_j^a-M_{j-1}^a\right]}{a!\,|T_j|^3}.
\]
The increment is positive precisely when $T_j$ outlives all its predecessors. In that case $T_j$ is the smallest surviving tree during $[M_{j-1},M_j)$, and the power $a$ gives more weight to later times.

These weights serve two purposes. After an erasure, the first selected piece retains at least the old weight per vertex (\cref{prop:erase}). In \cref{sec:fluctuations}, the rates $6|T_j|-3$ let us compare boundary fluctuations across third colors.

For $0 < \eps < 1$, put $U := \{v : a_v > \eps\Delta\}$. Since a selected tree $T$ is a two-color component, $\partial_U T$ consists precisely of the edges from $T$ to vertices of $U$ colored outside the pair. Define
\[
  \bigl(Z(f),\, X(f),\, Y(f)\bigr)
  := \E_\mu\!\left[\sum_{\alpha,S,T} \omega(T,S)\,\hat f_\alpha(S)^2
    \left(|T|,\ |T \cap U|,\ \frac{|\partial_U T|}{\Delta}\right)\right].
\]

\begin{observation}\label{obs:Zvar}
For every real function $f$ on proper $q$-colorings,
\[
  \Var_\mu(f) \le 2q^2(6q^2)^a Z(f).
\]
\end{observation}

\begin{proof}
We begin by recalling \eqref{eq:small-trees}
    \begin{equation*} \frac12 \Var(f)  \leq \mb{E}\left[ \sum_\alpha \sum_{S : |T_1| < q(q-1)} \frac{\hat f_\alpha(S)^2}{|T_1|} \right]. \end{equation*}

For each support $S$ in this sum, $|T_1| \le q^2$ and $M_1=\tau_1$, so
\[
  |T_1|\,\omega(T_1,S)
  = \frac{\E[\tau_1^a]}{a!\,|T_1|^2}
  = \frac{1}{|T_1|^2(6|T_1|-3)^a}
  \ge \frac{1}{q^2(6q^2)^a}\,\frac{1}{|T_1|}.
\]
Plugging this into \eqref{eq:small-trees} and then comparing with the definition of $Z(f)$ proves \cref{obs:Zvar}.
\end{proof}

We now bound $Z$ in terms of $X$ and $Y$.

\begin{theorem}\label{thm:reduction}
For $\eps$ sufficiently small and $\Delta = q-2$ sufficiently large in terms of $\eps$, every real function $f$ on proper $q$-colorings satisfies
\[
  Z(f) \le C\left(X(f) + \frac{Y(f)}{\eps}\right) + q^{O_{a,\eps}(1)}\mc{E}(f,f),
\]
where $C$ is absolute.
\end{theorem}

Here $X$ counts vertices of high availability in selected trees and $Y$ counts edges leading to such vertices. To bound $Z-X$, we first compare Fourier masses before and after erasing a tracked vertex. Outside $U$ erasure can be expensive, so we exploit the nearly complete neighborhoods there to move one or two anchors to random positions within a class.

Throughout, a \emph{polynomial error} is an additive term $q^{O(1)}\mc{E}(f,f)$ whose exponent may depend on the fixed parameters.

\subsection{Fourier mass on tracked sets}\label{sec:averaging}

To decide which Fourier coefficients to retain when comparing $A$ and $A\setminus\{v\}$, we first bound the cost of switching a tree by single-site updates.

\begin{lemma}\label{lem:treecost}
For a two-color tree component $T$, let $i(T)$ count its \emph{internal} vertices, those of degree at least two in $T$, and let $\sigma^T$ denote the coloring obtained by switching $T$. There is an absolute constant $C>0$ such that for every real-valued function $f$ on proper $q$-colorings,
\[
  \E_\mu\!\left[\sum_{\alpha,S}\hat f_\alpha(S)^2
    \sum_{T\in S} q^{-C(1+i(T))}\right]
  = \frac14 \E_\mu\!\left[\sum_{\alpha,T} q^{-C(1+i(T))}
    \bigl(f(\sigma)-f(\sigma^T)\bigr)^2\right]
  \le \mc{E}(f,f).
\]
Here $\alpha$ ranges over all color pairs, $S$ over supports on the full sign cube, and $T$ over tree components, including singletons.
\end{lemma}

\begin{proof}
The equality follows by Parseval since switching $T$ negates precisely the characters selecting it. We prove the inequality using canonical paths and congestion.

Fix a canonical order on the vertices and on the colors. Let $R$ consist of the internal vertices of $T$ (the first vertex if $|T|\le 2$). To go from $\sigma$ to $\sigma^T$, process first the leaves $T \setminus R$, then the internal vertices $R$. At $v$, recolor each neighbor currently carrying $\sigma^T(v)$, in order, to the first available alternative, then give $v$ color $\sigma^T(v)$. Exterior neighbors cannot be colored $\sigma^T(v)$ as $\sigma^T(v) \in \alpha$, and previously processed vertices cannot block the target. Thus each edge triggers at most one extra move, giving length at most $2|T|\le 2|R|(\Delta+1)$.

Fix a transition at $u$; we bound the congestion. Since $R$ is connected and meets every edge of $T$, a walk from $u$ of length at most $2|R|$ can visit exactly $R\cup\{u\}$. Specifying this walk, whether $u\in R$, and $\alpha$ takes $q^{O(|R|)}$ choices. Since $T\setminus R$ is independent and processed first, only vertices of $R$ can leave $\alpha$. Thus $T$ consists of $R$ and its neighbors currently colored in $\alpha$, and one of two orientations recovers $\sigma$.

For each $k\ge 0$, apply \eqref{eq:congestion} with $J$ the set of all triples $(\sigma,\alpha,T)$ with $i(T)=k$. Since $|R|\le 1+k$, we may take $L,B\le q^{O(1+k)}$. Thus
\[
  \frac14 \E_\mu\!\left[\sum_{\alpha,T:\,i(T)=k}
    \bigl(f(\sigma)-f(\sigma^T)\bigr)^2\right]
  \le q^{O(1+k)}\mc{E}(f,f).
\]
Multiplying by $q^{-C(1+k)}$ and summing over $k\ge 0$ proves the claim for sufficiently large $C$.
\end{proof}

Fix a color pair $\alpha$. Call a support $S$ \emph{admissible} if every tree $T$ it selects satisfies $i(T)>a$. Let $\bar f$ be obtained from $f$ by averaging over the signs of all tree components $T$ with $i(T)\le a$. This preserves the Fourier coefficients of admissible supports and annihilates all others.

In particular, $\bar f$ is invariant under switching isolated active vertices, so \cref{cor:weighted-avail} applies. For a fixed tracked set $A$, the admissible supports depend only on $G[A]$.

Let $\ind_A$ indicate that the sampled coloring has tracked set $A$, and write $\PP_\mu(A)$ for the probability of this event. Let $d_v(A,S)$ be the errors from \cref{cor:weighted-avail} applied to $\bar f$, taking $d_v(A,S)=0$ for $v\in A$.

\begin{proposition}\label{prop:mass}
\leavevmode
\begin{enumerate}[label=\textup{(\roman*)}]
  \item\label{item:mass-energy} Up to a polynomial error in each coordinate,
  \[
    \bigl(Z(f),X(f),Y(f)\bigr)
    = \E_\mu\!\left[\,\sum_{\substack{\alpha,S,T\\ S\text{ admissible}}}
        \omega(T,S)\,\hat f_\alpha(S)^2
        \left(|T|,\ |T\cap U|,\ \frac{|\partial_U T|}{\Delta}\right)\right].
  \]
  The right side is bounded above by the left side in each coordinate.
  \item\label{item:mass-errors} For each color pair there are nonnegative quantities $D_v(A)$, specified in the proof, such that
  \begin{subequations}
  \begin{align}
    \PP_\mu(A)\sum_{S\text{ admissible}} d_v(A,S) &\le D_v(A),\label{eq:localparseval}\\
    \sum_{v,A}D_v(A) &\le q^{O_a(1)}\mc{E}(f,f).\label{eq:R4bound}
  \end{align}
  \end{subequations}
\end{enumerate}
\end{proposition}

\begin{proof}
The right side of \cref{prop:mass}~\ref{item:mass-energy} restricts the defining sums for $Z,X,Y$ to admissible supports. All summands are nonnegative and those of $X$ and $Y$ are bounded by the corresponding summands of $Z$. Thus for \ref{item:mass-energy} it suffices to bound the discarded part of $Z$.

Every inadmissible support selects a tree with $i(T)\le a$, so \cref{lem:treecost} bounds the expected sum of discarded squared coefficients by $q^{C(1+a)}\mc{E}(f,f)$. A single support may select arbitrarily many other trees. To control their total weight, we telescope to get
\[
  \sum_{j=1}^m |T_j|\,\omega(T_j,S)
  = \sum_{j=1}^m \frac{\E[M_j^a-M_{j-1}^a]}{a!\,|T_j|^2}
  \le \frac{\E[M_m^a]}{a!}
  \le \frac{(2C\log q)^a}{a!} + \sum_{j=1}^m
     \frac{\E[\tau_j^a\ind_{\{\tau_j>2C\log q\}}]}{a!}.
\]
The first term costs a polynomial error by \cref{lem:treecost}. For the remaining terms, Cauchy--Schwarz and $6|T_j|-3\ge 3|T_j|$ give
\[
  \frac{\E[\tau_j^a\ind_{\{\tau_j>2C\log q\}}]}{a!}
  \le \frac{\sqrt{(2a)!}}{a!\,(6|T_j|-3)^a} q^{-C(6|T_j|-3)}
  \le \left(\frac{2}{3|T_j|}\right)^a q^{-3C|T_j|}
  \le q^{-C(1+i(T_j))}.
\]
Thus \cref{lem:treecost} also pays for the entire tail. This proves \ref{item:mass-energy}.

By \cref{cor:weighted-avail}~\eqref{eq:avail-energy}, the total error for the retained coefficients is controlled by $\mc{E}(\bar f,\bar f)$. A recoloring can change which coefficients we retain even when $f$ itself is unchanged, so we first compare this form with $\mc{E}(f,f)$. For each vertex set $T$ inducing a tree with $i(T)\le a$, let $\Pi_T$ average over its sign when it is an entire active component and act as the identity otherwise. Switching preserves the active set, so these orthogonal projections commute and $\bar f=\prod_T\Pi_T f$.

Let $P_v$ average over the available colors at $v$ with the other colors fixed, so $\mc{E}(f, f) = \sum_v \|(I - P_v)f\|_2^2$. When $v \notin N[T]$, $P_v$ commutes with $\Pi_T$ and we may drop those factors by contraction. Applying the triangle inequality to the remaining factors gives
\begin{align*}
  \|(I - P_v)\bar f\|_2^2
  &\le 2\|(I - P_v)f\|_2^2
    + 2\left\|\left(I - \prod_{T :\, v \in N[T]} \Pi_T\right) f\right\|_2^2 \\
  &\le 2\|(I - P_v)f\|_2^2
    + 2\sum_{T :\, v \in N[T]} \|(I - \Pi_T)f\|_2^2,
\end{align*}
since the last sum counts every deleted coefficient at least once. Each $T$ occurs for at most $|N[T]|\le a(\Delta+1)^2$ choices of $v$. By \cref{lem:treecost}, $\sum_T\|(I-\Pi_T)f\|_2^2\le q^{C(1+a)}\mc{E}(f,f)$, so $\mc{E}(\bar f,\bar f)\le q^{O_a(1)}\mc{E}(f,f)$.

We also need to control changes of $\bar f$ when a move changes the tracked set. For each vertex $v$, put
\begin{equation}\label{eq:tracked-error}
  D_v(A) := \PP_\mu(A)\sum_{S\text{ admissible}} d_v(A,S)
   + \E_{\eta\sim\mu}\!\left[\ind_A(\eta)
       \sum_{\tau}\bigl(\bar f(\eta)-\bar f(\tau)\bigr)^2\right],
\end{equation}
where the sum is over proper $q$-colorings $\tau$ differing from $\eta$ on at most three sites, all in $N[v]$. The first term gives the first inequality in \cref{prop:mass}~\ref{item:mass-errors}. Summing over $A$ removes the indicator in the second term. By \cref{cor:weighted-avail}~\eqref{eq:avail-energy} for the first term and \eqref{eq:local-paths} for the second,
\[
  \sum_{v,A}D_v(A)\le q^{O(1)}\mc{E}(\bar f,\bar f)
  \le q^{O_a(1)}\mc{E}(f,f),
\]
which proves the second inequality in \cref{prop:mass}~\ref{item:mass-errors}.
\end{proof}

\subsection{Erasing a tracked vertex}\label{sec:erase}

Recoloring $v$ in a selected tree $T$ with a third color puts $v$ on the boundary of each piece of $T-v$. The pieces can now be switched independently.

Fix a color pair $\alpha$. For a fixed tracked set $A$ and admissible $S$, write $\ind_A\hat f_\alpha(S)$ for the coefficient extended by zero to colorings whose tracked set differs from $A$. By \cref{sec:reserve},
\[
  \|\ind_A\hat f_\alpha(S)\|_2^2
  = \PP_\mu(A)\,\E_{G-A}\bigl[\hat f_\alpha(S)^2\bigr].
\]
Since each selected tree $T$ is a component of $G[A]$, we have $|\partial_U T|=e(T,U\setminus A)$. Hence the weights in \cref{prop:mass}~\ref{item:mass-energy} are fixed given $\alpha,A,S,T$. Grouping by tracked set, each term is the product of these weights and the squared norm above.

To \emph{erase} $v\in A$, set $A'=A\setminus\{v\}$, draw a uniform available color at $v$ from its list on $G-A'$, and color newly isolated tracked vertices blue. The list sizes guarantee a choice. All untracked neighbors of $v$ are ordinary, and $*$ is allowed only if $v$ has no neighbor in $A'$, so the move is legal for every orientation $\xi$. The final isolated flips preserve $\bar f$.

Switching a nontrivial component $C$ before erasure switches exactly its nontrivial surviving pieces. Thus $\chi_{S'}$, viewed on the old cube, changes sign under this switch precisely when $S'$ selects an odd number of these pieces. Write $S'\to S$ when $S$ consists of all such $C$. Then $\chi_{S'}$ pulls back to $\chi_S$ up to sign, since their ratio is invariant under every switch.

\begin{proposition}\label{prop:erase}
There is an absolute constant $C > 0$ such that for a fixed erasure $A' = A \setminus \{v\}$, simultaneously for every admissible support $S$,
\[
  \|\ind_A\hat f_\alpha(S)\|_2^2
  \le \frac{C}{a_v}\sum_{\substack{S'\to S\\ S'\text{ admissible}}}
       \|\ind_{A'}\hat f_\alpha(S')\|_2^2 + \eps_A(S),
\]
with nonnegative errors satisfying $\sum_{S\text{ admissible}} \eps_A(S) \le q^{O(1)}\bigl(D_v(A) + D_v(A')\bigr)$. Here $D_v$ is defined in \eqref{eq:tracked-error} of \cref{sec:averaging}.
Moreover, if $S'\to S$ and $S$ selects a tree $T$ containing $v$, then $S'$ selects an odd number of pieces of $T-v$. The first such piece $T'$ satisfies $\omega(T',S')\ge\omega(T,S)$.
\end{proposition}

\begin{proof}
Fix a list coloring $\sigma$ of $G-A$ and an extension $\sigma'$ to $G-A'$. Evaluate $\hat f_\alpha(S)$ on the cube determined by $(A,\sigma)$ and $\hat f_\alpha(S')$ on the one determined by $(A',\sigma')$. Write $h(\xi)$ for the resulting value of $\bar f$ after erasure. By the parity rule, the terms of $\bar f$ with $S'\to S$ sum to $\hat h(S)\chi_S(\xi)$ on the source cube. Only the component of $v$ can lose its orientation, so each target $\xi'$ has at most two preimages. Squaring, summing over $\xi$ and applying Parseval's identity on the target cube gives
\[
  \sum_\xi \hat h(S)^2 \le 2 \sum_{\xi'} \sum_{\substack{S'\to S\\ S'\text{ admissible}}} \hat f_\alpha(S')^2.
\]
For admissible $S$, average the inequality
\[
  \hat f_\alpha(S)^2 \le 2\hat h(S)^2 + 2\bigl(\hat f_\alpha(S)-\hat h(S)\bigr)^2
\]
over the choice of color at $v$ and sum over $(\sigma,\xi)$ with weight $1/|\Omega|$. The left side gives $\|\ind_A\hat f_\alpha(S)\|_2^2$.

For the second term, let $\eta$ be the source coloring and $\tau$ the coloring obtained by recoloring $v$ alone. The final isolated flips preserve $\bar f$, so $h(\xi)=\bar f(\tau)$. Since $\bar f$ retains the admissible coefficients of $f$, Parseval's identity on the source cube gives, for fixed $\sigma,\sigma'$,
\[
  \sum_{S\text{ admissible}}\bigl(\hat f_\alpha(S)-\hat h(S)\bigr)^2
  \le \E_\xi\!\left[\bigl(\bar f(\eta)-\bar f(\tau)\bigr)^2\right].
\]
For each $\eta$, the average over the available colors at $v$ is bounded by the sum over $\tau$ in the second term of \eqref{eq:tracked-error}. Summing over source colorings with tracked set $A$ therefore gives a total error of at most $2D_v(A)$.

For the first term, each $\sigma'$ has at most one compatible source $\sigma$ (its restriction to $G - A$), and $\sigma'(v)$ is drawn with probability $1/|A_v(\sigma')|$. Thus the first terms contribute at most
\[
  4\,\PP_\mu(A')\sum_{\substack{S'\to S\\ S'\text{ admissible}}}
    \E_{G-A'}\!\left[\frac{\hat f_\alpha(S')^2}{|A_v|}\right].
\]
Applying \cref{cor:weighted-avail}~\eqref{eq:avail} to $\bar f$ at each admissible $S'$ and using $a_v(G-A')\ge a_v$ gives the claimed main term. Each $S'$ maps to at most one admissible $S$, so the availability errors sum to at most $4\PP_\mu(A')\sum_{S'\text{ admissible}}d_v(A',S')\le 4D_v(A')$ by \eqref{eq:localparseval}.

By parity, $S'$ selects an odd number of pieces of $T-v$. The first, $T'$, is smaller than $T$, and every tree preceding $T'$ in $S'$ preceded $T$ in $S$. Whenever the predecessors are nested this way and $|T'|\le |T|$,
\begin{equation}\label{eq:weightorder}
  \omega(T,S)\le\omega(T',S')\le \frac{1}{|T'|^3(6|T'|-3)^a}\le 1.
\end{equation}
Indeed, $M_j^a-M_{j-1}^a=(\tau_j^a-M_{j-1}^a)_+$. Couple the lifetimes of $T$ and $T'$ by dividing the same mean-one exponential by their respective rates, and use the same lifetimes for common predecessors. The lifetime of $T'$ is at least that of $T$, the maximum over its predecessors can only decrease, and $|T'|^3\le |T|^3$. Dropping the predecessor maximum gives the upper bound.
\end{proof}

\subsection{Reducing a dense class to its anchors}\label{sec:dense}

Call $v$ \emph{strong} if $v\notin U$, or equivalently $a_v\le\eps\Delta$. A clique contains at most two tracked vertices, one of each color. We group strong vertices into nearly complete classes where at most two ``anchors'' suffice to account for all tracked strong vertices.

Assume $\eps$ is sufficiently small and $\Delta$ is sufficiently large, with implicit constants independent of $\eps$.

Repeatedly choose an unassigned vertex $v$ minimizing $a_v$, breaking ties by vertex order. Form a \emph{class} with \emph{center} $v$ consisting of $v$ and all unassigned $u$ with $|N[v]\cap N[u]|\ge 4\Delta/5$.

\begin{lemma}\label{lem:geometry}
Every class $L$ has size at most $2\Delta$. For every $v\in L$,
\[
  |L \oplus N[v]| \le C a_v
\]
for an absolute constant $C$.
\end{lemma}

\begin{proof}
Let $s$ be the center of $L$. Counting incidences with $N[s]$ gives $(|L|-1)4\Delta/5\le(\Delta+1)^2$, so $|L|\le 2\Delta$.

Counting each missing edge in $G[N(v)]$ twice gives
\[
  \sum_{u\sim v}\bigl(\Delta+1-|N[u]\cap N[v]|\bigr)
  =\deg_G(v)(\Delta-\deg_G(v))+2M_v(G)\le 2\Delta a_v.
\]
This also bounds the number of edges leaving $N[v]$. If $|N[u]\cap N[v]|\ge\Delta/2$, counting these edges and missing pairs in $N[u]$ gives $(\Delta/2)|N[u]\setminus N[v]|\le 2\Delta a_v+\Delta a_u$. By symmetry, $|N[u]\oplus N[v]|=O(a_u+a_v)$ whenever the overlap is at least $\Delta/2$.

Each $u\in L\setminus N[s]$ sends at least $4\Delta/5$ edges into $N[s]$, so $|L\setminus N[s]|=O(a_s)$. By the display, only $O(a_s)$ neighbors of $s$ fail the overlap condition. If a neighbor satisfying it was assigned to an earlier center $t$, then $N[s]$ and $N[t]$ overlap in at least $8\Delta/5-(\Delta+1)\ge\Delta/2$ vertices. Since $t$ did not claim $s$ and $a_t\le a_s$, we get $4\Delta/5>|N[s]\cap N[t]|\ge\Delta-O(a_s)$. In this case $\Delta=O(a_s)$, so in either case $|N[s]\setminus L|=O(a_s)$.

Thus $|L\oplus N[s]|=O(a_s)$. For $v\in L\setminus\{s\}$, the overlap with $N[s]$ gives $|N[s]\oplus N[v]|=O(a_s+a_v)$. Since $a_s\le a_v$, the result follows by the triangle inequality.
\end{proof}

Fix a color pair and a tracked set $A$. Call a class $L$ \emph{live} if it contains a tracked strong vertex. In each live class choose an \textit{anchor} $w_1 \in A \cap L$ minimizing $a_u$ and, if possible, a second anchor $w_2$ minimizing $a_u$ on $A\cap L\cap N(w_1)$. Break ties by vertex order. Only $w_1$ is necessarily strong. Call the remaining tracked vertices in $L$ \emph{extras}.

For every $w\in L$, \cref{lem:geometry} gives
\begin{equation}\label{eq:extra}
  P_w := \{u \in L \setminus N[w] : a_u \ge a_w\},\qquad
  |P_w| \le C a_w,\qquad
  \sum_{u \in P_w} \frac{1}{a_u} \le C.
\end{equation}
Assign each extra $v$ to $w_1$ if $v \notin N(w_1)$, and to $w_2$ otherwise. In the latter case $v \notin N(w_2)$ by bipartiteness of $G[A]$. Either way, the minimizing choice gives $a_w\le a_v$, so $v\in P_w$ and strong extras are assigned to strong anchors. The strong anchors depend only on the tracked strong vertices in $L$ and survive erasure of any extra.

Let $\omega_v$ be the maximum of $\omega(T,S)$ over selected trees meeting $N[v]$, or zero if none. To include the cost of erasing extras, give each live $L$ the weight
\[
  r_L(\omega) := \sum_{w\text{ strong anchor in }L}
    \left(\omega_w + \sum_{v \in P_w \setminus U} \frac{\omega_v}{a_v}\right)
  \le C \max_v \omega_v.
\]

\begin{lemma}\label{lem:anchors}
The contribution of strong vertices to $Z(f)$ satisfies
\[
  Z(f) - X(f) \le C\,\E_\mu\!\left[\,\sum_{\substack{\alpha,S\\ S\text{ admissible}}}
    \hat f_\alpha(S)^2 \sum_{L\text{ live}} r_L(\omega)\right]
    + q^{O_a(1)} \mc{E}(f, f).
\]
\end{lemma}

\begin{proof}
Since $|T|-|T\cap U|=|T\setminus U|$, \cref{prop:mass}~\ref{item:mass-energy} gives, up to a polynomial error,
\[
  \begin{aligned}
    Z(f)-X(f)
    &= \E_\mu\!\left[\sum_{\substack{\alpha,S,T\\ S\text{ admissible}}}
       |T\setminus U|\,\omega(T,S)\hat f_\alpha(S)^2\right] \\
    &= \sum_{\alpha,A}\sum_{\substack{S\text{ admissible}\\ T\text{ selected by }S}}
       \sum_{v\in T\setminus U} \omega(T,S)\|\ind_A\hat f_\alpha(S)\|_2^2.
  \end{aligned}
\]
In the second line, $\|\ind_A\hat f_\alpha(S)\|_2^2$ is the contribution of colorings with tracked set $A$ to the expected squared coefficient, and the innermost sum counts each $v\in T\setminus U$ separately. Fix one such summand and let $L$ be the class of $v$. If $v$ is an anchor, then $\omega(T,S)\le\omega_v$, and $\omega_v$ occurs in $r_L(\omega)$.

Suppose instead that $v$ is an extra assigned to $w$ in $L$. Erase $v$ alone, put $A'=A\setminus\{v\}$, and write $\omega'$ for the weights at $(A',S')$. For each admissible $S'\to S$, the first selected piece of $T-v$ meets $N(v)$ and has weight at least $\omega(T,S)$ by \cref{prop:erase}. Thus $\omega'_v\ge\omega(T,S)$, and the erasure bound (\cref{prop:erase}) gives
\[
  \omega(T,S)\|\ind_A\hat f_\alpha(S)\|_2^2
  \le C\sum_{\substack{S'\to S\\ S'\text{ admissible}}}
    \frac{\omega'_v}{a_v}\|\ind_{A'}\hat f_\alpha(S')\|_2^2
    + \omega(T,S)\eps_A(S).
\]
Since $w$ remains a strong anchor and $v\in P_w\setminus U$, the term $\omega'_v/a_v$ occurs in $r_L(\omega')$ even though $v$ is no longer tracked.

For fixed $\alpha$, the target $(A',S')$ and $v$ determine $A=A'\cup\{v\}$ and, by parity, $S$. Hence each such term is charged at most once. Since $\omega(T,S)\le 1$ and at most one selected tree contains $v$, summing the error bound in \cref{prop:erase} over $A$ and $v$ gives a polynomial error by \eqref{eq:R4bound}.
\end{proof}

\subsection{Reduction to unblocked classes}\label{sec:class-weights}

We first measure how much other classes obstruct the possible destinations for the anchors of a live class $M$. The candidate destinations are $C_M:=\{z\in M:a_z\le 100\min_{u\in M}a_u\}$. We must avoid strong anchors of other classes, but can erase strong extras. For $v$ in a live class $L$, put
\[
  p(v) := \begin{cases}
    1, & \text{if $v$ is a strong anchor of $L$},\\
    1/a_v, & \text{if $v$ is strong and $v \in L \setminus N[w]$ for a strong anchor $w$ of $L$},\\
    0, & \text{otherwise},
  \end{cases}
\]
and set $p(v)=0$ outside live classes. Since latent vertices can become tracked, $p$ includes untracked strong vertices missing a strong anchor $w$ even when $a_v<a_w$.

For distinct live classes $M,L$, the entry $\Lambda_{ML}$ of the obstruction matrix $\Lambda$ measures how much $L$ obstructs moving the anchors of $M$. Set
\[
  \Lambda_{ML} := \frac{16}{\Delta} \sum_{z \in C_M} \sum_{v \in N(z) \cap L} p(v),
  \qquad \Lambda_{LL} := 0.
\]
Call $M$ \emph{blocked} if its row sum $\sum_L \Lambda_{ML}$ is at least $2$, and \emph{unblocked} otherwise.

To ensure that unblocked classes carry at least half the weight, we pass weight from each class $M$ to the classes $L$ that obstruct its candidate destinations. The column sums control how much weight each class receives in the system
\begin{equation}\label{eq:class-system}
  \tilde{r}_L = r_L(\omega) + \sum_{M} \Lambda_{ML} \tilde{r}_M.
\end{equation}

\begin{lemma}\label{lem:unblocked}
Every column sum $\sum_M \Lambda_{ML}$ is $O(\eps)$, and \eqref{eq:class-system} has a unique solution with $r_L(\omega)\le \tilde{r}_L\le C$. Put
\[
  \Psi := \E_\mu\!\left[\,\sum_{\substack{\alpha,S\\ S\text{ admissible}}}
    \hat f_\alpha(S)^2 \sum_{L\text{ live}} \tilde{r}_L\right].
\]
Then unblocked classes contribute at least half of $\Psi$, and
\begin{equation}\label{eq:class-total}
  Z(f)-X(f) \le C\Psi + q^{O_a(1)}\mc{E}(f,f).
\end{equation}
\end{lemma}

\begin{proof}
Fix $L$. Its $\leq2$ strong anchors each have $O(\eps\Delta)$ exterior neighbors. By \cref{lem:geometry}, only $O(\eps\Delta)$ other sites of $L$ have $p(v)>0$, and each has $O(a_v)$ exterior neighbors counted with weight $1/a_v$. Multiplying by $16/\Delta$ gives the column bound. For $\eps$ small enough, all column sums are at most $1/2$. Thus \eqref{eq:class-system} is a contraction in $\ell_\infty$, and iterating from zero gives the unique solution with $r_L(\omega)\le \tilde{r}_L\le 2\max_M r_M(\omega)=O(1)$.

The bound \eqref{eq:class-total} follows from \cref{lem:anchors} and $r_L(\omega)\le\tilde{r}_L$. Summing \eqref{eq:class-system} over $L$ gives
\[
  2 \sum_{M\text{ blocked}} \tilde{r}_M
  \le \sum_{M,L} \tilde{r}_M \Lambda_{ML}
  = \sum_L \bigl(\tilde{r}_L - r_L(\omega)\bigr)
  \le \sum_L \tilde{r}_L.
\]
Thus unblocked classes carry at least half the weight. Multiply by $\hat f_\alpha(S)^2$, sum over color pairs and admissible supports, and take expectation under $\mu$.
\end{proof}

\subsection{Proof of the reduction theorem}\label{sec:reduction-proof}

\begin{proof}[Proof of \cref{thm:reduction}]
By \cref{lem:unblocked}, it remains to bound $\Psi$. We first describe how to move the anchors of a single unblocked class and bound the cost of each step. We then sum the comparison over all unblocked classes.

Fix an unblocked class $L$ with anchors $w_1,\ldots,w_j$, where $j\in\{1,2\}$. We need enough destinations, or \emph{slots}, in $L$ to pay for recovering the original anchors. We call $z \in C_L$ a slot if it is adjacent to every anchor of $L$ and satisfies
\begin{equation}\label{eq:slots}
  \sum_{v \in N(z) \setminus L} p(v) < 1.
\end{equation}
If $j=2$ we also require $z_1 z_2 \in E$ and
\begin{equation}\label{eq:shared-slots}
  \sum_{v\in (N(z_1)\cap N(z_2))\setminus L} \frac{1}{a_v}\le 1.
\end{equation}

\begin{claim}\label{claim:slots}
There are at least $c\Delta^j$ valid ordered tuples of slots in $L$ for an absolute $c>0$.
\end{claim}

\begin{proof}
Since $L$ is live, its center $s$ is strong. By \cref{lem:geometry}, $s$ has $\Delta-O(\eps\Delta)$ neighbors in $L$. Since $M_v(G)-M_s(G)\le\Delta|N[v]\setminus N[s]|$, we have $a_v\le a_s+|N[s]\setminus N[v]|$. Summing over $v\sim s$ counts each missing edge in $N(s)$ twice, so $\sum_{v\sim s}a_v\le\Delta a_s+2M_s(G)\le 3\Delta a_s$. Thus at most $3\Delta/100$ of these neighbors lie outside $C_L$. By construction each anchor excludes at most $\Delta/5+2$ of these neighbors. Summing the left side of \eqref{eq:slots} over $C_L$ gives $(\Delta/16)\sum_M \Lambda_{LM}<\Delta/8$, leaving $\Omega(\Delta)$ choices for $z_1$.

For $j=2$, $a_{z_1}\le 100\eps\Delta$, so $z_1$ misses only $O(\eps\Delta)$ sites in $L$ and has $O(\eps\Delta)$ exterior neighbors. Summing the left side of \eqref{eq:shared-slots} over $z_2\in L$ gives $\sum_{v\in N(z_1)\setminus L}|N(v)\cap L|/a_v=O(\eps\Delta)$ by \cref{lem:geometry}. Hence $\Omega(\Delta)$ choices remain for $z_2$.
\end{proof}

Draw $(z_1)$ or $(z_1,z_2)$ uniformly from the valid ordered tuples of slots. By \cref{claim:slots}, each tuple has probability $O(\Delta^{-j})$.

\paragraph{\bf The two stages of the move.}
Use a fixed vertex order for erasures. See \cref{fig:two-anchor-move} for $j=2$.
\begin{enumerate}[label=(\arabic*)]
  \item \emph{Clear the slots.} Erase all tracked exterior neighbors of the slots. By \eqref{eq:slots}, this does not erase a strong anchor.
  \item \emph{Move the anchors.} Erase the extras of $L$, then move $w_i$ to $z_i$ for $i=1,\ldots,j$ in order.
\end{enumerate}

Let $W_i$ be the set of latent neighbors of $z_i$ immediately before its activation. Start with $Q_i=\{w_i\}$. If $W_i\cap L\ne\varnothing$, add to $Q_i$ a vertex $x\in W_i\cap L$ minimizing $a_x$, breaking ties by vertex order. We omit the index $i$ when describing a single activation.

The \emph{activation} gives $z$ the color of $w$ and the new leaves $W\setminus Q$ the opposite color. With $A'=(A\setminus\{w\})\cup\{z\}\cup(W\setminus Q)$, draw independent uniform available colors for $Q$ in the target list coloring and color newly isolated tracked vertices blue. Immediately erase all new leaves in $L$, all strong new leaves in other originally live classes, and any new leaf adjacent to a still unoccupied slot.

Just before activation, $z$ is ordinary. Its only tracked neighbors are $w$ and possibly the other anchor or its slot, of color opposite to $w$. Since $x$ was latent if present, $Q$ is independent. Its vertices adjoin $z$ and thus take ordinary colors. At the end only the slots are tracked in $L$. With their remaining leaves they form a separate singleton, star, or double-star. All other originally live classes retain their strong anchors.

\begin{figure}[htbp]
  \centering
  \def\TwoAnchorInPaper{}%
%
\ifdefined\TwoAnchorInPaper\else
\documentclass[10pt]{article}
\usepackage[T1]{fontenc}
\usepackage{lmodern}
\usepackage[paperwidth=468pt,paperheight=211pt,margin=0pt,noheadfoot]{geometry}
\usepackage{tikz}
\usetikzlibrary{arrows.meta}
\pagestyle{empty}
\setlength{\parindent}{0pt}

\begin{document}
\fi
\definecolor{writing}{HTML}{1C3042}
\definecolor{quiet}{HTML}{40576B}
\definecolor{ruleline}{HTML}{BAC7D0}
\definecolor{region}{HTML}{F1F5F8}
\definecolor{boundary}{HTML}{93A8BA}
\definecolor{graph}{HTML}{ADBCC8}
\definecolor{ordinaryline}{HTML}{768C9B}
\definecolor{ordinaryfill}{HTML}{FFFFFF}
\definecolor{redsite}{HTML}{B13249}
\definecolor{bluesite}{HTML}{1665A5}
\definecolor{special}{HTML}{A65304}
\colorlet{oncolor}{white}
\makeatletter
\@ifundefinedcolor{previewPaper}{}{%
  \colorlet{writing}{previewText}
  \definecolor{quiet}{HTML}{C2CED9}
  \definecolor{ruleline}{HTML}{4F6171}
  \definecolor{region}{HTML}{293440}
  \definecolor{boundary}{HTML}{74889A}
  \definecolor{graph}{HTML}{677C8F}
  \definecolor{ordinaryline}{HTML}{91A3B0}
  \colorlet{ordinaryfill}{previewPaper}
  \definecolor{redsite}{HTML}{FF8791}
  \definecolor{bluesite}{HTML}{7EC3FF}
  \definecolor{special}{HTML}{FFBC68}
  \colorlet{oncolor}{previewPaper}
}
\makeatother

\begin{tikzpicture}[
    x=1pt,y=1pt,line cap=round,line join=round,
    every node/.style={inner sep=0pt,outer sep=0pt,text=writing},
    heading/.style={font=\sffamily\bfseries\fontsize{10.95}{13}\selectfont},
    note/.style={align=center,font=\fontsize{9.5}{12}\selectfont},
    key/.style={anchor=west,font=\sffamily\fontsize{9}{10}\selectfont},
    site/.style={minimum size=22pt,font=\fontsize{10.95}{12}\selectfont},
    ordinary/.style={site,circle,draw=ordinaryline,fill=ordinaryfill,
                     text=quiet,line width=.75pt},
    latent/.style={site,circle,draw=redsite,fill=ordinaryfill,text=redsite,
                   dash pattern=on 3pt off 1.9pt,line width=1.25pt},
    red/.style={site,circle,fill=redsite,text=oncolor},
    blue/.style={site,rounded corners=4pt,fill=bluesite,text=oncolor},
    edge/.style={draw=graph,line width=.8pt},
    tracked/.style={draw=writing,line width=1.95pt},
    transfer/.style={draw=special,line width=1.35pt,
                     -{Stealth[length=5pt,width=5.2pt]},shorten <=12.7pt,shorten >=12.7pt},
    pics/neighborhood/.style={code={
      \draw[rounded corners=7pt,draw=boundary,fill=region,line width=.65pt]
        (-99,22) rectangle (56,101);
      \node[text=quiet] at (45,90) {$L$};
      \coordinate (w1) at (-26,81);
      \coordinate (w2) at ( 26,81);
      \coordinate (z1) at (-26,42);
      \coordinate (z2) at ( 26,42);
      \coordinate (e)  at (-78,81);
      \coordinate (x)  at (-78,42);
      \coordinate (b)  at ( 79,42);
      \coordinate (u)  at (-75, 0);
      \coordinate (c)  at (  0, 0);
      \coordinate (v)  at ( 75, 0);
      \draw[edge] (w1)--(w2)--(z2)--(z1)--cycle
                  (w1)--(z2) (w2)--(z1)
                  (e)--(w1) (x)--(z1) (z2)--(b)
                  (u)--(z1)--(c)--(z2)--(v);
    }},
  ]
  \ifdefined\TwoAnchorInPaper
    \path[use as bounding box] (0,35) rectangle (467,210);
  \else
    \path[use as bounding box] (0,0) rectangle (467,210);
  \fi
  \foreach \pos/\state/\description in {
     70/red/Tracked red,167/blue/Tracked blue,267/latent/Latent red,358/ordinary/Ordinary}{
    \node[\state,minimum size=11pt,rounded corners=2pt] at (\pos,195) {};
    \node[key] at (\pos+10,195) {\description};
  }
  \draw[ruleline] (11,181)--(456,181) (11,36)--(456,36);

  \begin{scope}[shift={(116,55)}]
    \node[heading] at (0,113) {Before\quad $A\cap L=\{w_1,w_2,e\}$};
    \pic {neighborhood};
    \draw[tracked] (e)--(w1)--(w2);
    \draw[special,densely dashed,line width=1.25pt] (c)--(z2);
    \node[red] at (w1) {$w_1$};
    \node[blue] at (w2) {$w_2$};
    \node[ordinary] at (z1) {$z_1$};
    \node[ordinary] at (z2) {$z_2$};
    \node[blue] at (e) {$e$};
    \node[blue] at (b) {$b$};
    \foreach \p in {x,u,c,v} \node[latent] at (\p) {$\p$};
  \end{scope}

  \begin{scope}[shift={(351,55)}]
    \node[heading] at (0,113) {After\quad $A'\cap L=\{z_1,z_2\}$};
    \pic {neighborhood};
    \draw[tracked] (u)--(z1)--(z2)--(v);
    \draw[transfer] (w1)--(z1);
    \draw[transfer] (w2)--(z2);
    \node[ordinary] at (w1) {$w_1$};
    \node[ordinary] at (w2) {$w_2$};
    \node[red] at (z1) {$z_1$};
    \node[blue] at (z2) {$z_2$};
    \foreach \p in {b,e,x,c} \node[ordinary] at (\p) {$\p$};
    \node[blue] at (u) {$u$};
    \node[red] at (v) {$v$};
  \end{scope}

  \ifdefined\TwoAnchorInPaper\else
    \node[note] at (233.5,18)
      {Clear $b$, then erase $e$. At $z_1$, $W_1=\{x,u,c\}$ and $Q_1=\{w_1,x\}$, so $u$ and $c$ become blue leaves.\\
       \textcolor{special}{Erase $c$ since it also adjoins $z_2$.} Now $W_2=\{v\}$ and $Q_2=\{w_2\}$, so $v$ stays red and becomes tracked.};
  \fi
\end{tikzpicture}
\ifdefined\TwoAnchorInPaper\expandafter \fi%
  \caption[The two-anchor move]{The tracked sets $A$ and $A'$ before and after the full move.
    Only part of $L$ is shown. Clear~$b$, then erase the extra~$e$.
    At $z_1$ we have $W_1=\{x,u,c\}$ and $Q_1=\{w_1,x\}$, so $u$ and $c$ become blue leaves.
    The dashed edge $cz_2$ forces us to erase $c$ immediately.
    Thus $W_2=\{v\}$ and $Q_2=\{w_2\}$, so $v$ stays red and becomes tracked.}
  \label{fig:two-anchor-move}
\end{figure}
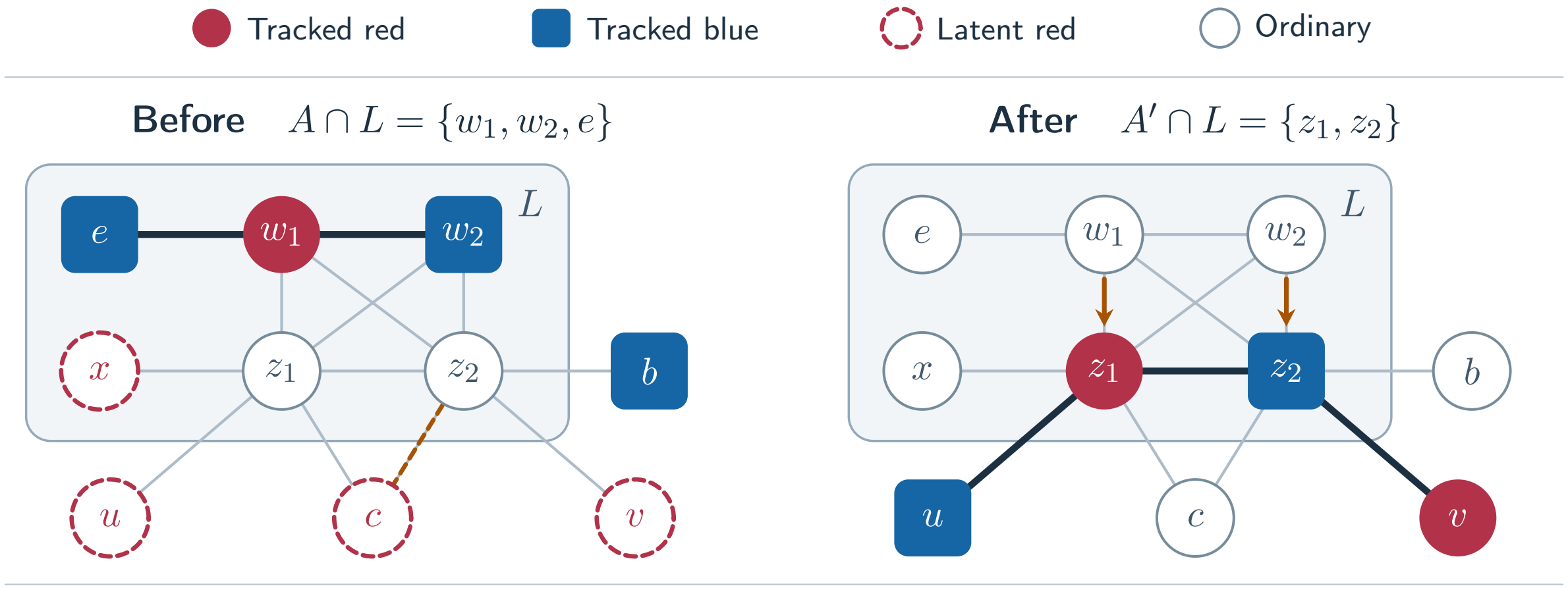

\paragraph{\bf The cost of a single step.}
An erasure has one branch. An activation branches over $W$, fixed by the list coloring. Trace parents by deleting the new leaves and identifying $z$ with $w$. Since $z$ takes the color of $w$ and its new leaves the opposite color, switching a nontrivial parent switches exactly its nontrivial children. If $w$ was isolated, it was blue, so the component of $z$ has fixed orientation. Thus the parity rule of \cref{sec:erase} again determines $S$ from $S'$.

\begin{claim}\label{claim:step}
For each erasure or activation from $A$ and every admissible support $S$, we have
\begin{equation}\label{eq:stepcomp}
  \|\ind_A\hat f_\alpha(S)\|_2^2
  \le \sum_{\text{branches}} (\text{step price})
       \sum_{\substack{S'\to S\\ S'\text{ admissible}}}
       \|\ind_{A'}\hat f_\alpha(S')\|_2^2 + \eps_A(S).
\end{equation}
Here $A'$ is the target tracked set on the indicated branch. For an absolute constant $K$, the step price is $K/a_v$ for erasing $v$, $K$ for an activation without $x$, and $K/a_w$ for an activation with $x$.

Fix the color pair and either the erased vertex $v$ or the vertices $w,z$ and the other anchor or slot, if present. The nonnegative errors satisfy
\begin{equation}\label{eq:step-errors}
  \sum_{\substack{A,S\\ S\text{ admissible}}}\eps_A(S)\le q^{O(1)}\sum_u\sum_B D_u(B),
\end{equation}
where $A$ ranges over the possible source sets and $B$ over all tracked sets. The sum over $u$ runs over $\{v\}$ for an erasure and $N[z]$ for an activation.
\end{claim}

\begin{proof}
For erasures apply \cref{prop:erase}, since $A'$ and $v$ determine $A$. Activations merge no old components. The other tracked neighbor of $z$, if present, adjoins $w$, and the new leaves were latent. Only the component of $w$ can lose its orientation, so the same Parseval argument applies on each branch with at most two preimages per target orientation.

Fix $W$ and a target list coloring $\sigma'$. Since $W$ carried $*$, only the old ordinary color of $z$ is unknown. Put $u=x$ if present and $u=w$ otherwise. Common neighbors of $u,z$ with ordinary target colors kept those colors by independence of $Q$. Thus the old color of $z$ is available at $u$ or used in $N[u]\setminus N[z]$. By \cref{lem:geometry} and $a_z\le 100a_u$,
\[
  |N[u]\setminus N[z]|\le |N[u]\setminus L|+|L\setminus N[z]|\le C a_u.
\]
Each compatible source reaches $\sigma'$ with probability $\prod_{v\in Q}|A_v(\sigma')|^{-1}$. Thus the incoming weight is at most
\[
 (|A_u|+C a_u)\prod_{v\in Q}|A_v|^{-1}
 =\begin{cases}
  1+C a_w/|A_w| & \text{without }x,\\
  (1+C a_x/|A_x|)/|A_w| & \text{with }x.
 \end{cases}
\]
Sum over all $\sigma'$ by nonnegativity. Applying \cref{cor:weighted-avail}~\eqref{eq:avail} at $w$ and, for the product, at $\{w,x\}$ gives the stated prices since $a_v(G-A')\ge a_v$.

\emph{Direct error.} By free isolated flips as needed, give $W\setminus Q$ the color opposite to $w$. In the resulting coloring, the active neighbors of $z$ other than $w$ and the other anchor or slot give $W$. Restoring $W$ to red recovers the source and $A$. Only $\{z\}\cup Q\subseteq N[z]$ changes in the activation before the final isolated flips. Since the draws at $Q$ have total weight one, Parseval's identity and the second term in $D_z(B)$ bound the sum over $A,S,W$ by $O(1)\sum_B D_z(B)$, with $B$ the tracked set after the initial flips.

\emph{Availability error.} Since $S'$ has at most one admissible parent $S$, the first inequality in \cref{prop:mass}~\ref{item:mass-errors} bounds the sum over $S$ on each branch by $q^{O(1)}\sum_{u\in Q}D_u(A')$. From $A'$ we recover $W\setminus Q$ as the tracked neighbors of $z$ excluding the other anchor or slot. Adding $x$ if present recovers $W$ and hence $A$. There are at most $\Delta+1$ choices including absence, and $Q\subseteq N[z]$, proving \cref{claim:step}~\eqref{eq:step-errors}.
\end{proof}

\paragraph{\bf Summing the comparison over classes.}
We will show that, for an absolute constant $C$,
\begin{equation}\label{eq:stop}
  \Psi
  \le C\left(\eps Z(f)+X(f)+\frac{Y(f)}{\eps}\right)
    + C\eps\Psi + q^{O_{a,\eps}(1)}\mc{E}(f,f).
\end{equation}
We count moves backwards from a fixed target. Specifying a neighbor of a selected tree will save a factor of $1/\Delta$.

By \cref{lem:unblocked}, it suffices to bound the contribution of unblocked classes to $\Psi$. Group this contribution by tracked set. For each unblocked $L$, choose slots uniformly and iterate \cref{claim:step}~\eqref{eq:stepcomp} on $\tilde{r}_L\|\ind_A\hat f_\alpha(S)\|_2^2$, retaining only admissible supports at each step. In each stage fix a target $(A',S')$. On each branch, parity determines all earlier supports from $S'$. If any is inadmissible, that branch contributes nothing to this target.

\paragraph{\bf How the weights change.}
Stage~(1) only deletes vertices. In Stage~(2) the slot component has at most two internal vertices, so $S'$ omits it by admissibility. Removing it leaves $G[A\setminus L]$. Thus each selected tree has an odd number of selected pieces. Intact components keep their selection, so every new selected tree has a deleted neighbor.

Let $T'$ be the first new selected tree in $S'$ and put $t=\omega(T',S')$, or $t=0$ if none exists. Then $\omega_v\le\omega'_v+t$ for all $v$. Indeed, every altered selected tree produces a smaller selected piece and hence follows $T'$. For any old tree $T$ following $T'$, all predecessors of $T'$ preceded $T$, so \eqref{eq:weightorder} gives $\omega(T,S)\le t$. All other selected trees survive intact with no new predecessors, hence with at least their old weights.

All strong anchors are preserved, except those of $L$ in Stage~(2). We claim
\begin{align}
  \tilde{r}_L &\le \tilde{r}'_L + Ct && \text{when clearing the slots},\label{eq:clear-weight}\\
  \tilde{r}_L &\le C\left(t + r_L(\omega') + \sum_{M \ne L} \Lambda_{ML} \tilde{r}'_M\right)
      && \text{when moving the anchors},\label{eq:move-weight}
\end{align}
where $r_L(\omega')$ uses the old strong anchors. Let $D$ be the maximum of $(\tilde{r}_M-\tilde{r}'_M)_+$ over preserved classes, or zero if none. The entries of $\Lambda$ between preserved classes are unchanged and $r_M(\omega)-r_M(\omega')\le Ct$. Subtracting the systems \eqref{eq:class-system} and using the column bound in \cref{lem:unblocked} gives $D\le Ct+O(\eps)D$ in Stage~(1), proving \eqref{eq:clear-weight}. Stage~(2) adds at most $O(\eps)\tilde{r}_L$ since newly live classes only increase $\tilde{r}'_M$. Substituting $\tilde{r}_M\le \tilde{r}'_M+D$ into \eqref{eq:class-system} for $L$ and absorbing $O(\eps^2)\tilde{r}_L$ gives \eqref{eq:move-weight}.

\paragraph{\bf Stage~(1). Clearing the slots.}
Each tuple has probability $O(\Delta^{-j})$ by \cref{claim:slots}. For fixed slots let $F$ be the union of the erased sets over compatible sources. The set of erased vertices determines the source tracked set and the order of erasures. Summing over all subsets of $F$ bounds the total price by
\begin{equation}\label{eq:subset-price}
  \prod_{v \in F} \left(1 + \frac{K}{a_v}\right)
  \le \exp\!\left(K \sum_{v \in F} \frac{1}{a_v}\right).
\end{equation}
Each slot has $O(\eps\Delta)$ exterior neighbors in $U$, contributing at most $1/(\eps\Delta)$ each. Every strong $v\in F$ was an extra, so $p(v)=1/a_v$. The strong anchors are fixed by $A'$, so \eqref{eq:slots} bounds the sum over all such $v$ at once. Thus the exponent is $O(1)$.

For $t$ in \eqref{eq:clear-weight}, fix an edge $uv$ from $u\in T'$ to an erased $v$. One slot is among the $O(a_v)$ exterior neighbors of $v$, fixing $L$. By \cref{lem:geometry}, each remaining slot has at most $2\Delta$ choices. Including the tuple probability and price of erasing $v$ gives
\[
  O(a_v)\,O(\Delta^{j-1})\,O(\Delta^{-j})\,\frac{K}{a_v}=O(1/\Delta).
\]
Apply \eqref{eq:subset-price} to the other erasures. Since $v\notin A'$, edges with $v\in U$ give $O(|\partial_U T'|/\Delta)$. For strong $v$, each $u\in U$ has at most $\Delta$ neighbors. Each strong $u$ has $O(\eps\Delta)$ exterior neighbors and $O(\eps\Delta)$ candidates in its class by \eqref{eq:extra}, all in the sets $P_w$ of its visible strong anchors. Thus the multiplier of $\omega(T',S')\|\ind_{A'}\hat f_\alpha(S')\|_2^2$ is at most
\begin{equation}\label{eq:dense-charge}
  C\left(\eps |T'| + |T' \cap U| + \frac{|\partial_U T'|}{\eps\Delta}\right).
\end{equation}
For $\tilde{r}'_L$, \eqref{eq:subset-price} leaves weight at most $C\Delta^{-j}\tilde{r}'_L\|\ind_{A'}\hat f_\alpha(S')\|_2^2$ per tuple. Since $A\cap L$, the live classes and $p$ are unchanged, the tuple remains valid. We drop the primes for Stage~(2).

\paragraph{\bf Stage~(2). Moving the anchors.}
Given $L$, the slots are $A'\cap L$ up to order. Stage~(1) cleared all their exterior tracked neighbors. Thus at any point in Stage~(2), removing the exterior tracked neighbors of the activated slots recovers the initial tracked set outside $L$ for this stage. This identifies the other originally live classes and their strong anchors.

By \cref{lem:geometry}, there are at most $|L|^j\le (2\Delta)^j$ choices of old anchors, canceling $\Delta^{-j}$. For fixed anchors apply \eqref{eq:subset-price} separately to each set of erasures, allowing overlaps between sets.
\begin{itemize}
  \item Erased extras of $L$ lie in the anchors' sets $P_w$, covered by \eqref{eq:extra}.
  \item If $x$ is present, it was latent and hence lies in $L\setminus N[w]$. The price $K/a_w$ pays for the $O(a_w)$ choices. The new leaves in $L$ lie in $P_x$ by independence of $W$ and minimality of $a_x$.
  \item An erased exterior leaf either touches both slots or was strong in another originally live class. In the latter case it missed a surviving strong anchor while latent, so $p(v)=1/a_v$. The two sums are bounded by \eqref{eq:shared-slots} and \eqref{eq:slots}, respectively.
\end{itemize}
For each slot $z_i$, the visible and erased leaves together with any $x$ recover $W_i$. A leaf touching both slots arose at the first, since no latent vertex adjoins a tracked slot. For example, in \cref{fig:two-anchor-move} we add the erased leaf $c$ and the chosen $x$ to $\{u\}$ to recover $W_1$, while $W_2=\{v\}$. Thus for fixed anchors the choices above determine the entire branch at total cost $O(1)$.

In \eqref{eq:move-weight}, specifying one old anchor $w$ leaves $O(\Delta^{j-1})$ choices by \cref{lem:geometry}, saving a factor $1/\Delta$. Specifying $v\in L\setminus N[w]$ with weight $O(1/a_v)$ gives the same saving since the lemma also bounds the number of choices for $w\in L\setminus N[v]$ by $O(a_v)$.

\emph{Tree contributions.} For $t$, fix a deleted neighbor $v\in L$ of $T'$. It is a moved anchor or an extra in some $P_w$. For an extra, take out its price $K/a_v$ before summing over the others, even if $v\in U$. Likewise, each term of $r_L(\omega')$ specifies an anchor or a site $v$ missed by one with weight $1/a_v$. In both cases $v$ fixes $L$ and lies outside $A'$ since the slots adjoin every anchor. The selected tree lies outside $L$, so summing $O(1/\Delta)$ per edge as in Stage~(1) gives \eqref{eq:dense-charge}.

\emph{Transferred weight.} Fix $M$ and expand $\Lambda_{ML}\tilde{r}'_M$. Each $v\in N(z)\cap L$ with $p(v)>0$ fixes $L$ and costs $O(1/\Delta)$ including $p(v)$, since the preceding count does not require $a_v\ge a_w$. By \cref{lem:geometry}, $|C_M|\le |M|\le 2\Delta$ and each $z\in C_M$ has $O(\eps\Delta)$ exterior neighbors. The prefactor $16/\Delta$ thus gives $O(\eps)\tilde{r}'_M$, contributing $O(\eps)\Psi$ in total.

\paragraph{\bf Local errors.}
Since $\tilde{r}_L=O(1)$, each error is weighted by at most a constant times the product of preceding step prices in its stage. Fix $L$ and the tracked set and support just before the error. There are $q^{O(1)}$ choices for the anchors, slots, any $x$ and the step index. The same recovery works up to this step, with \eqref{eq:subset-price} applied to each of the at most three completed or partial sets of erasures. Thus the total price is $q^{O(1)}$. For each $u$ on the right of \eqref{eq:step-errors}, $L$ meets $N[u]$, leaving at most $\Delta+1$ choices for $L$ and $q^{O(1)}$ choices for the step. Summing \cref{claim:step}~\eqref{eq:step-errors} over steps and color pairs now gives a polynomial error by the second inequality in \cref{prop:mass}~\ref{item:mass-errors}.

Summing \eqref{eq:dense-charge} against the target squared norms and tree weights gives at most $C(\eps Z+X+Y/\eps)$ by \cref{prop:mass}~\ref{item:mass-energy}. Together with the bounds on the transferred weight and the local errors, this gives \eqref{eq:stop}.

For sufficiently small $\eps$, absorb $C\eps\Psi$ into the left side. Substituting the resulting bound on $\Psi$ into \eqref{eq:class-total} and absorbing $O(\eps)Z$ proves \cref{thm:reduction}.
\end{proof}

\section{Bounding the energy near vertices of high availability}\label{sec:fluctuations}

To bound $X$ in \cref{thm:reduction}, erase $v\in T\cap U$ and charge its weight to a boundary edge.

\begin{proposition}\label{prop:Xbound}
For an absolute constant $C>0$,
\[
  X(f) \le \frac{C}{\eps}\,Y(f) + q^{O_a(1)} \mc{E}(f, f).
\]
\end{proposition}

\begin{proof}
Group \cref{prop:mass}~\ref{item:mass-energy} by tracked set and apply \cref{prop:erase} to $\|\ind_A\hat f_\alpha(S)\|_2^2$ for each $v\in T\cap U$ with weight $\omega(T,S)\le 1$. At most one selected tree contains $v$. For fixed $v$, either of $A$ and $A'=A\setminus\{v\}$ determines the other, so the second inequality in \cref{prop:mass}~\ref{item:mass-errors} gives a polynomial error.

For $S'\to S$, the first selected piece $T'$ of $T-v$ has $\omega(T',S')\ge\omega(T,S)$. Since $v\in U\setminus A'$ adjoins $T'$, it is incident to an edge of $\partial_U T'$. Given $A',S',T'$, restoring $v$ recovers $A$, its component $T$ and, by parity, $S$. Thus the prices $C/a_v$ sum to at most $C|\partial_U T'|/(\eps\Delta)$. Summing against $\omega(T',S')\|\ind_{A'}\hat f_\alpha(S')\|_2^2$ gives the bound by \cref{prop:mass}~\ref{item:mass-energy}.
\end{proof}

To absorb the resulting multiple of $Y/\eps$ into $Z$, we will choose $a$ large in terms of $\eps$.

\begin{theorem}\label{thm:Ybound}
For $\Delta=q-2$ sufficiently large in terms of $\eps$, every real function $f$ on proper $q$-colorings satisfies
\[
  Y(f) \le \frac{C}{a\eps} Z(f) + q^{O_{a,\eps}(1)} \mc{E}(f, f),
\]
where $C$ is absolute.
\end{theorem}

For a selected tree $T$ of a pair $\alpha$, the boundary $\partial_G T$ is the disjoint union of the sets $\partial_i T$ for $i\notin\alpha$. Recoloring a boundary vertex $v$ from $i$ to $j$, both outside $\alpha$, moves the edges between $v$ and $T$ from $\partial_i T$ to $\partial_j T$. We bound the fluctuations of $|\partial_i T|$ from above by comparing tree lifetimes and summing over the third color (\cref{sec:weights}), and from below by independent switches in $U$ (\cref{sec:disp}).

\subsection{An upper bound from random marks and tree lifetimes}\label{sec:weights}

Let $H,\mu_H$ be as in \cref{lem:threecolor}. For each two-color tree $T$ in $H$, recall $b_T$ from \cref{sec:graded} and put
\[
  \delta_T := b_T-3 = \frac{|T|-4-|\partial_H T|}{2},
  \qquad \theta_T := \frac{a-1}{6|T|-3},
  \qquad \phi_T(x) := \frac{e^{\theta_T x}-1}{\theta_T}-x.
\]
The three-color inequality with fixed marks gives the linear term $\delta_T$. Comparing the time until the first mark on each tree with its lifetime in \cref{sec:which} gives the nonnegative correction $\phi_T(\delta_T)$.

\begin{lemma}\label{lem:clock-boundary}
For every real function $f$ on the proper three-colorings of $H$,
\[
  \E_{\mu_H}\!\left[\sum_{\alpha,S,T}
    |T|\,\omega(T,S)\,\hat f_\alpha(S)^2 \bigl(\delta_T + \phi_T(\delta_T)\bigr)\right] \le 0.
\]
\end{lemma}

\begin{proof}
Fix any set of marks and let $T_S$ be the first unmarked tree selected by $S$, omitting supports with none. By \cref{lem:threecolor} and Cauchy--Schwarz over the three color pairs,
\[
  \E_{\mu_H}\!\left[\sum_{\alpha,S} \hat f_\alpha(S)^2\,\frac{b_{T_S}}{|T_S|^2}\right]
  \le \|L^H f\|^2
  \le 3\sum_\alpha \|L_\alpha^H f\|^2.
\]
Since $L_\alpha^H$ acts on $\chi_S$ with multiplier $1/|T_S|$, Parseval's identity gives
\[
  \E_{\mu_H}\!\left[\sum_{\alpha,S} \hat f_\alpha(S)^2\,\frac{\delta_{T_S}}{|T_S|^2}\right] \le 0.
\]

Give the vertices independent exponential clocks of rates $6-b_v=(9+\deg_H(v))/2$, independent of the coloring. Mark each vertex when its clock rings. Write $\rho_T=6|T|-3$ for the rate in \cref{sec:which}. The time until the first mark on $T$ is exponential with rate
\[
  \sum_{v\in T}(6-b_v)=6|T|-b_T=\rho_T-\delta_T.
\]
For a fixed coloring and support, these lifetimes are independent since the trees are disjoint. Write $\widetilde\omega(T,S)$ for the weight in \cref{sec:which} with the rate of every selected tree changed from $\rho_T$ to $\rho_T-\delta_T$.

Integrate the fixed-mark inequality against $d(p^a/a!)$ over time $p\ge 0$ and average over the clocks. By definition of the weight, the times when $T$ is the first unmarked tree in $S$ have expected measure $|T|^3\widetilde\omega(T,S)$. Thus averaging replaces $\delta_{T_S}/|T_S|^2$ by $\sum_T |T|\,\widetilde\omega(T,S)\,\delta_T$.

\paragraph{\bf Comparing lifetimes.}
It remains to show that for each coloring, pair $\alpha$ and support $S$,
\[
  \sum_T |T|\,\widetilde\omega(T,S)\,\delta_T
  \ge \sum_T |T|\,\omega(T,S)\bigl(\delta_T+\phi_T(\delta_T)\bigr).
\]
For $t<1$, compare the scaled rates $(1-t)\rho_T$ with the modified rates $\rho_T-\delta_T$. Couple the two lifetimes of each tree by dividing the same mean-one exponential by the respective rates, independently across trees. The scaled rates multiply all original lifetimes by $(1-t)^{-1}$, giving weights $(1-t)^{-a}\omega(T,S)$.

For $0<t<1$, passing from the scaled to the modified rates lengthens precisely the lifetimes of trees with $\delta_T>t\rho_T$. At time $p$, assign score $\rho_T/|T|^2$ if the first surviving tree $T$ belongs to this group and zero otherwise. A tree with positive score stays alive and can be displaced only by an earlier tree in the group, whose score is at least as large since $(6|T|-3)/|T|^2$ decreases with $|T|$. Integrating against $d(p^a/a!)$ and taking expectations gives
\[
  \sum_{\delta_T>t\rho_T} \rho_T |T|\,\widetilde\omega(T,S)
  \ge (1-t)^{-a}\sum_{\delta_T>t\rho_T} \rho_T |T|\,\omega(T,S).
\]
For $t<0$, passing from the modified to the scaled rates lengthens precisely the lifetimes with $\delta_T<t\rho_T$. Thus the inequality reverses when both sums run over this group.

Integrate the first inequality over $(0,1)$ and subtract the second integrated over $(-\infty,0)$. For each $T$ this gives the integral from $0$ to $\delta_T/\rho_T$, with negative orientation when $\delta_T<0$. The coefficient of $|T|\,\widetilde\omega(T,S)$ is therefore $\delta_T$. Since $0<1-\delta_T/\rho_T\le e^{-\delta_T/\rho_T}$ and $1-a<0$, the coefficient of $|T|\,\omega(T,S)$ satisfies
\[
  \rho_T\int_0^{\delta_T/\rho_T}(1-t)^{-a}\,dt
  = \frac{(1-\delta_T/\rho_T)^{1-a}-1}{\theta_T}
  \ge \frac{e^{\theta_T\delta_T}-1}{\theta_T}
  = \delta_T+\phi_T(\delta_T). \qedhere
\]
\end{proof}

To pass to $q$ colors, we sum \cref{lem:clock-boundary} over color triples. For $i\notin\alpha$, let $H$ be induced by the vertices colored in $\alpha\cup\{i\}$. Then $\partial_H T=\partial_i T$, so $\delta_T$ becomes $\delta_i(T):=(|T|-4-|\partial_i T|)/2$.

\begin{corollary}\label{lem:upper-fluct}
For $\Delta=q-2\ge 1$ and every real function $f$ on proper $q$-colorings,
\begin{equation}\label{eq:fluctuation}
  \E_\mu\!\left[\sum_{\alpha,S,T}
     |T|\,\omega(T,S)\,\hat f_\alpha(S)^2
     \frac{1}{\Delta}\sum_{i\notin\alpha}\phi_T\bigl(\delta_i(T)\bigr)\right]
  \le 2Z(f).
\end{equation}
\end{corollary}

\begin{proof}
For each color triple, condition on its vertex set and all exterior colors. The law on $H$ is uniform, so we can apply \cref{lem:clock-boundary}. Each pair $\alpha$ in the triple has the same sign cube as in $G$, so $\hat f_\alpha(S)^2$ is unchanged. Using the tie order of $G$ also keeps $\omega(T,S)$ fixed. Averaging and summing over triples counts each $(\alpha,i)$ once. Since $\sum_{i\notin\alpha}|\partial_i T|=|\partial_G T|=\sum_{v\in T}\deg_G(v)-2(|T|-1)$,
\[
  \sum_{i \notin \alpha} \delta_i(T)
  = \frac12 \sum_{v \in T} (q - \deg_G(v)) - 1 - 2\Delta
  \ge -2\Delta.
\]
After division by $\Delta$, the linear terms contribute at least $-2Z(f)$, giving \eqref{eq:fluctuation}.
\end{proof}

\subsection{A lower bound from independent color switches}\label{sec:disp}

A switch at $v\in U$ changes both counts by $|N(v)\cap T|$. The factor $a$ comes from $\phi_T''(0)=\theta_T=(a-1)/(6|T|-3)$.

\begin{proof}[Proof of \cref{thm:Ybound}]
Since $\phi_T\ge 0$, restricting the sum on the left of \eqref{eq:fluctuation} to admissible supports gives a lower bound. Fix $\alpha,A$, an admissible support $S$ and a selected tree $T$, so $|T|\ge a$. Write $\delta_i=\delta_i(T)$. Under the list-coloring law on $F=G-A$ from \cref{sec:reserve}, $\hat f_\alpha(S)$ is a function of the random list coloring. Put $d_T(v)=|N(v)\cap T|$ and $U_F=\{v\in U\setminus A:d_T(v)>0\}$. Since $T$ is a component of $G[A]$, we have $|\partial_U T|=\sum_{v\in U_F}d_T(v)$.

\paragraph{\bf Independent switches.}
For distinct ordinary colors $i,j$, let $W$ consist of the vertices of $U_F$ isolated in the subgraph induced by colors $i,j$. Switching any subset preserves properness and this subgraph, hence $W$. Given $W$ and the colors off $W$, the $2^{|W|}$ assignments are equiprobable. Write $\xi_v=+1$ for $j$ and $-1$ for $i$. Each $v\in W$ contributes $d_T(v)(1-\xi_v)/2$ to $|\partial_i T|$, so $\delta_i-\E_\xi[\delta_i]=\frac14\sum_{v\in W}d_T(v)\xi_v$.

Applying $\log x\le x-1$ to $x=\E_\xi[e^{\theta_T\delta_i}]$ cancels the mean term, giving
\begin{align*}
  \theta_T\,\E_\xi[\phi_T(\delta_i)]
  &= \E_\xi[e^{\theta_T \delta_i}] - 1 - \theta_T\E_\xi[\delta_i] \\
  &\ge \log \E_\xi\bigl[e^{\theta_T(\delta_i - \E_\xi[\delta_i])}\bigr]
  = \sum_{v \in W} \log\cosh\!\left(\frac{\theta_T d_T(v)}{4}\right)
  \ge e(T,W) \log\cosh\!\left(\frac{\theta_T}{4}\right),
\end{align*}
by convexity of $\log\cosh$ and $d_T(v)\ge 1$, since $\sum_{v\in W}d_T(v)=e(T,W)$. As $|T| \ge a \ge 4$, we have $a/(8|T|) \le \theta_T \le 1$ and $\log\cosh(\theta_T/4) \ge \log(1 + \theta_T^2/32) \ge \theta_T^2/64$. Thus $\E_\xi[\phi_T(\delta_i)] \ge c a\,e(T,W) / |T|$ for an absolute $c > 0$.

\paragraph{\bf Weighting by the squared Fourier coefficient.}
The switches may change $\hat f_\alpha(S)$. Since $|T|-4-|T|\Delta\le 2\delta_i\le |T|-4$ and $a/8\le\theta_T |T|\le a$, we have $\|\phi_T(\delta_i)\|_\infty\le C_a|T|\Delta$. Apply $x^2\ge y^2/2-(x-y)^2$ with $x=\hat f_\alpha(S)$ and $y=\E_\xi[\hat f_\alpha(S)]$. Multiply by $\phi_T(\delta_i)$ and average over the switches. Writing the squared mean as the second moment minus the variance and using the supremum bound on both variance terms gives
\[
  \E_\xi\bigl[\hat f_\alpha(S)^2 \phi_T(\delta_i)\bigr]
  \ge c\frac{a\,e(T,W)}{|T|}\E_\xi\bigl[\hat f_\alpha(S)^2\bigr]
    - C_a |T|\Delta \Var_\xi\bigl(\hat f_\alpha(S)\bigr).
\]
The Boolean Poincar\'e inequality bounds the variance by one-quarter of the sum of expected squared changes under single sign flips. A flip at $v$ changes only the color of $v$. Since $S$ is admissible, $\hat f_\alpha(S)$ is also the coefficient of $\chi_S$ in $\bar f$, so the choice of errors in the proof of \cref{cor:weighted-avail} bounds the contribution of this flip after averaging by $d_v(A,S)$.

\paragraph{\bf Counting available colors.}
Since $W$ is fixed under the switches, averaging $e(T,W)\E_\xi[\hat f_\alpha(S)^2]$ gives $\E_F[e(T,W)\hat f_\alpha(S)^2]$. Sum over ordered pairs $i\ne j$. Each $i$ appears first $\Delta-1$ times. For $v\in U_F$, adjacency to $T$ forbids $*$. Thus $v\in W$ for exactly $2(|A_v|-1)$ pairs, matching its current color with any other available color in either order. Dividing by $\Delta-1$ gives
\[
  \E_F\!\left[\hat f_\alpha(S)^2 \sum_i \phi_T(\delta_i)\right]
  \ge \frac{ca}{|T|\Delta} \sum_{v \in U_F} d_T(v)\,\E_F\bigl[(|A_v| - 1)\hat f_\alpha(S)^2\bigr]
    - |T| q^{O_a(1)} \sum_{v \in U_F} d_v(A,S).
\]
For $v\in U_F$, deleting a neighbor removes at most $\Delta$ missing edges, so $a_v(F)\ge a_v>\eps\Delta$. Set $t=\eps\Delta/(2C)\ge 2$ with $C$ from \cref{cor:weighted-avail}~\eqref{eq:avail}. Applying \cref{cor:weighted-avail}~\eqref{eq:avail} to the reciprocal in $|A_v|-1\ge 2t-1-t^2/|A_v|$ gives
\[
  \E_F\bigl[(|A_v|-1)\hat f_\alpha(S)^2\bigr]
  \ge t\,\E_F\bigl[\hat f_\alpha(S)^2\bigr]-q^{O(1)}d_v(A,S),
\]
since $2t-1-Ct^2/a_v(F)\ge 3t/2-1\ge t$. Substituting and using $d_T(v)\le |T|$ yields
\[
  \E_F\!\left[\hat f_\alpha(S)^2 \sum_i \phi_T(\delta_i)\right]
  \ge c\eps a\,\frac{|\partial_U T|}{|T|}\E_F[\hat f_\alpha(S)^2]
    - |T| q^{O_a(1)} \sum_{v \in U_F} d_v(A,S).
\]

\paragraph{\bf Summing over trees.}
Multiply by $|T|\omega(T,S)/\Delta$, sum over admissible supports and their selected trees, and average over $A$. For fixed $v\notin A$ and $S$, at most $\Delta$ disjoint trees meet $N(v)$. The bound $|T|^2\omega(T,S)/\Delta\le 1/\Delta$ from \eqref{eq:weightorder} cancels this multiplicity. Thus the error for this pair is at most
\[
  q^{O_a(1)}\,\E_\mu\!\left[\sum_{v \notin A} \sum_{S\text{ admissible}} d_v(A,S)\right]
  \le q^{O_a(1)} \sum_{v,A} D_v(A)
  \le q^{O_a(1)} \mc{E}(f, f)
\]
by \cref{prop:mass}~\ref{item:mass-errors}. Summing over color pairs, the main term is
\[
  ca\eps\,\E_\mu\!\left[\,\sum_{\substack{\alpha,S,T\\ S\text{ admissible}}}
    \omega(T,S)\,\hat f_\alpha(S)^2\,\frac{|\partial_U T|}{\Delta}\right],
\]
which is $ca\eps Y(f)$ up to a polynomial error by \cref{prop:mass}~\ref{item:mass-energy}. Comparing with \cref{lem:upper-fluct} gives
\[
  ca\eps Y(f)\le 2Z(f)+q^{O_{a,\eps}(1)}\mc{E}(f,f).
\]
Dividing by $ca\eps$ proves \cref{thm:Ybound}.
\end{proof}

\subsection{Proof of the main theorem}\label{sec:final}

\begin{proof}[Proof of \cref{thm:main}]
Take $q\ge 3$ and $\Delta=q-2$. Fix $\eps>0$ small enough for \cref{thm:reduction}. For $\Delta$ sufficiently large in terms of $\eps$, substituting \cref{prop:Xbound} and \cref{thm:Ybound} into \cref{thm:reduction} gives
\[
  Z(f) \le \frac{C'}{a\eps^2} Z(f) + q^{O_{a,\eps}(1)} \mc{E}(f, f).
\]
Fix an integer $a\ge 4$ with $C'/(a\eps^2)\le 1/2$. Absorbing the first term and applying \cref{obs:Zvar} yields $\Var_\mu(f)\le q^{O(1)}\mc{E}(f,f)$ with an absolute exponent. For the remaining bounded values of $q$, the same conclusion follows from the variance bound established in the proof of \cref{thm:quasipolynomial}.

Now return to the original degree bound $\Delta$ and suppose $\Delta+2\le q<3\Delta$.
The variance bound gives $\trel \le n q^{O(1)} \le C n\Delta^C$ since $\mc{E}(f, f) = n\langle f, (I - P)f\rangle_\mu$. Because $P$ is an average of orthogonal projections (hence positive semidefinite) and any point-mass density has $L^2(\mu)$ norm at most $q^{n/2}$, the total variation distance at time $t$ is at most $\frac12 q^{n/2} e^{-t/\trel}$. Absorbing $\log q$ into $(\Delta + 1)^C$ gives the bound on $\tmix(\eta)$.

For $q \geq 3\Delta$, both bounds follow from the standard Dobrushin coupling argument (see, e.g., \cite[Theorem 6]{hayes2006}).  
\end{proof}

\section{A lower bound from bipartite graphs}\label{sec:lower}

Put $s := q - \Delta$ and $N := \lceil 4q^3/s^2 \rceil$. We will produce a bipartite graph with $N$ vertices per side for which some single-color count on one side has variance at least $cN/s$; since its single-site energy is at most $N/q$, this gives the factor $q/s$ in \cref{thm:lower}. We may assume $q$ is sufficiently large and $s \le q/4$, as otherwise $q/s = O(1)$ and the empty bipartite graph already gives variance $(N/q)(1 - 1/q) \ge cN/s$.

\subsection{Counting graphs together with their colorings}

Choose uniformly a tuple of $\Delta$ ordered perfect matchings between the two $N$-vertex sides and a $q$-coloring proper for all of them (allowing repeated edges for now).  Thus a tuple of matchings is weighted proportionally to its number of colorings. Conditional on the matchings, the coloring is uniform. For left and right color-count vectors $a, b \in \{0,\ldots,N\}^q$, let $p(a, b)$ be the probability that a uniform perfect matching has no monochromatic edge. The joint law of $(a, b)$ is
\begin{equation}\label{eq:lowerweights}
  \pi(a, b) \propto \binom{N}{a_1, \ldots, a_q} \binom{N}{b_1, \ldots, b_q} p(a, b)^\Delta.
\end{equation}
Let $\bar a := a/N$ and $\bar b := b/N$ be the corresponding frequency vectors.

\begin{lemma}\label{lem:lowermatching}
Suppose $\max_i \{\bar a_i, \bar b_i\} \le \rho \le 1/8$. In a uniform perfect matching avoiding monochromatic edges, the probability that a specified left vertex of color $j$ has a neighbor of color $i \ne j$ is
\[
  m_{ji}(a, b) = \bar b_i(1 + \bar b_j + \bar a_i - \langle \bar a, \bar b \rangle) + O(\rho^3 + 1/N).
\]
\end{lemma}

\begin{proof}
If $b_i = 0$ the claim is immediate, so assume $b_i \ge 1$. Fix a left vertex $u$ of color $j$ and a right vertex $v$ of color $i \ne j$. Let $\theta_{uv}$ be the probability that $u$ is matched to $v$.

Given a valid matching containing $uv$, swap the partners of $u$ and a left vertex $u'$ (possibly $u$ itself). The swap is legal unless $u'$ has color $i$ or its partner has color $j$, leaving at least $N - a_i - b_j$ choices for $u'$. The new partner of $v$ identifies $u'$, so we can reverse the swap. Hence $\theta_{uv} \le (N - a_i - b_j)^{-1}$. After prescribing one or two disjoint allowed edges, the same bound holds with the remaining counts. Hall's condition holds throughout. Each nonempty color class on the left has at least $(1 - \rho)N - 2 > \rho N$ remaining neighbors on the right (since $N \ge 8$), and any two left vertices of different colors together see every remaining right vertex.

Now fix a right vertex $v'$ of color $\ell \notin \{i,j\}$, and let $J_v, J_{v'}$ be the colors of the left vertices matched to $v, v'$, respectively. Swapping the partners of $v$ and $v'$ whenever legal gives
\[
  \theta_{uv}\bigl(1 - \PP(J_{v'} = i \mid uv)\bigr)
  = \theta_{uv'}\bigl(1 - \PP(J_v = \ell \mid uv')\bigr).
\]
By the preceding bound with one prescribed edge, both conditional probabilities are at most $\rho N / (N - 2 - 2\rho N) \le 2\rho$ (since $N \ge 8$). Thus as $v$ ranges over the possible partners of $u$, the probabilities $\theta_{uv}$ agree up to a factor of $1 + O(\rho)$ and are equal within each color by symmetry. Normalizing gives $\theta_{uv} = N^{-1}(1 + O(\rho))$ (also with one prescribed edge), and summing over left vertices of color $i$ or $\ell$ gives conditional probabilities $\bar a_i + O(\rho^2 + 1/N)$ and $\bar a_\ell + O(\rho^2 + 1/N)$, respectively. Substituting into the balance identity gives
\[
  \frac{\theta_{uv'}}{\theta_{uv}} = 1 + \bar a_\ell - \bar a_i + O(\rho^2 + 1/N),
\]
which also holds for $\ell = i$. Summing over all $N - b_j$ possible partners $v'$ of $u$ yields $1 = N\theta_{uv}(1 - \bar b_j + \langle \bar a, \bar b \rangle - \bar a_i + O(\rho^2 + 1/N))$, using $\bar b_j \bar a_j, \bar b_j \bar a_i \le \rho^2$. Inverting and multiplying by $b_i = N \bar b_i$ proves the lemma.
\end{proof}

\subsection{Opposite transfers}

Set $M := N/q$, $h := \lfloor \sqrt{N/s} \rfloor$, and
\[
  D(a, b) := \sum_{i=1}^q \bigl((a_i - M)^2 + (b_i - M)^2\bigr),
  \qquad
  \mc{B} := \left\{D(a, b) \le \frac{Nq}{16s}\right\}.
\]
For $(a, b) \in \mc{B}$, let $I \subseteq [q]$ be the colors with both counts in $[3M/4, 5M/4]$, so $q - |I| \le 16D/M^2 \le s/4$. Draw an ordered pair of distinct colors $(i, j)$ uniformly from $I$, set $d := e_i - e_j$, and define the opposite perturbations
\[
  \pi_{ij} := \pi(a + hd, b - hd),\qquad
  \pi_{ji} := \pi(a - hd, b + hd).
\]
Swapping $i$ and $j$ reverses both transfers. In the logarithm of \eqref{eq:lowerweights}, the gain in proper matchings compensates on average for the multinomial loss.

\begin{lemma}\label{lem:lowertransfer}
There is an absolute constant $C > 0$ such that for every $(a, b) \in \mc{B}$,
\[
  \E_{i,j}\!\left[\log\frac{\pi_{ij}\pi_{ji}}{\pi(a, b)^2}\right] \ge -C.
\]
\end{lemma}

\begin{proof}
Since $h/M \le \frac12\sqrt{s/q} \le 1/4$, the four modified counts stay in $[M/2, 2M]$, and every count is at most $M + \sqrt{D} + h \le \rho N$ with $\rho := 3\sqrt{s}/q \le 1/8$ for large $q$.

Recoloring one left vertex from $j$ to $i$ and counting matchings valid before and after gives
\[
  \frac{p(a + d, b)}{p(a, b)} = \frac{1 - m_{ji}(a, b)}{1 - m_{ij}(a + d, b)}.
\]
By \cref{lem:lowermatching} and expanding the logarithm (shifting $\bar a$ by $1/N$ costs $O(1/N)$), this log-ratio is
\[
  (1 - \langle \bar a, \bar b \rangle)(\bar b_j - \bar b_i) + \bar b_j \bar a_j - \bar b_i \bar a_i + \frac12(\bar b_j^2 - \bar b_i^2) + O(\rho^3 + 1/N).
\]
Making the opposite unit transfer on the right cancels the mixed terms, leaving $\beta(\bar a, \bar b) + O(\rho^3 + 1/N)$, where
\[
  \beta(\bar a, \bar b) := (1 - \langle \bar a, \bar b \rangle)(\bar b_j - \bar b_i + \bar a_i - \bar a_j) + \frac12(\bar b_j^2 - \bar b_i^2 + \bar a_i^2 - \bar a_j^2).
\]
After $t$ units in direction $(d, -d)$, the four frequencies remain $O(1/q)$ while $\langle \bar a, \bar b \rangle$ starts at most $1/q + D/(2N^2) = O(1/q)$ and shifts by $O(t/(Nq))$, so $\beta$ increases by $4t/N + O(t/(Nq))$. Swapping $i, j$ negates the initial $\beta$; summing over $0 \le t < h$ in both directions yields
\begin{multline*}
  \Delta \log\frac{p(a + hd, b - hd)\,p(a - hd, b + hd)}{p(a, b)^2} \\
  = \frac{4\Delta h(h - 1)}{N}
    + O\!\left(\frac{\Delta h^2}{Nq} + \Delta h\rho^3 + \frac{\Delta h}{N}\right)
  = \frac{4\Delta h^2}{N} + O(1),
\end{multline*}
since $h^2 \le N/s$, $\Delta h\rho^3 = O(q^{-1/2})$, and $\Delta h/N = O(\sqrt{s/q})$.

For each affected count $k \in \{a_i, a_j, b_i, b_j\}$, expanding $\log(1 - (t - 1)/k) - \log(1 + t/k)$ to second order and summing from $1$ to $h$ gives (using $h^4/M^3 \le 1/4$)
\[
  \log\frac{(k!)^2}{(k + h)!(k - h)!}
  = -\frac{h^2}{k} + O\!\left(\frac{h^2}{k^2} + \frac{h^4}{k^3}\right)
  = -\frac{h^2}{k} + O(1).
\]
Moreover, expanding $1/k$ around $M$ to second order gives
\[
  \E_{i,j}\!\left[\frac{1}{a_i} + \frac{1}{a_j} + \frac{1}{b_i} + \frac{1}{b_j}\right]
  = \frac{4q}{N} + O\!\left(\frac{D}{qM^3}\right)
  = \frac{4q}{N} + O\!\left(\frac{s}{N}\right),
\]
since deviations on each side sum to $0$ and the sum of absolute deviations outside $I$ is at most $\sqrt{2(q - |I|)D} = O(D/M)$, so both the linear and quadratic errors summed over $I$ are $O(D/M^3)$. Combining matching and factorial terms leaves $4(\Delta - q)h^2/N + O(1)$, which is bounded below since $sh^2 \le N$.
\end{proof}

\subsection{Proof of the lower bound}\label{sec:lower-proof}

\begin{proof}[Proof of \cref{thm:lower}]
We first claim $\E_\pi[D] \ge cNq/s$. This is immediate if $\pi(\mc{B}) < 1/2$, so assume $\pi(\mc{B}) \ge 1/2$. For $(a, b) \in \mc{B}$, \cref{lem:lowertransfer} and Jensen's inequality give
\[
  c h\,\pi(a, b)
  \le h\,\E_{i,j}\bigl[\sqrt{\pi_{ij}\pi_{ji}}\bigr]
  \le \E_{i,j}\!\left[\frac{|a_i + h - M| + |a_i - h - M|}{2}\sqrt{\pi_{ij}\pi_{ji}}\right],
\]
since the two shifted counts are $2h$ apart. Sum over $\mc{B}$. Each ordered pair $(i, j)$ has probability at most $4/(q(q - 1))$, and for fixed $(i, j)$ both translations are injective on $\{(a, b) \in \mc{B} : i, j \in I\}$. By Cauchy--Schwarz (summing over $(a, b) \in \mc{B}$ with $i, j \in I$),
\[
  \sum |a_i + h - M|\sqrt{\pi_{ij}\pi_{ji}}
  \le \left(\sum (a_i + h - M)^2 \pi_{ij}\right)^{1/2}
      \left(\sum \pi_{ji}\right)^{1/2}
  \le \bigl(\E_\pi[(a_i - M)^2]\bigr)^{1/2},
\]
and the same bound holds for $|a_i - h - M|$ by swapping $\pi_{ij}$ and $\pi_{ji}$. Summing over all ordered pairs $(i, j)$ with weight $4/(q(q - 1))$ and applying Cauchy--Schwarz again gives
\[
  c h\,\pi(\mc{B})
  \le \frac{4}{q} \sum_{i=1}^q \bigl(\E_\pi[(a_i - M)^2]\bigr)^{1/2}
  \le 4\left(\frac{1}{q} \sum_{i=1}^q \E_\pi[(a_i - M)^2]\right)^{1/2}.
\]
Since $\pi(\mc{B}) \ge 1/2$ and $h^2 \ge N/(4s)$, squaring gives $\E_\pi[D] \ge c' Nq/s$.

For every fixed tuple of matchings, all side counts have mean $M$ by color symmetry, so some tuple has a color count $f$ on one side with $\Var_\mu(f) \ge c N/s$. Suppress repeated edges. The resulting simple bipartite graph has maximum degree at most $\Delta$. Pad with $n-2N$ isolated vertices, leaving the law on the original vertices unchanged. Only the $N$ sites on the chosen side contribute to $\mc{E}(f, f)$, and each indicator has conditional variance at most its conditional mean, so $\mc{E}(f, f) \le N/q$ and hence $\gap(P) \le Cs/(nq)$.

Finally, testing a nonconstant single-site function gives $\gap(P) \le 1/n \le 1/2$. Starting at a coloring maximizing $|g|$ for a mean-zero eigenfunction $g$ with eigenvalue $1 - \gap(P)$ yields total variation distance at least $(1 - \gap(P))^t / 2$ at time $t$, so $\tmix(1/4) \ge (\log 2)/(2\gap(P)) \ge cnq/s$.

For every sufficiently large $n$, set $q = \lfloor (n/2)^{1/3}\rfloor$ and $\Delta = q - 2$. Then $s = 2$ and $2N = 2q^3 \le n$, so the construction applies with $n-2q^3$ isolated vertices. Since $q = \Theta(n^{1/3})$, both $\trel$ and $\tmix(1/4)$ are at least $cnq/2 = \Omega(n^{4/3})$.
\end{proof}

\bibliographystyle{plainnat}
\bibliography{main}

@inproceedings{alo,
  author    = {Anari, Nima and Liu, Kuikui and Oveis Gharan, Shayan},
  title     = {Spectral Independence in High-Dimensional Expanders and Applications to the Hardcore Model},
  booktitle = {Proceedings of the 61st Annual IEEE Symposium on Foundations of Computer Science (FOCS)},
  pages     = {1319--1330},
  publisher = {IEEE},
  year      = {2020},
  doi       = {10.1109/FOCS46700.2020.00125}
}

@misc{boban,
  author        = {Boban, Mathews and Chen, Xiaoyu and Feng, Weiming and Guo, Heng and
                   Liu, Jingcheng and Liu, Kuikui and Yang, Xiongxin and Zhang, Xinyuan},
  title         = {Optimal Mixing of {Glauber} Dynamics for Multi-spin Systems Near the Tree Uniqueness Threshold},
  year          = {2026},
  archivePrefix = {arXiv},
  eprint        = {2612.26738},
  primaryClass  = {cs.DS},
  doi           = {10.48550/arXiv.2612.26738},
  howpublished  = {\href{https://arxiv.org/abs/2612.26738}{arXiv:2612.26738}}
}

@inproceedings{carlsonvigoda,
  author    = {Carlson, Charlie and Vigoda, Eric},
  title     = {Flip Dynamics for Sampling Colorings: Improving {$(11/6-\varepsilon)$} Using a Simple Metric},
  booktitle = {Proceedings of the 36th Annual ACM-SIAM Symposium on Discrete Algorithms (SODA)},
  pages     = {2194--2212},
  publisher = {SIAM},
  year      = {2025},
  doi       = {10.1137/1.9781611978322.71}
}

@inproceedings{cdmpp,
  author    = {Chen, Sitan and Delcourt, Michelle and Moitra, Ankur and Perarnau, Guillem and Postle, Luke},
  title     = {Improved Bounds for Randomly Sampling Colorings via Linear Programming},
  booktitle = {Proceedings of the 30th Annual ACM-SIAM Symposium on Discrete Algorithms (SODA)},
  pages     = {2216--2234},
  publisher = {SIAM},
  year      = {2019},
  doi       = {10.1137/1.9781611975482.134}
}

@misc{chenliu,
  author        = {Chen, Xiaoyu and Liu, Kuikui},
  title         = {A Spectral Local-to-Global Principle for Spin Systems on Graphs with Girth At Least Five},
  year          = {2026},
  archivePrefix = {arXiv},
  eprint        = {2608.25491},
  primaryClass  = {cs.DS},
  doi           = {10.48550/arXiv.2608.25491},
  howpublished  = {\href{https://arxiv.org/abs/2608.25491}{arXiv:2608.25491}}
}

@inproceedings{clmm,
  author    = {Chen, Zongchen and Liu, Kuikui and Mani, Nitya and Moitra, Ankur},
  title     = {Strong Spatial Mixing for Colorings on Trees and its Algorithmic Applications},
  booktitle = {Proceedings of the 64th Annual IEEE Symposium on Foundations of Computer Science (FOCS)},
  pages     = {810--845},
  publisher = {IEEE},
  year      = {2023},
  doi       = {10.1109/FOCS57990.2023.00053}
}

@article{dyerfrieze,
  author  = {Dyer, Martin and Frieze, Alan},
  title   = {Randomly coloring graphs with lower bounds on girth and maximum degree},
  journal = {Random Structures \& Algorithms},
  volume  = {23},
  number  = {2},
  pages   = {167--179},
  year    = {2003},
  doi     = {10.1002/rsa.10087}
}

@inproceedings{dfhv,
  author    = {Dyer, Martin and Frieze, Alan and Hayes, Thomas P. and Vigoda, Eric},
  title     = {Randomly Coloring Constant Degree Graphs},
  booktitle = {Proceedings of the 45th Annual IEEE Symposium on Foundations of Computer Science (FOCS)},
  pages     = {582--589},
  publisher = {IEEE Computer Society},
  year      = {2004},
  doi       = {10.1109/FOCS.2004.57}
}

@misc{gjmpps,
  author        = {G{\"o}bel, Andreas and Jenssen, Matthew and Michelen, Marcus and
                   Pappik, Marcus and Perkins, Will and Schiller, Leon},
  title         = {A simple proof of rapid mixing on random regular graphs beyond uniqueness},
  year          = {2026},
  archivePrefix = {arXiv},
  eprint        = {2606.27545},
  primaryClass  = {math.PR},
  doi           = {10.48550/arXiv.2606.27545},
  howpublished  = {\href{https://arxiv.org/abs/2606.27545}{arXiv:2606.27545}}
}

@inproceedings{hayes2003,
  author    = {Hayes, Thomas P.},
  title     = {Randomly Coloring Graphs of Girth at Least Five},
  booktitle = {Proceedings of the 35th Annual ACM Symposium on Theory of Computing (STOC)},
  pages     = {269--278},
  publisher = {ACM},
  year      = {2003},
  doi       = {10.1145/780542.780584}
}

@inproceedings{hayes2006,
  author    = {Hayes, Thomas P.},
  title     = {A Simple Condition Implying Rapid Mixing of Single-Site Dynamics on Spin Systems},
  booktitle = {Proceedings of the 47th Annual IEEE Symposium on Foundations of Computer Science (FOCS)},
  pages     = {39--46},
  publisher = {IEEE Computer Society},
  year      = {2006},
  doi       = {10.1109/FOCS.2006.6}
}

@article{hayes2013,
  author  = {Hayes, Thomas P.},
  title   = {Local uniformity properties for {Glauber} dynamics on graph colorings},
  journal = {Random Structures \& Algorithms},
  volume  = {43},
  number  = {2},
  pages   = {139--180},
  year    = {2013},
  doi     = {10.1002/rsa.20502}
}

@inproceedings{hayesvigoda,
  author    = {Hayes, Thomas P. and Vigoda, Eric},
  title     = {A Non-{Markovian} Coupling for Randomly Sampling Colorings},
  booktitle = {Proceedings of the 44th Annual IEEE Symposium on Foundations of Computer Science (FOCS)},
  pages     = {618--627},
  publisher = {IEEE Computer Society},
  year      = {2003},
  doi       = {10.1109/SFCS.2003.1238234}
}

@misc{jmv,
  author        = {Jain, Vishesh and Mizgerd, Clayton and Vigoda, Eric},
  title         = {Sampling Colorings Close to the Maximum Degree: Non-{Markovian} Coupling and Local Uniformity},
  year          = {2026},
  archivePrefix = {arXiv},
  eprint        = {2604.11938v2},
  primaryClass  = {cs.DS},
  doi           = {10.48550/arXiv.2604.11938},
  howpublished  = {\href{https://arxiv.org/abs/2604.11938v2}{arXiv:2604.11938v2}}
}

@article{jerrum,
  author  = {Jerrum, Mark},
  title   = {A very simple algorithm for estimating the number of {$k$}-colorings of a low-degree graph},
  journal = {Random Structures \& Algorithms},
  volume  = {7},
  number  = {2},
  pages   = {157--165},
  year    = {1995},
  doi     = {10.1002/rsa.3240070205}
}

@misc{lioveisgharan,
  author        = {Li, Anqi and Oveis Gharan, Shayan},
  title         = {Local-to-Global Theorems Based on Cones with Applications to Graph Coloring},
  year          = {2026},
  archivePrefix = {arXiv},
  eprint        = {2610.37721},
  primaryClass  = {math.PR},
  doi           = {10.48550/arXiv.2610.37721},
  howpublished  = {\href{https://arxiv.org/abs/2610.37721}{arXiv:2610.37721}}
}

@article{molloy,
  author  = {Molloy, Michael},
  title   = {The {Glauber} Dynamics on Colorings of a Graph with High Girth and Maximum Degree},
  journal = {SIAM Journal on Computing},
  volume  = {33},
  number  = {3},
  pages   = {721--737},
  year    = {2004},
  doi     = {10.1137/S0097539702401786}
}

@misc{shaoshi,
  author       = {Shi, Ke and Shao, Shuai},
  title        = {A Proof of {Jerrum}'s Conjecture on Graph Colorings},
  howpublished = {\href{https://hexagonmath.org/2612.00325v3}{Hexagon 2612.00325v3}},
  year         = {2026},
  note         = {Shi and Shao are credited as contributors}
}

@article{vigoda,
  author  = {Vigoda, Eric},
  title   = {Improved bounds for sampling colorings},
  journal = {Journal of Mathematical Physics},
  volume  = {41},
  number  = {3},
  pages   = {1555--1569},
  year    = {2000},
  doi     = {10.1063/1.533196}
}

@article{wsk,
  author  = {Wang, Jian-Sheng and Swendsen, Robert H. and Koteck{\'y}, Roman},
  title   = {Antiferromagnetic {Potts} models},
  journal = {Physical Review Letters},
  volume  = {63},
  number  = {2},
  pages   = {109--112},
  year    = {1989},
  doi     = {10.1103/PhysRevLett.63.109}
}

@misc{yang,
  author        = {Yang, Xiongxin},
  title         = {{Glauber} Dynamics for Sampling Colorings: Rapid Mixing above {$(1+1/\mathrm{e})\Delta$} via Hidden Hard-Core Models},
  year          = {2026},
  archivePrefix = {arXiv},
  eprint        = {2611.04699},
  primaryClass  = {cs.DS},
  doi           = {10.48550/arXiv.2611.04699},
  howpublished  = {\href{https://arxiv.org/abs/2611.04699}{arXiv:2611.04699}}
}

\end{document}